\documentclass[pdflatex, sn-mathphys-num]{sn-jnl}

\usepackage{graphicx}%
\usepackage{svg}
\usepackage{multirow}%
\usepackage{amsmath,amssymb,amsfonts,stmaryrd,mathtools,upgreek}%
\usepackage{amsthm}%
\usepackage{mathrsfs}%
\usepackage[title]{appendix}%
\usepackage{empheq}%
\usepackage{xcolor}%
\usepackage{textcomp}%
\usepackage{manyfoot}%
\usepackage{booktabs}%
\usepackage{algorithm}%
\usepackage{algorithmicx}%
\usepackage{algpseudocode}%
\usepackage{listings}%
\usepackage{hyperref,bm}

\usepackage{subcaption}
\usepackage{adjustbox}

\theoremstyle{thmstyleone}%
\theoremstyle{thmstyletwo}%

\theoremstyle{thmstylethree}%

\begin{document}

\title[Reduced order modeling via spline-based learning]{Reduced order modeling of parameterized problems with discontinuities via spline-based learning}


\author[1]{\fnm{Viral Paresh} \sur{Chheda}}\email{chheda@lbb.rwth-aachen.de}

\author*[1]{\fnm{Margarita} \sur{Chasapi}}\email{margarita.chasapi@rwth-aachen.de}

\affil*[1]{\orgdiv{Institute of Structural Analysis and Dynamics}, \orgname{RWTH Aachen University}, \orgaddress{\city{Aachen}, \country{Germany}}}



\abstract{Reduced order models based on non-intrusive techniques have numerous applications for parameterized problems, design and optimization of complex engineering systems. This contribution proposes spline-based learning techniques to construct parametric Reduced Order Models (ROMs) for problems with discontinuities. We consider both the Proper Orthogonal Decomposition (POD) to construct a reduced space as well as nonlinear dimension reduction with autoencoders.
In order to construct a parametric ROM, we integrate spline-based learning for the approximation of the parameter-to-reduced space map based on: i) spline-activated neural networks and ii) Kolmogorov-Arnold Networks (KANs), where spline parameterizations represent activation functions and weight parameters of the network. This approach is flexible and can be used in conjunction with different non-intrusive ROM techniques once a reduced space is generated. We study problems in fracture mechanics and inhomogeneous elasticity with geometrical and physical parameters of varying complexity and dimensionality of the parameter space. For this purpose, we employ isogeometric discretizations as high-fidelity models to construct the ROMs and assess their performance in terms of accuracy and efficiency. The results show that  spline-based ROMs result in higher accuracy with comparatively less trainable parameters.}




\maketitle

\section{Introduction}\label{sec:intro}
Mechanical processes can often be characterized by different parameters. This is the case, for example, with structural deformation, fluid flow, energy transfer, etc. For such engineering applications, one can design these processes by controlling the parameters and targeting the desired results. Parametric Partial Differential Equations (pPDEs) can therefore describe a wide range of such processes mathematically. High fidelity solution to pPDEs can be typically obtained for desired parameter values using numerical methods, which are often based on sophisticated discretization techniques.
Isogeometric Analysis (IGA) exploits splines for the discretization, while having higher continuity and accuracy per degree of freedom \cite{iga}. Furthermore, in contrast to classical Finite Element Methods (FEM), it enables exact representation of complex geometries by using the same B-spline basis functions to represent geometries in Computer Aided Design (CAD) and compute numerical solutions \cite{igabook}. Owing to these properties, IGA has been successfully used for several problems, among others, in fracture mechanics \cite{xiga,xigamultimaterial}, phase-field modeling \cite{Gomez2008,Ambati2016}, highly nonlinear deformations \cite{igarobust}, shell analysis \cite{igashell,Chasapi2024} and fluid-structure interaction \cite{Kamensky2015}.

The generation of such high fidelity solutions or full order models (FOMs) of the pPDEs is practical if the solutions are sought for a few instances of the parameters. Moreover, the computational cost of constructing one such FOM rises quickly with the size of the model itself. Applications in which multiple evaluations of the pPDEs for different values of the parameters are required, call for usage of more efficient strategies. 
A remedy would be to replace these FOMs with inexpensive ROMs. The latter need to be small in size with ideally negligible loss of accuracy. In this context, Reduced Basis (RB) methods \cite{reducedbasismethods} achieve model order reduction by projecting solutions from a full order to a reduced order space. With a two-stage offline/online procedure, a reduced order system is obtained using techniques like the POD and Galerkin projection in the offline stage. The online stage includes finding a solution to this reduced order system for a new parameter value. These methods are clearly intrusive in nature. Moreover, their efficiency depends on the pPDE's possible affine dependence on the parameters \cite{rbmethodsaffine,igaromnonaffine}. In case of non-affine problems, hyper-reduction methods like the Discrete Empirical Interpolation (DEIM) \cite{deim} or Matrix Discrete Empirical Interpolation (MDEIM) \cite{mdeim} can be used to recover affine approximations of the differential operators. Such techniques are also necessary for the reduction of nonlinear problems.
Furthermore, a particular challenge in constructing efficient ROMs is related to problems with slow decay of the Kolmogorov $n$-width. This is, for example, the case with problems in fracture mechanics, fluid dynamics, fluid-structure interaction and others. Such problems are often difficult to reduce, as the solution manifold might include strong non-linearities or discontinuities and jumps with respect to the parameters due to crack formation and propagation \cite{romfracmech}, moving wave fronts \cite{knwidthwave} or high deformation \cite{romfsi}.  
Classical projection-based methods typically fail to efficiently deal with such problems. For this purpose, transport maps are introduced in \cite{knwidthfsi} to pre-process the data prior to performing the POD and overcome the slow decay issue. In \cite{knwidthnnaugmented}, neural networks (NNs) are used to enhance projection-based methods for dealing with the same issue in shock-dominated unsteady flow problems. 
In addition, quadratic manifold approximation \cite{quadraticmanifoldstructdyn} combined with hyper-reduction via Energy Conserving Sampling and Weighting (ECSW) \cite{ecsw} enables the treatment of problems in multiphysics damage \cite{quadraticmanifolddamage}, while graph-based manifold learning in \cite{Scheunemann2026} allows to construct nonlinear projection-based ROMs.

In order to overcome the intrusive nature of projection-based methods, several non-intrusive techniques have been developed in the past. In \cite{nonintrusivedeim}, non-intrusive variants of the Empirical Interpolation Method (EIM) are elaborated and applied to aero-acoustic problems. In \cite{neim}, a neural network-based empirical interpolation technique is proposed which is independent of the specific non-linearity of the problem and is inherently compatible with automatic differentiation. Non-intrusive RB methods based on least squares projection are proposed in \cite{Fonn2025} for nonaffine problems. Moreover, learning differential operators for non-intrusive ROMs is discussed in \cite{Zhang2025b}. In \cite{podrbffsi} non-intrusive ROMs for fluid-structure interaction problems are obtained using POD coupled with radial basis functions (RBFs). In \cite{podpicnn}, structural mechanics problems with geometrical and material nonlinearities are handled using Partially Input Convex Neural Networks (PICNN) along with the standard POD procedure. To overcome the issue of slow decay, a localized method based on operator inference  is introduced in \cite{geelen2022localized} for dynamical systems. Furthermore, a manifold-based method coupling isometric mapping and NNs is developed in \cite{isomapmultiscale} to construct ROMs for multiscale simulations of heterogeneous hyperelastic materials. Another strategy has been proposed in \cite{dmapnn} for problems in fluid mechanics, however, here the reduced space is generated via diffusion maps. Combination of isometric mapping for global dimensionality reduction and local linear embedding for local dimensionality reduction has been proposed in \cite{isomapllefluid} for manifold learning-based ROMs. Besides these techniques, neural network-based non-intrusive ROMs have been proposed in \cite{poddlrom,dcaedynsys,dlrom,Zhang2025}. Such non-intrusive ROMs have been successful in treating non-affine and nonlinear problems in structural and solid mechanics \cite{Rocha2023,Tannous2025}. POD-based reduced space generation combined with NNs for prediction of the reduced coefficients was introduced in \cite{podnn}. In \cite{ortali2021gaussian}, Gaussian Process Regression is employed instead of NNs to enable probabilistic reduced solution manifold approximation. Moreover, active subspaces are used in \cite{demo2019non} to reduce the dimensionality of the parameter space itself. Beyond the POD framework, dimension reduction with autoencoders generates a latent space based on a collection of FOM snapshots \cite{poddlrom}. An additional parametric mapping between the pPDE's parameter space and the latent space is constructed using an interpolation or approximation method of choice, while NNs have been adopted for this purpose in the past \cite{dlrom}. The accuracy of the ROM thus not only depends upon the autoencoder's reconstruction capabilities, but also upon the accuracy of the approximation of the parameter space-to-latent space mapping.

Recently, spline-based learning methods have gained traction in the field of Scientific Machine Learning (SciML). Recent developments focus on physics-informed frameworks for the solution of problems in structural mechanics \cite{Moller2026, splinenet}. On the other hand, Kolmogorov-Arnold Networks \cite{kan} offer an attractive alternative to multi-layer perceptrons (MLPs). KANs use 1D B-spline functions as the building blocks. Owing to the fundamental structure of KANs, they can provide similar or higher accuracy than MLPs with less number of training parameters for small-scale SciML tasks. An operator learning framework using KANs (DeepOKAN) has been proposed in \cite{deepokan}. However, the B-spline activations are replaced by the RBFs in this work. In \cite{kinn}, KANs are used for solving forward and inverse problems in solid mechanics. 
Taking advantage of model accuracy and interpretability, physics-informed KANs based on graph attention have been recently developed in \cite{pikagan}. 

This work focuses on spline-based learning techniques to construct non-intrusive ROMs for parameterized problems with discontinuities in structural mechanics. We employ both the POD for linear projection and autoencoders for nonlinear dimension reduction to construct reduced spaces similar to \cite{podnn} and \cite{dlrom}, respectively. A comparative investigation between POD- and autoencoder-based ROMs using standard neural networks is further elaborated in our previous work \cite{Chheda2026} for problems with discontinuities. In order to construct a parametric ROM, we present here two variants for spline-based approximation of the parameter-to-reduced space map: i) spline-activated NNs, where the activation function can be adjusted on a neuron-by-neuron basis based on a spline parametrization \cite{deepsplinenetworks}, and ii) KANs, where univariate spline functions represent each weight parameter of the network. The constructed parametric map can be used in a flexible manner for both POD-based and autoencoder-based ROMs once a reduced space is generated. We investigate the accuracy and efficiency of the constructed ROMs for problems in fracture mechanics and inhomogeneous elasticity that are characterized by parameter-dependent discontinuities. Due to the advantages of IGA for such problems, it is the discretization method of choice to compute the FOMs upon which the ROMs are constructed. We assess the performance of the spline-based ROMs by comparison to standard architectures in terms of error measures, computational cost and number of trainable parameters.

The rest of the paper is structured as follows: Section \ref{sec:pde} introduces the parametric model problem of linear elasticity. Section \ref{sec:fom} includes a brief review of B-splines and IGA discretization techniques used to generate the parametric FOMs. This is followed by the ROM framework in Section \ref{sec:rom}. 
Numerical examples and their results are discussed in Section \ref{sec:examples}. Finally, the derived conclusions are summarized in Section \ref{sec:conclusions}.

\section{Parametric model problem}\label{sec:pde}
In this section we briefly present the parameterized problem of linear elasticity that will be used throughout this work. For this purpose, we consider physical and geometrical parameters that characterize the pPDE as $\boldsymbol{\mu}_{ph}$ and $\boldsymbol{\mu}_{g}$, respectively. These represent, for example, material properties or the location of a discontinuity. All parameters are described by a representative vector $\boldsymbol{\mu}=(\boldsymbol{\mu}_{ph},\boldsymbol{\mu}_{g}) \in \mathcal{P} = \mathcal{P}_{ph} \times \mathcal{P}_{g} \subset \mathbb{R}^{P}$, with $P=P_{ph}+P_{g}$ being the dimension of the parameter space. Moreover, the computational domain is represented by $\Omega \subset \mathbb{R}^{d}$ where $d=\{1,2,3\}$ is the dimension of the physical space. The boundary of the domain $\Gamma = \partial\Omega$ is composed of only two mutually exclusive portions $\Gamma_{D}$ and $\Gamma_{N}$ on which the Dirichlet and Neumann boundary conditions can be applied, respectively. With this, the boundary value problem for linear elasticity can be given as:
\begin{align}
\left\{
\begin{aligned}
-\text{div}\left[\tilde{\mu}(\boldsymbol{\mu}_{ph})\left[\nabla \boldsymbol{u}(\boldsymbol{\mu}) + \left(\nabla \boldsymbol{u}(\boldsymbol{\mu})\right)^T\right] + \tilde{\lambda}(\boldsymbol{\mu}_{ph})\text{div}\left[\boldsymbol{u}(\boldsymbol{\mu})\right] \mathbf{I}\right] &= \boldsymbol{f} \qquad \text{in } \Omega,\\
\boldsymbol{u}(\boldsymbol{\mu}) &= \boldsymbol{0} \qquad \text{on } \Gamma_D,\\
\boldsymbol{\sigma} \boldsymbol{n} \;\;\, &= \boldsymbol{g} \qquad \text{on } \Gamma_{N}.
\end{aligned}
\right.
\label{eq:parametric_linear_elasticity}
\end{align}
Here, $\boldsymbol{u}(\boldsymbol{\mu})$ is the unknown displacement field that depends on the physical and geometrical parameters, $\boldsymbol{f}$ is the body force, $\boldsymbol{\sigma}$ is the stress tensor, $\boldsymbol{u}_{D}$ is the specified displacement on the Dirichlet boundary, $\boldsymbol{g}$ is the applied traction on the Neumann boundary and $\boldsymbol{n}$ denotes the respective outward normal vector. Here we assume that the Dirichlet boundary conditions are homogeneous and are imposed strongly. Moreover, $\tilde{\mu}(\boldsymbol{\mu}_{ph})$ and $\tilde{\lambda}(\boldsymbol{\mu}_{ph})$ are the Lamé parameters defined as:
\begin{equation}
\tilde{\mu}\left(\boldsymbol{\mu}_{ph}\right) = \frac{E\left(\boldsymbol{\mu}_{ph}\right)}{2\left(1+\nu\left(\boldsymbol{\mu}_{ph}\right)\right)},\nonumber \qquad
\tilde{\lambda}\left(\boldsymbol{\mu}_{ph}\right) = \frac{E\left(\boldsymbol{\mu}_{ph}\right)\nu\left(\boldsymbol{\mu}_{ph}\right)}{\left(1+\nu\left(\boldsymbol{\mu}_{ph}\right)\right)\left(1-2\nu\left(\boldsymbol{\mu}_{ph}\right)\right)},
\label{eq:lame_parameters}
\end{equation}
where $E\left(\boldsymbol{\mu}_{ph}\right)$ and $\nu\left(\boldsymbol{\mu}_{ph}\right)$ are the parameterized Youngs' modulus and the Poisson's ratio, respectively. We remark that although the domain $\Omega$ is assumed to be parameter independent, geometric parameters $\boldsymbol{\mu}_{g}$ may affect the description of discontinuities. This will be further discussed in detail in Section \ref{subsec:xiga}.

The weak formulation of the problem in Eq. \eqref{eq:parametric_linear_elasticity} reads: find $\boldsymbol{u}_{h}(\boldsymbol{\mu}) \in \bar{V}_{h}$, such that $\forall \boldsymbol{v}_{h} \in \bar{V}_{h}$ and given $\boldsymbol{\mu}=(\boldsymbol{\mu}_{ph},\boldsymbol{\mu}_{g}) \in \mathcal{P}$
\begin{equation}
\int_{\Omega}
2\tilde{\mu}\,
\boldsymbol{\varepsilon}\left(\boldsymbol{u}_{h}\right):
\boldsymbol{\varepsilon}\left(\boldsymbol{v}_{h}\right)\,d\Omega
+
\int_{\Omega}
\tilde{\lambda}\,
\operatorname{div}(\boldsymbol{u}_{h})
\operatorname{div}(\boldsymbol{v}_{h})\,d\Omega
=
\int_{\Omega}\boldsymbol{f}\cdot\boldsymbol{v}_{h}\,d\Omega
+
\int_{\Gamma_N}\boldsymbol{g}\cdot\boldsymbol{v}_{h}\,d\Gamma, \label{eq:weak_form_linear_elasticity}
\end{equation}
where $\bar{V}_{h}$ is a finite-dimensional subspace and $\dim(\bar{V}_{h}) = \bar{N}_{h}$ is its dimension. The small strain tensor is given by $\boldsymbol{\varepsilon}\left(\boldsymbol{u}_{h}\right) = \dfrac{1}{2}\left(\nabla \boldsymbol{u}_{h}(\boldsymbol{\mu}) + \left(\nabla \boldsymbol{u}_{h}(\boldsymbol{\mu})\right)^T\right)$. We remark that the dependence of the solution field on $\boldsymbol{\mu}$ is omitted for simplicity in Eq. \eqref{eq:weak_form_linear_elasticity}.
\section{Full Order Model}\label{sec:fom}
Commonly, Non-Uniform rational B-Splines (NURBS) are used to represent complex geometries exactly in CAD. To exploit the same advantage for numerical analysis, IGA uses B-Splines as basis functions to approximate the solution \cite{iga}. This not only eliminates the intermediate step of mesh generation that is typically needed in standard FEM, but also enables an exact representation of the geometry even on coarse meshes and provides robustness in general under high mesh distortions \cite{igarobust}. In this work, we study problems involving discontinuities. Two different cases will be considered in order to impose the discontinuity:
\begin{itemize}
    \item Implicit imposition by locally varying the material properties, i.e. the Young's modulus. This is relevant for problems with inhomogeneous elastic material behavior. 
    \item Modeling of cracks with enrichment functions in order to target applications in fracture mechanics.  
\end{itemize}

The exact geometric representation of discontinuities as well as high accuracy on a per degree-of-freedom basis is crucial for accurate modeling and efficient computation of such problems. This motivates us to rely on IGA as the discretization method of choice in order to construct FOMs for these problems.  

\subsection{B-splines}\label{subsec:iga}
In the following we provide a brief overview of B-spline basis functions that will be used for the description of the geometry and approximation of the solution. An elaborate discussion on isogeometric analysis is provided in \cite{iga,igabook}.

\begin{figure}[h]
\centering
\includegraphics[width=0.5\linewidth]{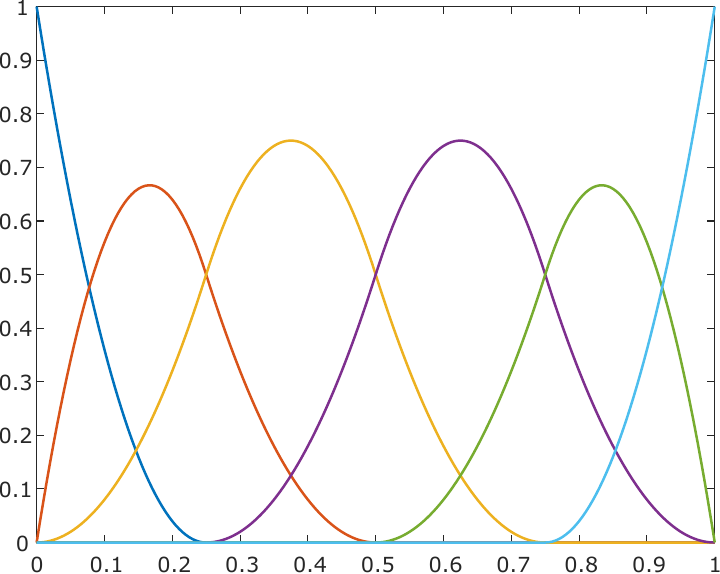}
\caption{Exemplary uni-variate B-spline basis with $p=2$, built using the knot vector $\Xi=[0,0,0,0.25,0.5,0.75,1,1,1].$}
\label{fig:bspline_basis}
\end{figure}

\noindent A uni-variate B-spline basis function $b^{j}_{i_j,p_{j}}$ is defined in a parametric space using a knot-vector $\Xi^{j} = \{ \xi^{j}_1, \dots, \xi^{j}_{n_{j}+p_{j}+1} \}$. The latter is a non-decreasing sequence of values in $[0,1]$, while $n_{j}$, $p_{j}$, $i_j$ are the number of basis functions, the polynomial order and the index of the basis function in the $j^{\text{th}}$ parametric direction. Now, the multi-variate B-spline basis function can be obtained using the tensor product of uni-variate B-spline functions as:
\begin{equation}
    \mathcal{B}(\boldsymbol{\xi}) = \prod_{j=1}^{d} b_{i_j, p_j}^j (\xi^j)\;. \label{eq:bsplinebasis}
\end{equation}
Here $\boldsymbol{\xi}$ contains the coordinates $\xi^j$ in the  parametric direction $j=1,\dots,d$. We assume the polynomial degree $p$ to be equal in all parametric directions and the dimension of the parametric space to coincide with the dimension of the physical space. An example of a uni-variate quadratic B-spline is depicted in Fig. \ref{fig:bspline_basis}. In general, a curve in a physical space can be represented using the B-splines as:
\begin{equation}
    \mathbf{C}(\boldsymbol{\xi}) = \sum_{\mathbf{i}}\mathcal{B}_{\mathbf{i}}(\boldsymbol{\xi})\mathbf{P}_{\mathbf{i}
    }\;, \label{eq:bspline}
\end{equation}
where $\mathbf{P}_{\mathbf{i}}$ corresponds to the coordinates of the control points in the physical space and $\mathbf{i}$ contains the indices of the basis function $i_j$ in the tensor product structure for $j=1,\dots,d$. More extensive details on B-spline and NURBS can be also found in \cite{nurbsbook}. For problems with implicit imposition of discontinuities, the solution to Eq.~ \eqref{eq:weak_form_linear_elasticity} can be expressed as:
\begin{equation} \label{eq:smoothsolution}
\boldsymbol{u}_{h}({\boldsymbol{\xi}; \boldsymbol{\mu}_{ph}}) = \sum_{\mathbf{i}}\mathcal{B}_{\mathbf{i}}(\boldsymbol{\xi})\mathbf{U}_{\mathbf{i}}(\boldsymbol{\mu}_{ph}), 
\end{equation}
where $\mathbf{U}_{\mathbf{i}}(\boldsymbol{\mu}_{ph})$ are the control variables that depend on the physical parameters of the problem $\boldsymbol{\mu}_{ph}$. As discussed in Section \ref{sec:pde}, the presence of geometric parameters may further affect the description of discontinuities. This will be elaborated in the next section.

\subsection{Parameterized modeling of discontinuities}\label{subsec:xiga}
Thereafter we will consider the modeling of discontinuities in the form of cracks that are relevant in fracture mechanics. In general, the modeling of a crack may lead to domain changes, i.e. changes in the topology of the structure. 
In the past, several techniques have been proposed to handle this issue, such as re-meshing the domain \cite{remeshing} or mesh-free methods as in \cite{meshfree}. Alternatively, an extended version of the classical Finite Element Method (X-FEM)  uses enrichment functions to represent the discontinuity \cite{xfem}. This idea can be carried over to IGA as well \cite{xiga}. 

Based on extended IGA (X-IGA), a crack is modeled parametrically such that its length, position and angle are used to describe the crack and its tip. Following \cite{chasapi2026}, we consider here parameters that affect the geometry of the crack, and categorize them as geometrical parameters $\boldsymbol{\mu}_{g}=[\boldsymbol{\mu}_{cr},\boldsymbol{\mu}_{ct}]$. Therefore, $\boldsymbol{\mu}_{cr}$ represents the parameters related to the crack surface and $\boldsymbol{\mu}_{ct}$  those related to the crack tip. It should be noted that $\boldsymbol{\mu}_{g}$ may in general include any geometrical parameters. However, here $\boldsymbol{\mu}_{g}$ is restricted to crack-related parameters only. Additionally, it is assumed that the crack is free of any boundary conditions. 
 
In order to represent the geometry of the crack, we will thereafter use Level Set Functions (LSFs) \cite{vectorlevelset}. Given that the crack surface is represented as $\Gamma_{cr}={\mathbf{C}}(\boldsymbol{\xi}_{cr};\boldsymbol{\mu}_g)$, the normal level set is expressed in terms of the signed shortest distance from a point on ${\mathbf{C}} (\boldsymbol{\xi})$ to the corresponding point on $\Gamma_{cr}$ and reads $\phi_1 (\boldsymbol{\xi};\boldsymbol{\mu}_g)= ({\mathbf{C}}(\boldsymbol{\xi}) - {\mathbf{C}}(\boldsymbol{\xi}_{cr};\boldsymbol{\mu}_g))\cdot \mathbf{n}_{cr}.$ Here $\mathbf{n}_{cr}$ is the outward normal vector to the crack surface at the point on the crack surface where the minimum distance is obtained. The tangential level set $\phi_2(\boldsymbol{\xi};\boldsymbol{\mu}_g)$ is defined with the following constraints: $\nabla{\phi_1(\boldsymbol{\xi};\boldsymbol{\mu}_{ct})}\cdot\nabla{\phi_2(\boldsymbol{\xi};\boldsymbol{\mu}_{ct})} =0, \ \phi_1(\boldsymbol{\xi};\boldsymbol{\mu}_{ct}) =0$ and $ \phi_2(\boldsymbol{\xi};\boldsymbol{\mu}_{ct}) =0$. Furthermore, these LSFs can be discretized using B-splines as:
\begin{equation}\label{eq:levelset_interp}
	\phi_i^h(\boldsymbol{\xi};\boldsymbol{\mu}_g)  = \sum_{\mathbf{j}} \mathcal{B}_{\mathbf{j}}(\boldsymbol{\xi})\phi_{i}^{\mathbf{j}}(\boldsymbol{\mu}_g), \quad i\in [1,2],
\end{equation}
 where the vector $\phi_{i}^{\mathbf{j}}(\boldsymbol{\mu}_g)$ contains the coefficients associated to the LSF $\phi_i({\boldsymbol{\mu}_g})$. Given the above parameterized geometry representation of the crack, we will thereafter impose the discontuinity with enrichment. Similar to \cite{crackwithoutremeshing}, we define the Heaviside function $H(\boldsymbol{\mu}_g)$ as: 
\begin{equation}\label{eq:heaviside}
	H (\boldsymbol{\xi};\boldsymbol{\mu}_g)= 
	\begin{cases}
		&+1 \quad \text{if} \quad \phi_1(\boldsymbol{\xi};\boldsymbol{\mu}_{g})  > 0\\ 
		&-1  \quad \text{if} \quad  \phi_1(\boldsymbol{\xi};\boldsymbol{\mu}_{g})  < 0 
	\end{cases}.
\end{equation}
Moreover, we handle the singularity at the crack tip using the asymptotic displacement field $\boldsymbol{u}^{\infty}$  defined in \cite{crackminimalremeshing} as: 
\begin{equation}\label{eq:asymptotic}
	\boldsymbol{u}^{\infty}(\boldsymbol{\mu}_g)=\begin{bmatrix}
		\sqrt{r(\boldsymbol{\mu}_g)}\text{sin}\frac{\theta(\boldsymbol{\mu}_g)}{2}, \sqrt{r(\boldsymbol{\mu}_g)}\text{cos}\frac{\theta(\boldsymbol{\mu}_g)}{2},
		\sqrt{r(\boldsymbol{\mu}_g)}\text{sin}\frac{\theta(\boldsymbol{\mu}_g)}{2}\text{sin}\theta(\boldsymbol{\mu}_g), 	\sqrt{r(\boldsymbol{\mu}_g)}\text{cos}\frac{\theta(\boldsymbol{\mu}_g)}{2}\text{sin}\theta(\boldsymbol{\mu}_g)
	\end{bmatrix},
\end{equation}
where $r(\boldsymbol{\mu}_g),\theta(\boldsymbol{\mu}_g)$ are the polar coordinates with the system origin located a the crack tip. The latter are obtained from the discrete LSFs as:
\begin{equation}\label{eq:polar3d}
	r(\boldsymbol{\mu}_g) = \sqrt{\phi_1^h(\boldsymbol{\xi};\boldsymbol{\mu}_g)^2 + {\phi_2^h(\boldsymbol{\xi};\boldsymbol{\mu}_g)^2}}, \qquad \theta(\boldsymbol{\mu}_g)=\arctan\left(\frac{\phi_1^h(\boldsymbol{\xi};\boldsymbol{\mu}_g)}{\phi_2^h(\boldsymbol{\xi};\boldsymbol{\mu}_g)}\right).
\end{equation}
In the polar coordiante system, $r(\boldsymbol{\mu}_g)$ is the distance to the crack tip and $\theta(\boldsymbol{\mu}_g)$ is the angle with respect to the direction of propagation of the crack. Due to enrichment, the control points and thus the control variables are distinguished into three sets denoted as $\mathcal{L}$ , $\mathcal{H}(\boldsymbol{\mu}_g)$ and $\mathcal{T}(\boldsymbol{\mu}_g)$. The first set $\mathcal{L}$ corresponds to the indices of the basis functions associated to the continuous part of the solution with the vector ${{\mathbf{U}}}$ containing the respective control variables. The second set $\mathcal{H}(\boldsymbol{\mu}_g)$ contains the indices of the basis functions which are cut by the discontinuity and their control variables are contained in the vector $\tilde{{\mathbf{U}}}$. Moreover, the vector $\bar{{\mathbf{U}}}(\boldsymbol{\mu}_g)$ denotes the control variables in the third set $\mathcal{T}(\boldsymbol{\mu}_g)$ including indices of the basis functions used for support of the enrichment at the crack tip. Considering the continuous part of the solution in Eq. \eqref{eq:smoothsolution} and the enrichment functions, the discrete solution field can be expressed as:
\begin{equation}\label{eq:solution}
	{\boldsymbol{u}}_h(\boldsymbol{\xi};\boldsymbol{\mu}) = \sum_{\mathbf{i} \in \mathcal{L}} \mathcal{B}_{\mathbf{i}}(\boldsymbol{\xi}) {\mathbf{U_i}(\boldsymbol{\mu}_{ph})}\; + \; H(\boldsymbol{\xi};\boldsymbol{\mu}_{g}) \hspace{-8pt}\sum\limits_{i' \in \mathcal{H}(\boldsymbol{\mu}_{g})}\hspace{-8pt}\mathcal{B}_{i'}(\boldsymbol{\xi})\mathbf{\tilde{U}}_{i'}(\boldsymbol{\mu}_{g}) \;+ \sum_{{\mathbf{i}}'' \in \mathcal{T}(\boldsymbol{\mu}_{g})} \hspace{-8pt}\mathcal{B}_{\mathbf{i}''}(\boldsymbol{\xi})( \sum_{j=1}^{4} \boldsymbol{u}^{\infty}_j(\boldsymbol{\mu}_g)\bar{{\mathbf{U}}}_{\mathbf{i}''}^{j}(\boldsymbol{\mu}_{g})).	
\end{equation}
After discretization and assembly, the solution to the discrete weak form in Eq. \eqref{eq:weak_form_linear_elasticity} is obtained as the solution of the following linear system of equations:
\begin{equation}\label{eq:linear_soe}
	{\mathbf{K}}(\boldsymbol{\mu}){\bar{\mathbf{u}}}_h(\boldsymbol{\mu}) = {\mathbf{f}}(\boldsymbol{\mu}).
\end{equation}
where ${\mathbf{K}}({\boldsymbol{\mu}})$ $\in \mathbb{R}^{\bar{N_h}(\boldsymbol{\mu}_{g})\times \bar{N_h}(\boldsymbol{\mu}_{g})}$ is the stiffness matrix, ${\mathbf{f}}({\boldsymbol{\mu}}) \in \mathbb{R}^{\bar{N_h}(\boldsymbol{\mu}_{g})}$ is the vector of body forces and $\bar{N_h}(\boldsymbol{\mu}_{g})$ is the number of degrees of freedom. We remark that the latter depend on the enriched basis functions and thus on the geometric parameters that define the geometry of the crack. This results in FOMs, whose solutions are vectors of different lengths depending on the values of the parameters $\boldsymbol{\mu}$. As elaborated in \cite{chasapi2026}, further processing of such solutions is needed prior to constructing ROMs. This will be further discussed in the next section.

\section{Reduced Order Modeling Framework}\label{sec:rom}
This section presents a spline-based ROM framework for problems with parameterized discontinuities. Throughout this work, we will consider data-driven ROMs due to their non-intrusive nature that allows to tackle non-affine problems with geometric parameters. These ROMs are suitable for multiple evaluations in a parametric setting by splitting the solution process in an offline/online phase. Let us first introduce a high-dimensional solution manifold as:
\begin{equation}
    \mathcal{M} = \{ \boldsymbol{u}_h(\boldsymbol{\mu}) \in \bar{V}_h \mid \boldsymbol{\mu} \in \mathcal{P} \} \label{eq:exact_solution_manifold}.
\end{equation}
 For problems arising from X-IGA discretizations, the lengths of the solution vectors obtained by solving Eq. \eqref{eq:linear_soe} might vary for different parameters, due to variation in the number of enriched basis functions as discussed in Section \ref{subsec:xiga}. In order to apply ROM techniques, it becomes necessary to map such solutions to a parameter-independent domain with fixed number of degrees of freedom. Following \cite{chasapi2026}, we form a map $\boldsymbol{\tau}(\boldsymbol{\mu})$ for this purpose by employing the image of B-splines knots in the physical space, such that:
\begin{equation}
    \mathbf{u}_{h}(\boldsymbol{\mu}) = \bar{ \mathbf{u}}_{h}(\boldsymbol{\mu}) \circ \boldsymbol{\tau}(\boldsymbol{\mu}) \,, \label{eq:disc_sol_map} 
\end{equation}
where $\mathbf{u}_{h}(\boldsymbol{\mu}) \in \mathbb{R}^{N_{h}}$ and $\mathbb{R}^{N_{h}}$ is the number of degrees of freedom. The mapped solutions $\mathbf{u}_{h}(\boldsymbol{\mu})$ can be thereafter used for the construction of a snapshots matrix. The discretized solution manifold can now be given as:
\begin{equation}
    \mathcal{M}_{ \mathbf{u}_h} = \{ \mathbf{u}_h(\boldsymbol{\mu}) \in \mathbb{R}^{N_h} \mid \boldsymbol{\mu} \in \mathcal{P} \}\,.\label{eq:discrete_solution_manifold}
\end{equation}
Reduced order modeling refers in general to the process of finding its low-dimensional embedding. This in combination with building a parametric map, i.e. a connection between the parameter space and reduced space, leads to the construction of a parametric ROM. The offline phase involves generation of the snapshots matrix based on the FOM, construction of a reduced space and a parametric map. In the online stage, the constructed ROM can be evaluated to approximate solutions for previously unseen parameters. In this work, we will consider both linear projection with the POD and nonlinear dimension reduction for the construction of a low dimensional subspace. Thereafter, we briefly review the basic concepts related to these techniques, while the interested reader is further referred to \cite{podnn,dlrom} for more details in the context of non-intrusive ROMs. The latter employ neural networks to approximate the parameter-to-reduced space map in order to construct a parametric ROM. Here, we explore spline-based deep learning for the construction of the reduced parametric map as it will be illustrated in Section \ref{predictor}. 

\subsection{Linear projection with POD}\label{pod}
Here we briefly show the POD procedure for the construction of a reduced basis \cite{reducedbasismethods}. 
We generate the reduced basis using the method of snapshots \cite{methodofsnaps}. For this purpose, in the offline phase we sample $N_{tr}<N_{h}$ instances of the parameters $\boldsymbol{\mu} \in \mathcal{P}$ resulting in:
\begin{equation}
    \boldsymbol{P} = [\boldsymbol{\mu}_{1}\mid \cdot\cdot\cdot\mid \boldsymbol{\mu}_{N_{tr}}], \label{eq:parameter_matrix}
\end{equation}
and the corresponding vectors of discrete high-fidelity solutions as obtained from Eq. \ref{eq:disc_sol_map} are used to form a snapshot matrix as:
\begin{equation}
    \mathbb{S} = [ \mathbf{u}_{h}(\boldsymbol{\mu}_{1})|\cdot\cdot\cdot| \mathbf{u}_{h}(\boldsymbol{\mu}_{N_{tr}})]. \label{eq:snapshot_matrix}
\end{equation}
The singular value decomposition of the snapshots matrix $\mathbb{S}$ reads $\mathbb{S}=\mathbb{U}\Sigma\mathbb{Z}^{T}$, where $\mathbb{U}\in\mathbb{R}^{N_{h}\times N_{h}}$ and $\mathbb{Z}\in\mathbb{R}^{N_{tr}\times N_{r}}$ are orthonormal matrices containing the left and right singular vectors, respectively. In addition, $\Sigma=\text{diag}(\sigma_{1},. . .,\sigma_{r})\in\mathbb{R}^{N_{h}\times N_{r}}$ is a diagonal matrix containing singular values such that $\sigma_{1}\geq . . .\geq\sigma_{r}\geq0$, where $r\leq\min(N_{h},N_{tr})$ is the rank of $\mathbb{S}$. Then, the POD basis $\mathbb{V}$ is obtained by extracting the first $N$ columns of $\mathbb{U}$ corresponding to the $N$ largest singular values as:
\begin{equation}
    \mathbb{V} = [ \boldsymbol{\zeta}_{1}|\cdot\cdot\cdot| \boldsymbol{\zeta}_{N}]. \label{eq:reduced_basis}
\end{equation}

\begin{figure}[h!]
\centering
\includegraphics[width=\linewidth]{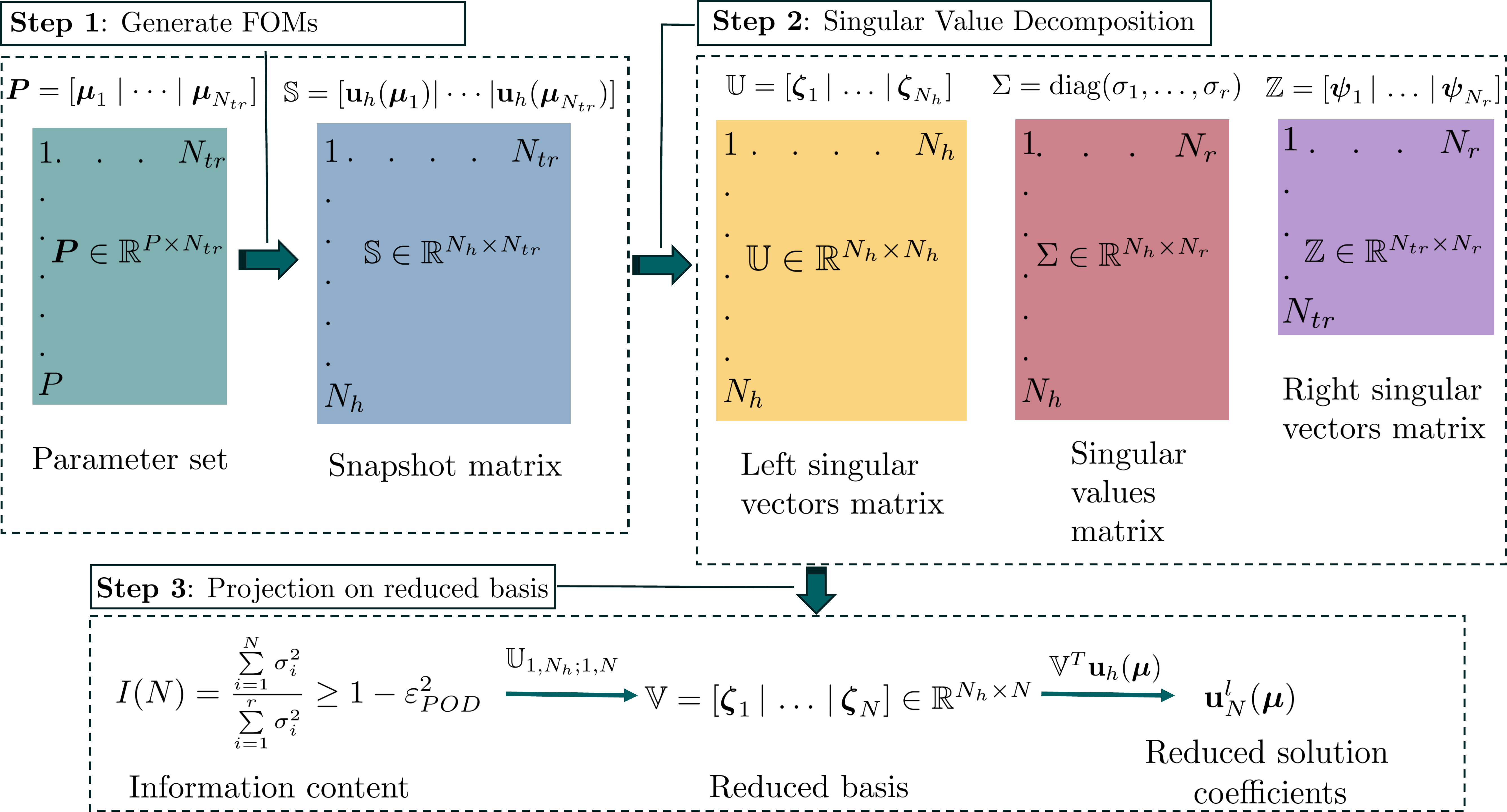}
\caption{Illustration of the standard POD procedure to construct a set of reduced basis functions for the approximation of the solution $\mathbf{u}_h(\boldsymbol{\mu})$.}
\label{fig:pod}
\end{figure}

The number of modes to retain can be chosen based on the relative information content:
\begin{equation}
    I(N) = \frac{\sum \limits_{i=1}^{N} \sigma_i^2}{\sum\limits_{i=1}^{r} \sigma_i^2} \geq 1 - \varepsilon_{POD}^2
\end{equation}
for a prescribed tolerance $\varepsilon_{\text{POD}}$. Once the reduced basis is constructed, the solution for a given parameters vector $\boldsymbol{\mu}$ can be approximated as
\begin{equation}\label{eq:rb_approx}
    \mathbf{u}_h(\boldsymbol{\mu}) \approx \mathbb{V}\mathbf{u}_{N}^l(\boldsymbol{\mu}),
\end{equation}
where $\mathbf{u}_{N}^l\in \mathbb{R}^{N}$ are the reduced solution coefficients. The latter can be obtained by first constructing offline an approximation of the parameters-to-reduced solutions map, and then evaluating this map online for a given $\boldsymbol{\mu}$ as it will be discussed in Section \ref{predictor}. The POD procedure is sketched out in Figure \ref{fig:pod}.

\subsection{Non-linear dimensionality reduction with deep learning}\label{autoencoder}
\begin{figure}[h!]
\centering
\includegraphics[width=\linewidth]{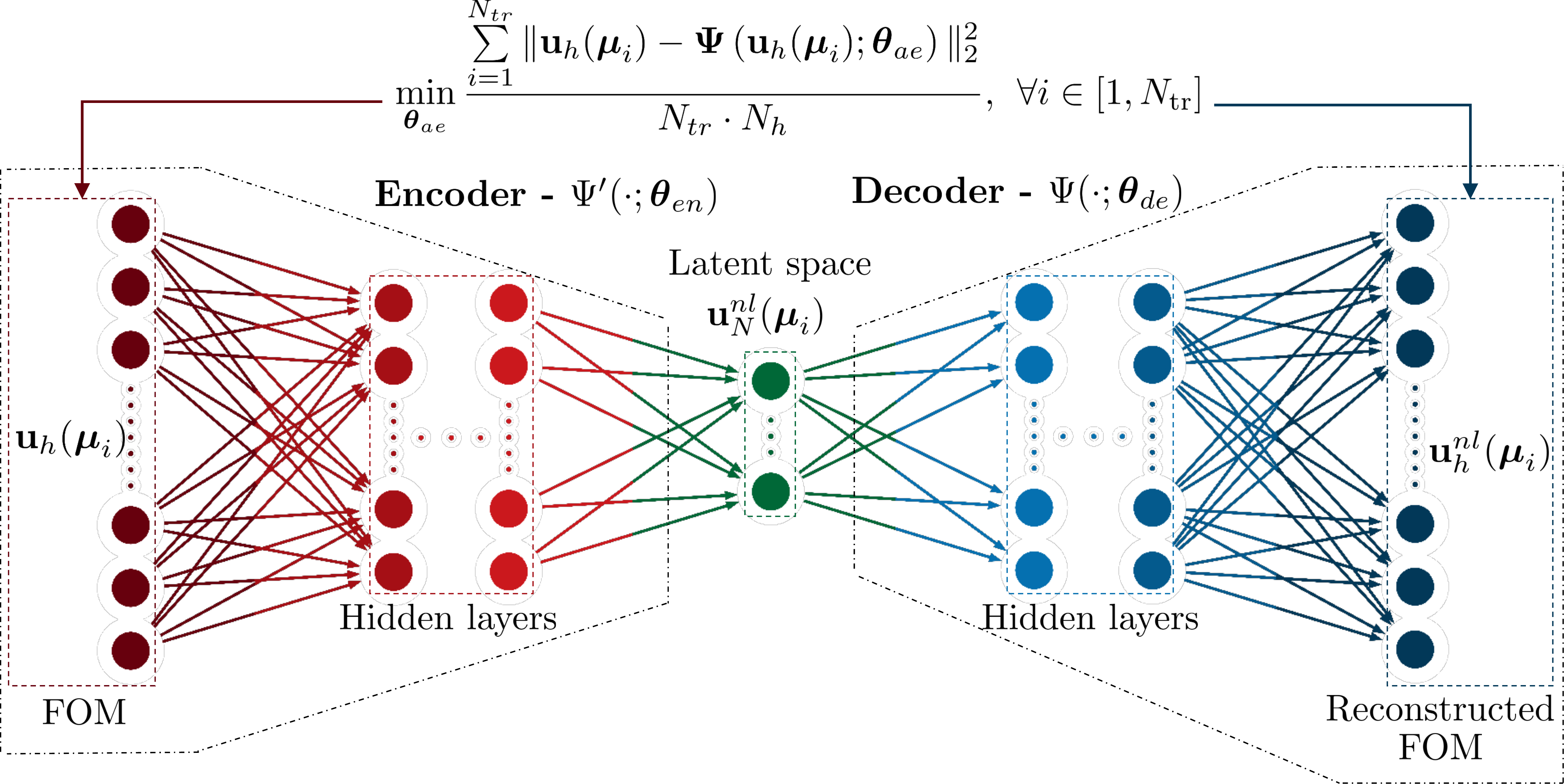}
\caption{Illustration of the training process for the autoencoder, with the encoder, the latent space and the decoder.}
\label{fig:autoencoder}
\end{figure}

As an alternative to the POD, a reduced solution space can be constructed based on non-linear dimensionality reduction techniques. The latter can employ deep learning (DL) as proposed in \cite{dlrom}. In the following we briefly review the dimension reduction with autoencoders, owing to it's non-intrusive nature and inherent capability to deal with nonlinearities. For this purpose, we define a non-linear mapping from the full-order space to the latent space, i.e. an encoder $\Psi^{\prime}(\cdot;\boldsymbol{\theta}_{en}) \colon \mathbb{R}^{N_{h}}\rightarrow\mathbb{R}^{N}$ with trainable parameters $\boldsymbol{\theta}_{en}$. Similarly, we define a decoder $\Psi(\cdot;\boldsymbol{\theta}_{de}) \colon \mathbb{R}^{N}\rightarrow\mathbb{R}^{N_{h}}$  with $\boldsymbol{\theta}_{de}$ being its trainable parameters. This is a non-linear mapping from the latent space to the full-order space. The composition of these maps forms the autoencoder $\boldsymbol{\Psi}(\cdot;\boldsymbol{\theta}_{ae})=\Psi\left(\Psi^{\prime}(\cdot;\boldsymbol{\theta}_{en});\boldsymbol{\theta}_{de}\right)$ with learnable parameters $\boldsymbol{\theta}_{ae} = \{\boldsymbol{\theta}_{en},\boldsymbol{\theta}_{de}\}$. The map is constructed in the offline phase by solving an optimization problem such that for $\boldsymbol{\mu} \in \mathcal{P}$ the reconstruction error is minimized:
\begin{equation}
    \delta_{N}(S_{h})\coloneqq \underset{\substack{\\\Psi^{\prime}\in C(S_{h},\mathbb{R}^{N})\\ \Psi\in C(\mathbb{R}^{N},V_{h})}}{\text{inf}}\,\underset{\mathbf{u}_{h}(\boldsymbol{\mu}) \in S_{h}}{\text{sup}}\|\mathbf{u}_{h}(\boldsymbol{\mu})-\boldsymbol{\Psi}(\mathbf{u}_{h}(\boldsymbol{\mu}))\|. \label{eq:nonlinear_kolmogorov_nwidth}
\end{equation}
Here $\delta_{N}(\cdot)$ denotes the non-linear Kolmogorov $N$-width, $N$ is the latent dimension of $S_{h}$, $S_{h} \subset V_{h}$ is the discrete solution manifold and $C(X,Y)$ is the collection of continuous maps from $X$ to $Y$. Here we employ neural networks in order to realize these mappings similar to \cite{dlrom}. It is remarked that the autoencoder learns an approximation of the identity operator over the solution manifold.
 As a first step, we prepare offline, the parameter samples and high fidelity data as in Eqs. \eqref{eq:parameter_matrix} and \eqref{eq:snapshot_matrix}, respectively. The autoencoder is trained to reconstruct the snapshots in Eq. \eqref{eq:snapshot_matrix} by minimizing a loss function. The type of loss function to use depends in general on the type of autoencoder and the specific application \cite{autoencoders}. Here, we consider the commonly used Mean-Squared-Error (MSE) although other types of loss functions are also possible. Therefore, the minimization problem reads:
\begin{equation}
    \min_{ \boldsymbol{\theta}_{ae}}\mathcal{L}_{ae}\left(\mathbf{u}_{h},\boldsymbol{\Psi}\left(\mathbf{u}_{h};\boldsymbol{\theta}_{ae}\right)\right)=\min_{ \boldsymbol{\theta}_{ae}} \dfrac{\sum\limits_{i=1}^{N_{tr}}\|\mathbf{u}_{h}(\boldsymbol{\mu}_{i})-\boldsymbol{\Psi}\left( \mathbf{u}_{h}(\boldsymbol{\mu}_{i});\boldsymbol{\theta}_{ae}\right)\|_{2}^{2}}{N_{tr}\cdot N_{h}}.\label{eq:autoencoder_opt}
\end{equation} 
Once the autoencoder has been trained, the latent representation of a solution can be obtained as:
\begin{equation} \label{eq:encoder_output}
   \mathbf{u}_{N}^{nl}(\boldsymbol{\mu}_{i}) = \Psi^{\prime}\left(\mathbf{u}_{h}(\boldsymbol{\mu}_{i});\boldsymbol{\theta}_{en}\right), \ i=1,\dots, N_{tr}.
\end{equation}
In this way the autoencoder provides a non-linear approximation of the full-order solution manifold in Eq. \eqref{eq:discrete_solution_manifold}.
The procedure is sketched out in Figure \ref{fig:autoencoder}. A parametric ROM can be obtained by constructing an additional approximation of the parameters-to-latent space map, as it will be further elaborated in Section \ref{predictor}.
\subsection{Approximation of parameter space - to - reduced space map}\label{predictor}
\begin{figure}[h!]
\centering
\includegraphics[width=0.65\linewidth]{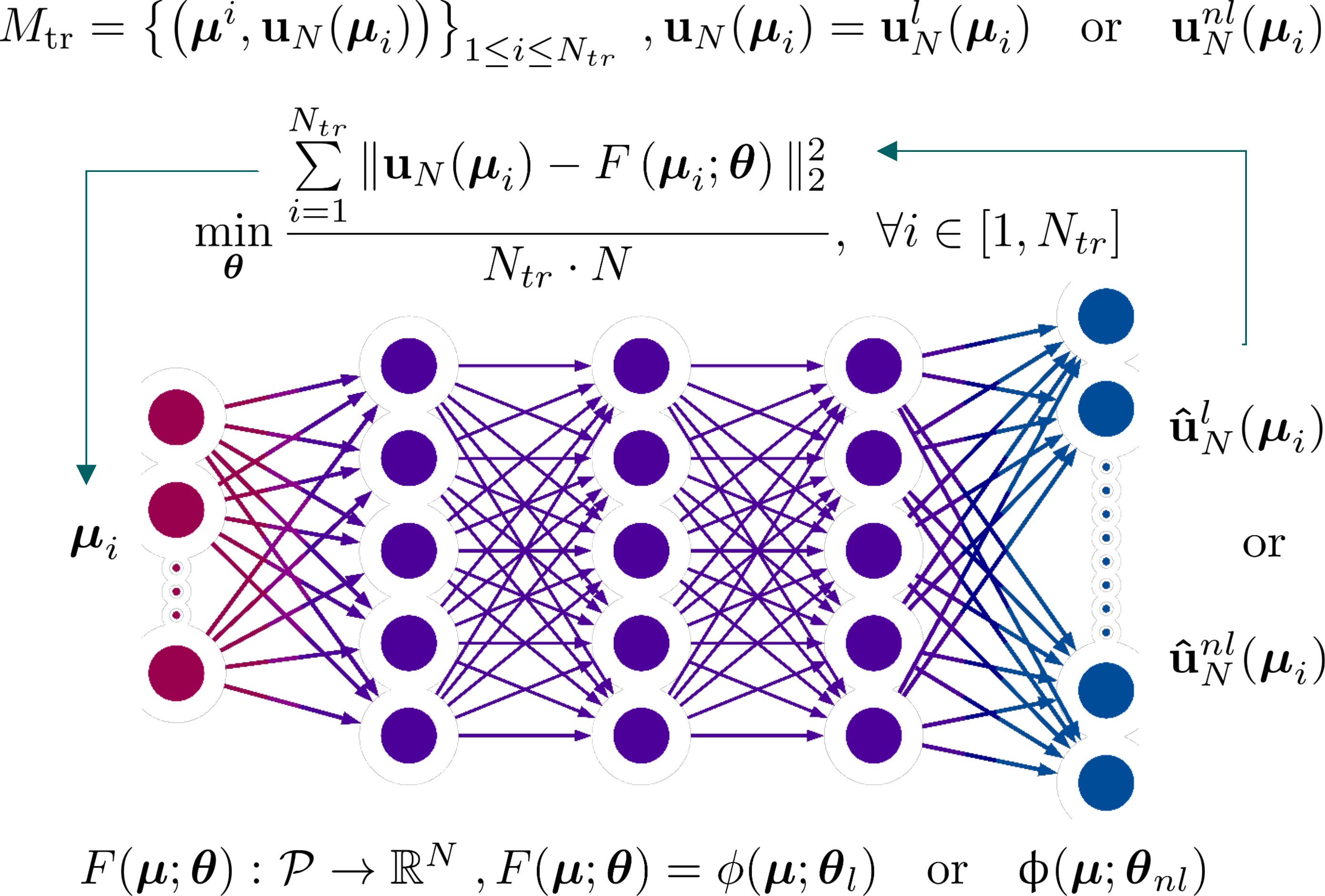}
\caption{Neural network approximation of the parameters-to-reduced space map.}
\label{fig:predictor}
\end{figure}

  After generating the reduced solution space with the POD or DL as discussed in Sections \ref{pod} and \ref{autoencoder}, accordingly, a parametric mapping $F(\boldsymbol{\mu}): \mathcal{P}\rightarrow \mathbb{R}^{N}$ between the parameter space and the reduced space should be found. For this task, parametric models based on neural network approximations can be chosen such that with optimal model parameters, one can predict for any $\boldsymbol{\mu} \in \mathcal{P}$, its corresponding solution vector in the reduced space. Here for POD-based ROMs, the model parameters are obtained by solving an optimization problem that minimizes a loss function $\mathcal{L}_{l}$ such that:
\begin{equation}
\min_{ \boldsymbol{\theta}_{l}}\mathcal{L}_{l}\left(\mathbf{u}_{N}^{l},\phi\left(\boldsymbol{\mu};\boldsymbol{\theta}_{l}\right)\right)=\min_{ \boldsymbol{\theta}_{l}} \dfrac{\sum\limits_{i=1}^{N_{tr}}\|\mathbf{u}_{N}^{l}(\boldsymbol{\mu}_{i})-\phi\left( \boldsymbol{\mu}_{i};\boldsymbol{\theta}_{l}\right)\|_{2}^{2}}{N_{tr}\cdot N},  \quad i=1,\dots,N_{tr}\label{eq:predictor_training_podrom}
\end{equation}
where the reduced solution coefficients are obtained by using the expression in Eq. \eqref{eq:rb_approx} as 
$\mathbf{u}_{N}^{l}(\boldsymbol{\mu}_{i})=\mathbb{V}^T\mathbf{u}_h(\boldsymbol{\mu}_{i})$ for $i=1,\dots,N_{tr}$, and $\phi(\cdot,\boldsymbol{\theta}_{l})$ is the chosen model with model parameters $\boldsymbol{\theta}_{l}$. 
Moreover, for DL-based ROMs the minimization problem reads:
\begin{equation}
\min_{ \boldsymbol{\theta}_{nl}}\mathcal{L}_{nl}\left(\mathbf{u}_{N}^{nl},\upphi\left(\boldsymbol{\mu};\boldsymbol{\theta}_{nl}\right)\right)=\min_{ \boldsymbol{\theta}_{nl}} \dfrac{\sum\limits_{i=1}^{N_{tr}}\|\mathbf{u}_{N}^{nl}(\boldsymbol{\mu}_{i})-\upphi\left( \boldsymbol{\mu}_{i};\boldsymbol{\theta}_{nl}\right)\|_{2}^{2}}{N_{tr}\cdot N}.
\label{eq:predictor_training_dlrom}
\end{equation}
Here $\upphi(\cdot,\boldsymbol{\theta}_{nl})$ is the chosen model with $\boldsymbol{\theta}_{nl}$ being the model parameters, $\mathcal{L}_{nl}$ being the function to be minimized and the $\mathbf{u}_{N}^{nl}(\boldsymbol{\mu}_{i})$ is the latent representation of the solution as in Eq. \eqref{eq:encoder_output}. The model is illustrated in Figure \ref{fig:predictor}.  
Finally, once the models are trained, predictions for unseen problem parameters $\boldsymbol{\mu} \in \mathcal{P}$ can be done with POD-based ROMs by first evaluating the constructed map $\phi$ to find an approximation of the solution in reduced space as:
\begin{equation}
    \mathbf{u}_N^l \approx {\hat{ \mathbf{u}}}_{N}^{l}(\boldsymbol{\mu}) = \phi(\boldsymbol{\mu};\boldsymbol{\theta}_{l}) ,
\label{eq:predictor_prediction_podrom}
\end{equation}
where $\mathbf{u}_N^l$ are the reduced solution coefficients as in Eq. \eqref{eq:rb_approx}. Thereafter, projecting the reduced solutions to the full order space provides an approximation of the solution based on Eq. \eqref{eq:rb_approx}:
\begin{equation}
\mathbf{u}_h(\boldsymbol{\mu}) \approx {\hat{ \mathbf{u}}}_{h}^{l}(\boldsymbol{\mu}) = \mathbb{V} {\hat{ \mathbf{u}}}_{N}^{l}(\boldsymbol{\mu}).
\label{eq:latent_reprojection_podrom}
\end{equation}
Similarly, for DL-based ROMs, first the evaluation of the constructed map $\upphi$ approximates the solution in latent space as in Eq. \eqref{eq:encoder_output} for given unseen parameters $\boldsymbol{\mu} \in \mathcal{P}$ as:
\begin{equation}
   \mathbf{u}_N^{nl} \approx \hat{\mathbf{u}}_{N}^{nl}(\boldsymbol{\mu}) = \upphi(\boldsymbol{\mu};\boldsymbol{\theta}_{nl}),
\label{eq:predictor_prediction_dlrom}
\end{equation}
which is then used to evaluate the decoder $\Psi$ in order to get an approximation of the full order solutions as:
\begin{equation}
   \mathbf{u}_h(\boldsymbol{\mu}) \approx {\mathbf{u}}_{h}^{nl}(\boldsymbol{\mu}) = \Psi\left( \hat{\mathbf{u}}_{N}^{nl}(\boldsymbol{\mu})\right) .
\label{eq:decoder_prediction_dlrom}
\end{equation}
In the following we consider the approximation of the parameters-to-reduced space map based on spline-activated NNs and KANs, while providing the necessary definitions for their construction.

\subsubsection{Spline-activated NNs}\label{splineNN}
The first model we will consider to construct the reduced parametric map can be viewed as an MLP. Such models are universal function approximators, where linear transformations and nonlinearities are treated separately \cite{uat}. They can be expressed as: 
\begin{equation}
    \text{NN}(\mathbf{x}) = (\mathbf{W}_{out} \circ \cdots \sigma \circ \mathbf{W}_{\ell} \circ \cdots \sigma\circ \mathbf{W}_1 \circ \sigma \circ \mathbf{W}_{in})\mathbf{x} \label{eq:mlp}
\end{equation}
where $\mathbf{W}_{\ell}$ is the matrix of the weights, i.e. trainable parameters, in the $\ell^{th}$ layer and 
$\sigma(\cdot)$ is the activation function, applied element-wise to the inner expression. Typically, these activation functions are fixed for an architecture and here we assume the same activation function at each neuron per layer, although different choices are in general also possible. Numerous activation functions exist \cite{400act,actbench}, while one of the most widely used is the hyperbolic tangent:
\begin{equation}
    tanh(x) = \dfrac{e^{x}-e^{-x}}{e^{x}+e^{-x}}. \label{eq:tanh}
\end{equation}
Note that the output range of $tanh(x)$ is $[-1,1]$, i.e. zero-centered, allowing for faster convergence compared to the sigmoidal-type functions with output range $[0,1]$ \cite{tanh}. Also Rectified Linear Unit (ReLU) functions have been observed to learn faster in deep networks with many layers \cite{deeplearning}. Nevertheless, the accuracy of a network might be affected by introduction of some amount of rigidity when fixing the activation functions. It shall be possible to mitigate this effect by increasing the complexity of the network. Moreover, parametric activation functions can increase the adaptability of a network and thus its approximation capability through additional trainable parameters. In this way, along with the weight matrix and the bias vector, the parameters of the activation functions are also learnable during the network training process. An example is parametric-ReLU (PReLU) \cite{prelu}, a variant of ReLU. A more generalized version is the Adaptive Piecewise Linear (APL) activation \cite{apl}. In \cite{deepsplinenetworks}, it is shown that a linear spline can outperform the aforementioned activation functions. Instead of assigning a single bias parameter to each neuron, the activation function is adjusted on a neuron-by-neuron basis based on a suitable parametrization. Therefore, this is the function of choice in this work to construct spline-activated networks for the approximation of the parameters-to-reduced space map.

\noindent Next, we briefly review the basic definitions for spline activation. According to \cite{deepsplinenetworks}, a gridded ReLU-based spline takes the form:
\begin{equation}
    \sigma(x) = b_{0} + b_{1}x + \sum\limits_{k=k_{\min}}^{k_{\max}}a_{k}(x-kT)_{+}\;,
    \label{eq:relu_spline_activation}
\end{equation}
where $b_{0},b_{1}$ and $a_{k}$ are learnable coefficients. The function is built on a uniform knot vector with $K=\{2n+1\mid n \in \mathbb{N}\}$ knots in total placed on a uniform grid of size $T$. The minimum and maximum knot indices are defined as $k_{\text{min}}=-(K-1)/2$ and $k_{\text{max}}=(K-1)/2$. A more computationally efficient and stable version of Eq. \eqref{eq:relu_spline_activation} takes the following form:
\begin{equation}
    \sigma(x) = 
\begin{cases} 
c_{k_{\min}} + \frac{1}{T}(c_{k_{\min}} - c_{k_{\min}-1})(x - k_{\min}T), & x \in (-\infty, k_{\min}T) \\
\sum\limits_{k=k_{\min}-1}^{k_{\max}+1} c_k \varphi_T(x - kT), & x \in [k_{\min}T, k_{\max}T] \\
c_{k_{\max}} + \frac{1}{T}(c_{k_{\max}+1} - c_{k_{\max}})(x - k_{\max}T), & x \in (k_{\max}T, \infty) 
\end{cases}. \label{eq:bspline_activation}
\end{equation}
 Here, the learnable parameters are the B-spline coefficients $\mathbf{c}=[c_{k_{\min}-1},c_{k_{\min}},...,c_{k_{\max}},c_{k_{\max}+1}]^{T} \in \mathbb{R}^{K+2}$. Moreover, the function $\varphi_{T}$ is the triangle-shaped B-spline:
\begin{equation}
    \varphi_T(x) = 
\begin{cases} 
1 - \left| \frac{x}{T} \right|, & -T \leq x \leq T \\
0, & \text{otherwise}
\end{cases}.
\end{equation}
Note that the first and last case in Eq. \eqref{eq:bspline_activation} correspond to extending the function linearly outside the interval $[k_{\min}T, k_{\max}T]$. 
We remark that both the gridded ReLU in Eq. \eqref{eq:relu_spline_activation} and the B-spline model in Eq. \eqref{eq:bspline_activation} have the same knots and number of degrees of freedom. They are mathematically equivalent, while the advantage of the representation in Eq. \eqref{eq:bspline_activation} is that there are no more than two active basis function at a given point.
For further details on the proof and training algorithm, we refer the reader to \cite{deepsplinenetworks}. We remark that when referring to spline-activated networks all numerical experiments discussed in Section \ref{sec:examples} employ B-spline activations formulated as in Eq. \eqref{eq:bspline_activation} unless specified otherwise.

\subsubsection{Kolmogorov Arnold Networks  (KANs)}\label{kan}
Next, we will consider KANs \cite{kan} to approximate the reduced parametric map. These are based on the Kolmogorov-Arnold representation theorem \cite{kat}. Similar to spline-activated networks, KANs are also based on functions that are parameterized as splines. Instead of the linear weights of an MLP in Eq. \eqref{eq:mlp}, each weight parameter is represented by a univariate function that is parameterized as a spline. Thus, KANs have parameterized 1D activation functions which are learnable, in contrast to the linear weight matrices in MLPs. The activations are a combination of two functions:
\begin{equation}
    \phi(x) = w_{b}\mathrm{b}(x) + w_{s}\mathrm{C}(x)\,, \label{eq:kan_act}
\end{equation}
where $\mathrm{C}(x)$ is the univariate version of the B-spline curve defined in Eq. \eqref{eq:bspline} and the coefficients, i.e. control points, of the B-spline curve in Eq. \eqref{eq:bspline} are the trainable parameters. For the function $\mathrm{b}(x)$ it holds:
\begin{equation}
    \mathrm{b}(x) = \text{silu}(x) = \dfrac{x}{1+e^{-x}} \,, \nonumber
\end{equation}
while $w_{b}$ and $w_{s}$ in Eq. \eqref{eq:kan_act} are the weighting factors for the above two functions and are trainable as well. These 1D functions live on the edges of the network and nodes are a junction for summing up contributions from different functions. In this way, KANs feature learnable activation functions on edges in contrast to MLPs with fixed activations on neurons and learnable weights on edges. Using the defined activations, an $l^{th}$ KAN layer can be expressed as:
\begin{equation}
    \mathbf{x}_{\ell+1} = \mathbf{\Phi}_{\ell}\mathbf{x}_{\ell}. \label{kan_layer}
\end{equation}
The above expression is analogous to an expression for the $\ell^{th}$ layer of an MLP, but with some modifications. Here, $\mathbf{\Phi}_{\ell} \in \mathbb{R}^{n^{\ell}_{o}\times n^{\ell}_{i}}$ is the function matrix associated to the $l^{th}$ KAN layer and has 1D activations as individual entries. With this, a deep Kolmogorov-Arnold network is the composition of multiple layers:
\begin{equation}
    \text{KAN}(\mathbf{x}) = (\mathbf{\Phi}_{out} \circ \cdots \circ \mathbf{\Phi}_{\ell} \circ \cdots \circ \mathbf{\Phi}_1 \circ \mathbf{\Phi}_{in})\mathbf{x}. \label{eq:kan}
\end{equation}
Here, linear transformations and nonlinearities are treated all together in $\mathbf{\Phi}_l$. The above representation is differentiable and training can be performed with back propagation in a similar manner as with MLPs. Similar to spline-activated NNs, the splines are evaluated on a precomputed grid. Coarse splines can be transferred to fine splines using grid extension techniques from \cite{kan}. We remark that here we consider only the MSE for the loss function in Eq. \eqref{eq:predictor_training_podrom}-\eqref{eq:predictor_training_dlrom}, although sparsity can also be enforced according to \cite{kan}. Owing to the capability of KANs to learn the compositional structure as well as approximate univariate functions, they can provide higher accuracy than MLPs for same or less learnable parameters in the context of small-scale problems. However, the training process of KANs usually takes more time because it includes recursive evaluation of B-splines that can be computationally more expensive than simple matrix multiplications. For a detailed discussion on KANs, we refer the reader to \cite{kan}. In the next section we will rely on both variants of spline-activated MLPs and KANs to construct the reduced parameteric map for POD- and DL-based ROMs, while their accuracy and efficiency will be assessed in comparison to standard architectures.

\section{Numerical examples}\label{sec:examples}
The ROM framework is benchmarked using three parameterized problems of varying complexity that are relevant for structural mechanics. The three examples are based on the model problem introduced in Eq. \eqref{eq:parametric_linear_elasticity}, while the setup for each example is described in the respective sections ahead. It should be noted that although the problems themselves are linear in nature, the solution manifold defined in Section \ref{sec:rom} (Eqs. \eqref{eq:exact_solution_manifold}, \eqref{eq:discrete_solution_manifold}) and thus the map between the parametric space and the solution space might be non-linear.

\noindent  In the following, two independent datasets are generated by sampling the parameter space using the Halton and Sobol sequencing algorithms implemented in SciPy \cite{scipy}, respectively. A major portion of the dataset generated using Halton sequencing is used for training and the remaining part is used for validation, while the partitioning for each example is mentioned in the followings sections. We note that a preliminary sample size study is carried out to select the training dataset size (Section \ref{crackedplate3}). Our investigations show that increasing the sample size above $N_{tr}=800$ has marginal effect on the accuracy. On the other hand, the complete dataset generated using Sobol sequencing is used for testing. The open-source Matlab library migfem \cite{migfem} with support for X-IGA is used in order to model the discontinuity due to the crack and compute the FOMs of the problem described in Section \ref{crackedplate}. Likewise, for the problems with inhomogeneous behavior (Sections \ref{annulus} and \ref{cube}), the FOM solutions are obtained using the toolbox PyIGA \cite{pyiga}. Pytorch \cite{pytorch} is used for all the network training and inference tasks. We compare the accuracy and efficiency of different models  using the offline/online computing times as well as the following error contributions evaluated based on the testing samples. For DL-based ROMs, the total error is defined as follows:
\begin{equation}
    \mathcal{E}_{\text{total}} = \dfrac{\sum\limits_{j=1}^{N_{te}}\|\mathbf{u}_{h}(\boldsymbol{\mu}_{j})-\Psi(\upphi(\boldsymbol{\mu}_{j}))\|_{\infty}}{N_{te}},
    \label{eq:total_error}
\end{equation}
and is bounded as \cite{dlrom}:
\begin{equation}
    \mathcal{E}_{\text{total}} \leq \mathcal{E}_{\text{recon}} + \mathcal{E}_{\text{param}},
\end{equation}
where $\mathcal{E}_{\text{recon}}$ is the reconstruction error arising due to the autoencoder's approximation of the identity operator and $\mathcal{E}_{\text{param}}$ is the parametric error introduced by the third network. The latter are expressed as:
\begin{equation}
     \mathcal{E}_{\text{recon}} = \dfrac{\sum\limits_{j=1}^{N_{te}}\|\mathbf{u}_{h}(\boldsymbol{\mu}_{j})-\Psi(\Psi^{\prime}(\mathbf{u}_{h}(\boldsymbol{\mu}_{j})))\|_{\infty}}{N_{te}}, \quad
    \mathcal{E}_{\text{param}} = \dfrac{\sum\limits_{j=1}^{N_{te}}\|\Psi^{\prime}(\mathbf{u}_{h}(\boldsymbol{\mu}_{j}))-\upphi(\boldsymbol{\mu}_{j})\|_{\infty}}{N_{te}}.
    \label{eq:proj_interp_error}
\end{equation}
Here $N_{te}$ denotes the number of test samples and $\boldsymbol{\mu}_{j}$ corresponds to $j$-th parameter sample for $j=1,\dots,N_{te}$. For POD-based ROMs, it should be noted that the encoder $\Psi'$ is simply replaced by $\mathbb{V}^{T}$, the decoder $\Psi$ by $\mathbb{V}$ and the third network $\upphi$ by $\phi$ to obtain the respective error contributions, where $\mathbb{V}$ is the reduce basis of Eq.~\eqref{eq:reduced_basis}. In order to limit the dependence of the results on the initial configuration and random initial guesses, we perform multiple initializations. Therefore, each network is trained 5 times independently and the training run giving the best performance on the validation set is used further. Here two different normalization schemes are used for training. For all examples, the inputs to the third network are normalized to $[-1,1]$ as:
\begin{equation}
    \boldsymbol{\bar{\mu}} = \dfrac{2\boldsymbol{\mu}-(\boldsymbol{\mu}_{\text{max}}+\boldsymbol{\mu}_{\text{min}})}{\boldsymbol{\mu}_{\text{max}}-\boldsymbol{\mu}_{\text{min}}},
    \label{eq:predictor_input_normalization}
\end{equation}
where $\boldsymbol{\mu}_{\text{max}}$ and $\boldsymbol{\mu}_{\text{min}}$ are the upper and lower bounds of the parameter domain. Our numerical investigations show that in particular standard networks are sensitive to how the output data is normalized. In most cases, spline-activated NNs and KANs perform best with raw data, while standard networks perform better when the output is normalized using the global mean and standard-deviation values of the training dataset as in \cite{chen2021physics}. For POD-based ROMs, this means:
\begin{equation}
    \bar{\mathbb{S}}_{N}^{l} = \dfrac{\mathbb{S}_{N}^{l} - \text{mean}(\mathbb{S}_{N}^{l})}{\text{std}(\mathbb{S}_{N}^{l})},
    \label{eq:global_normalization_podrom}
\end{equation}
with the reduced coefficients $\mathbb{S}_{N}^{l}$ obtained by projecting the snapshots matrix $\mathbb{S}$ in Eq. \eqref{eq:snapshot_matrix} onto the reduced space using Eq. \eqref{eq:rb_approx} . In a similar manner, for DL-based ROMs it holds:
\begin{equation}
    \bar{\mathbb{S}}_{N}^{nl} = \dfrac{\mathbb{S}_{N}^{nl} - \text{mean}(\mathbb{S}_{N}^{nl})}{\text{std}(\mathbb{S}_{N}^{nl})},
    \label{eq:global_normalization_dlrom}
\end{equation}
where the latent representation $\mathbb{S}_{N}^{nl}$ of the snapshots matrix $\mathbb{S}$ in Eq. \eqref{eq:snapshot_matrix} is obtained with Eq. \eqref{eq:encoder_output}. For both Eq. \eqref{eq:global_normalization_podrom} and Eq. \eqref{eq:global_normalization_dlrom}, $\text{mean}(\cdot)$ and $\text{std}(\cdot)$ stand for the global mean and global standard deviation of the matrix they operate on. It is also worth noting that, similar to the investigations in \cite{Chheda2026}, normalizing the data for training the autoencoders leads to no considerable differences in the results of the numerical examples studied here. Thus, for the sake of simplicity, all autoencoders are trained on non-normalized data. In the following numerical examples we use two configurations for computations: i) Configuration 1 with an Intel® Core™ Ultra 5 125U processor and 16 GB of DDR5 RAM, ii) Configuration 2 with an Intel® Core™ i9 14900K processor and 128 GB of DDR5 RAM. FOMs are generated using Configuration 1, while all  network training and inference is done on Configuration 2 unless specified otherwise. 

\subsection{2D edge cracked plate}\label{crackedplate}
\begin{figure}[h]
\centering
\includegraphics[width=0.35\linewidth]{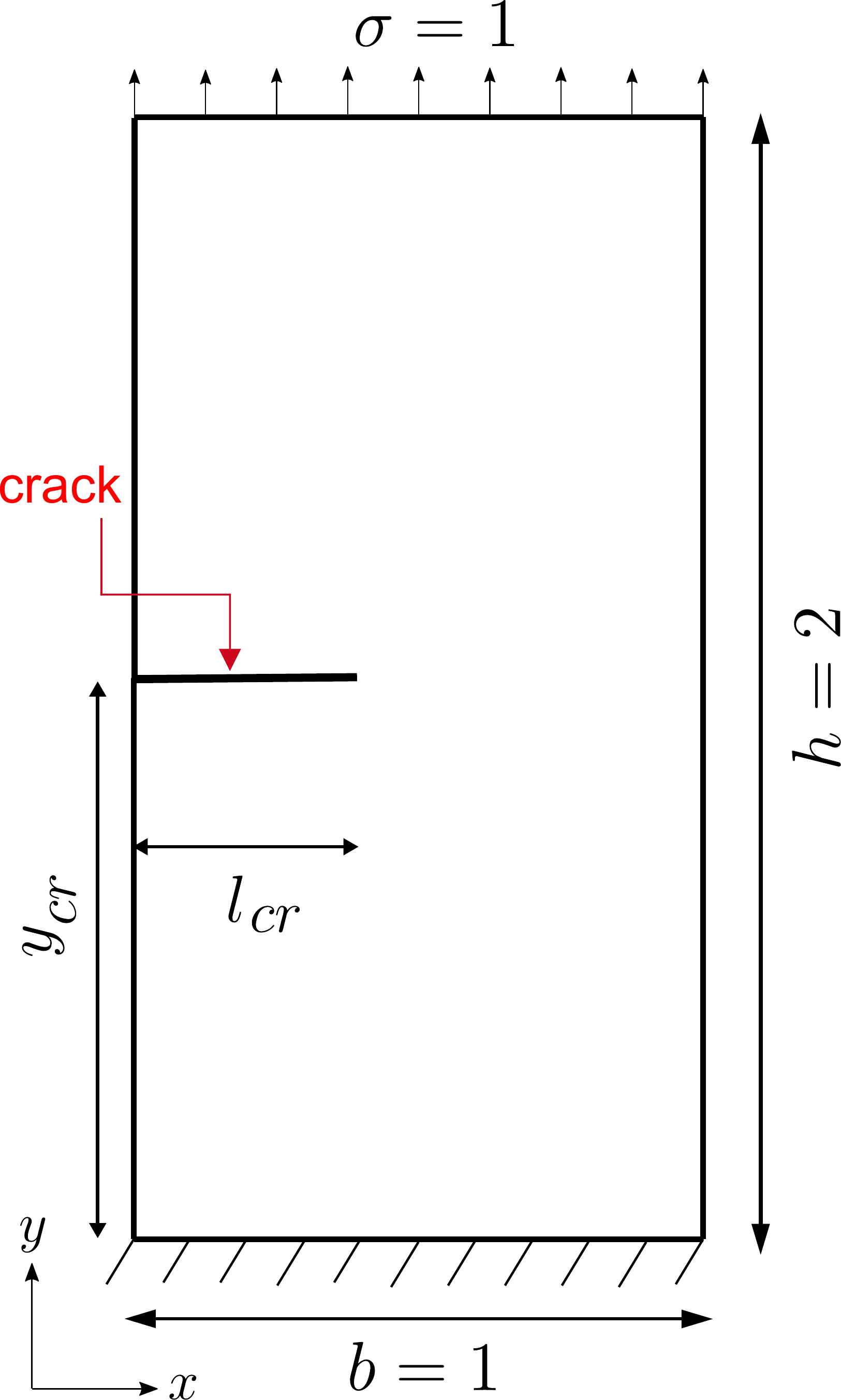}
\caption{Example \ref{crackedplate} Geometry and setup \cite{Chheda2026}.}
\label{fig:edge_cracked_plate_geometry}
\end{figure}

The first example is a two-dimensional problem in fracture mechanics. The domain is a two-dimensional rectangular plate with a crack on the left edge as shown in Figure \ref{fig:edge_cracked_plate_geometry}. The benchmark is adopted from \cite{migfem,chasapi2026}. The bottom edge is restricted from moving in $y$-direction, while an additional restriction on the movement in $x$-direction is applied on the lower left corner. A distributed load $\sigma = 1$ is applied to the top edge. The problem is parametrized similar to \cite{Chheda2026} using two material and two geometrical parameters, namely, the Young's modulus $E$, the Poisson's ratio $\nu$, the crack length $l_{cr}$ and the position of the crack along the $y$-axis $y_{cr}$. The domain is discretized using $23\times49$ cubic NURBS elements, i.e. $24\times50$ distinct knots in the $x-$ and $y-$ direction respectively. This results in ${N_{h}}=2375$ degrees of freedom in the whole domain. It should be noted that the fixed degrees of freedom are omitted as they are removed from the datasets before generating the ROMs. The CPU time to compute one FOM solution is on average 10 seconds (Configuration 1). In the following, the proposed ROM framework is benchmarked on two cases with increasing complexity and dimensionality of the parameterization. The reader is also referred to \cite{Chheda2026} for an elaborate comparison between POD- and autoencoder-based ROMs with standard networks for this benchmark. The training of all networks here is done with Configuration 2, and training times are mentioned in the respective subsections below.

\subsubsection{Three-dimensional parametrization}\label{crackedplate3}

\begin{figure}[h]
	\begin{subfigure}[b]{0.49\textwidth}
		\centering
		\includegraphics[width=\textwidth]{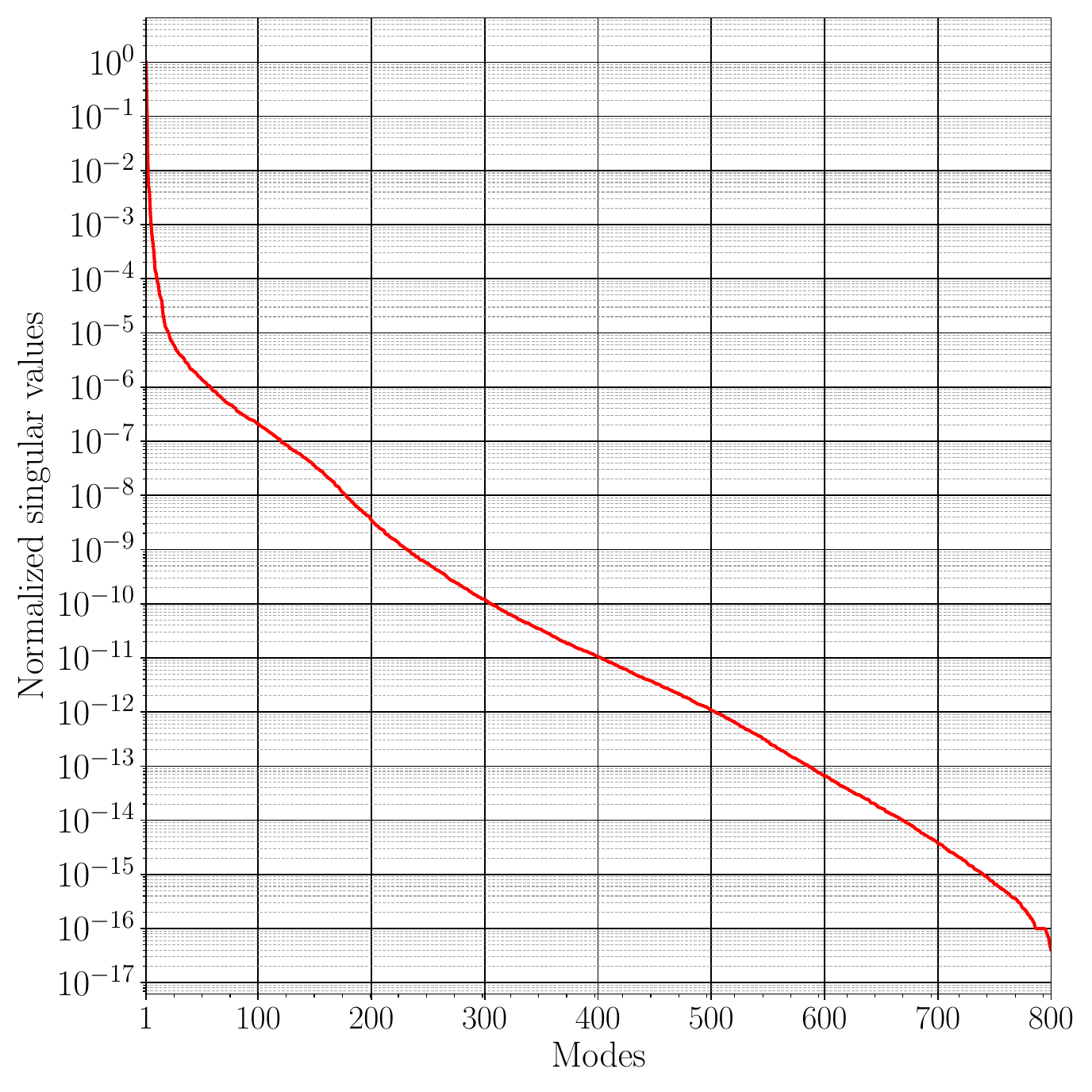}
		\caption{Singular values decay}
		\label{fig:edge_cracked_plate_3parameters_svd_decay}
	\end{subfigure}
	\begin{subfigure}[b]{0.49\textwidth}
		\centering
		\includegraphics[width=\textwidth]{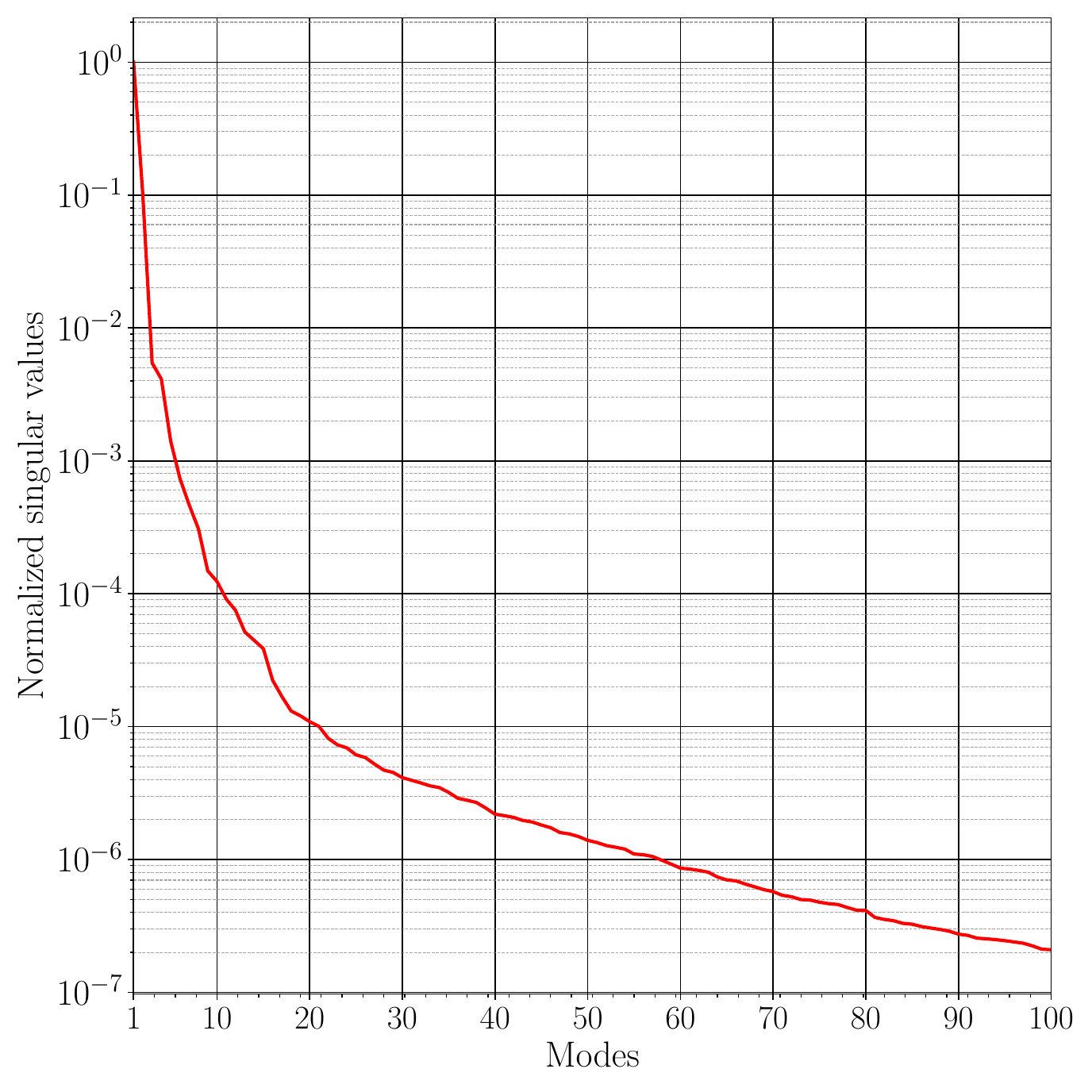}
		\caption{Singular values decay - close-up view}
		\label{fig:edge_cracked_plate_3parameters_svd_decay_zoomed_in}
	\end{subfigure}
	\caption{Example \ref{crackedplate3}: Singular values decay.}
	\label{fig:edge_cracked_plate_3parameters_svd}
\end{figure}

\noindent First, we consider three parameters $\boldsymbol{\mu} = [\mu_{1},\mu_{2},\mu_{3}] \equiv [l_{cr},E,\nu]$ varying in the space $\mathcal{P}  \in [0.3, 0.5] \times [900, 1100] \times [0.27,0.33]$ and the location of the crack fixed at $y_{cr} = 1$. We generate $900$ training samples using Halton sequencing, out of which the first $N_{tr}=800$ are used for training the networks and the next $100$ for validation. For testing, $N_{te}=500$ samples are generated with Sobol sequencing. As a first step, we construct POD-based ROMs to evaluate the proposed framework. Figure \ref{fig:edge_cracked_plate_3parameters_svd_decay} shows the decay of normalized singular values obtained by performing POD. The latter is performed on the snapshots matrix, which is generated using the training samples. Due to the fast decay of the singular values, it can be expected that the problem is reducible with linear projection. The first few modes that capture the maximum information are selected. This corresponds to $\varepsilon^{2}_{POD}=2\times10^{-9}$, effectively reducing the order of the problem from 2375 degrees of freedom to $N=15$. 

\begin{figure}[h]
	\begin{subfigure}[b]{0.49\textwidth}
		\centering
		\includegraphics[width=\textwidth]{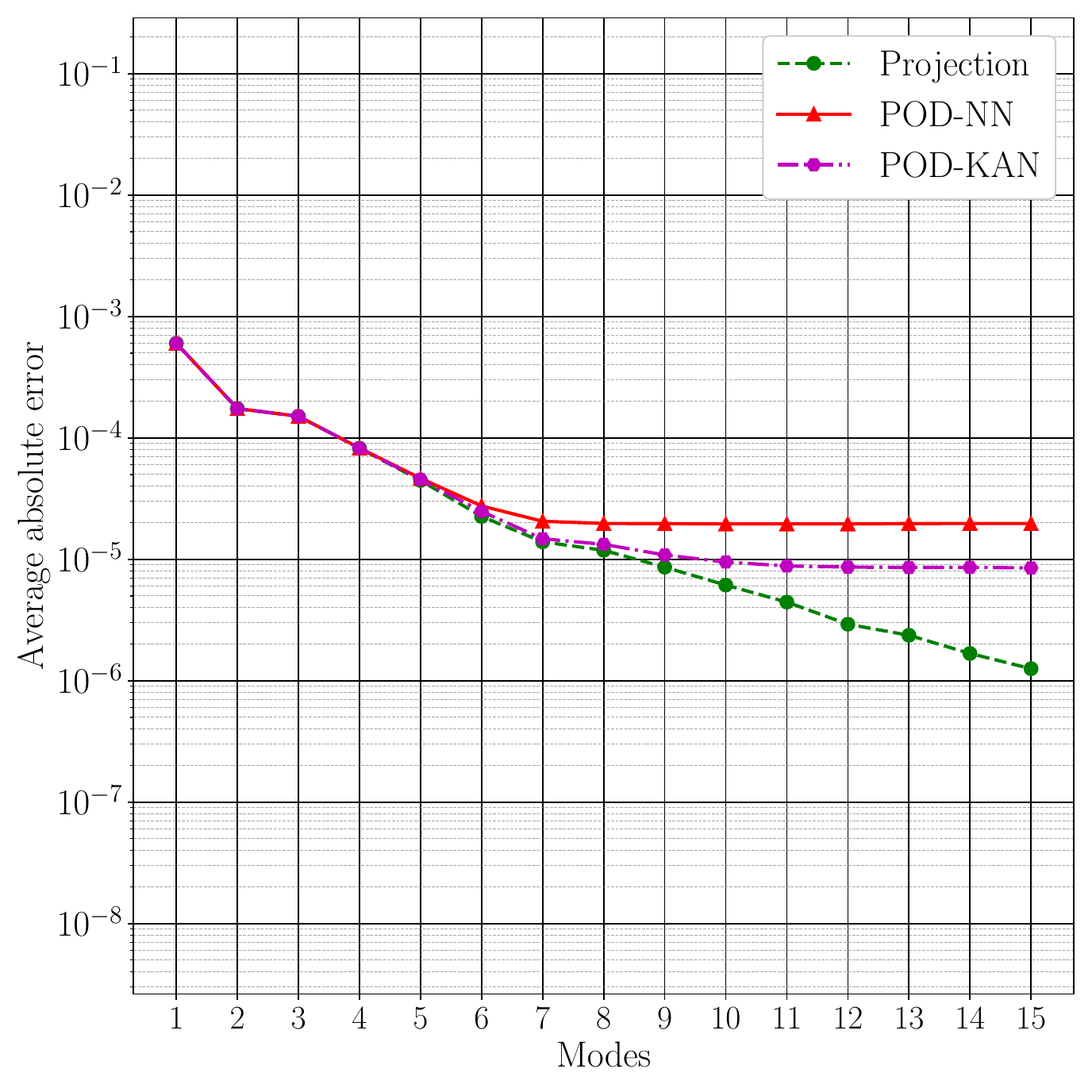}
		\caption{Total errors and projection error}
		\label{fig:edge_cracked_plate_3parameters_podml_total_error_comparison}
	\end{subfigure}
	\begin{subfigure}[b]{0.49\textwidth}
		\centering
		\includegraphics[width=\textwidth]{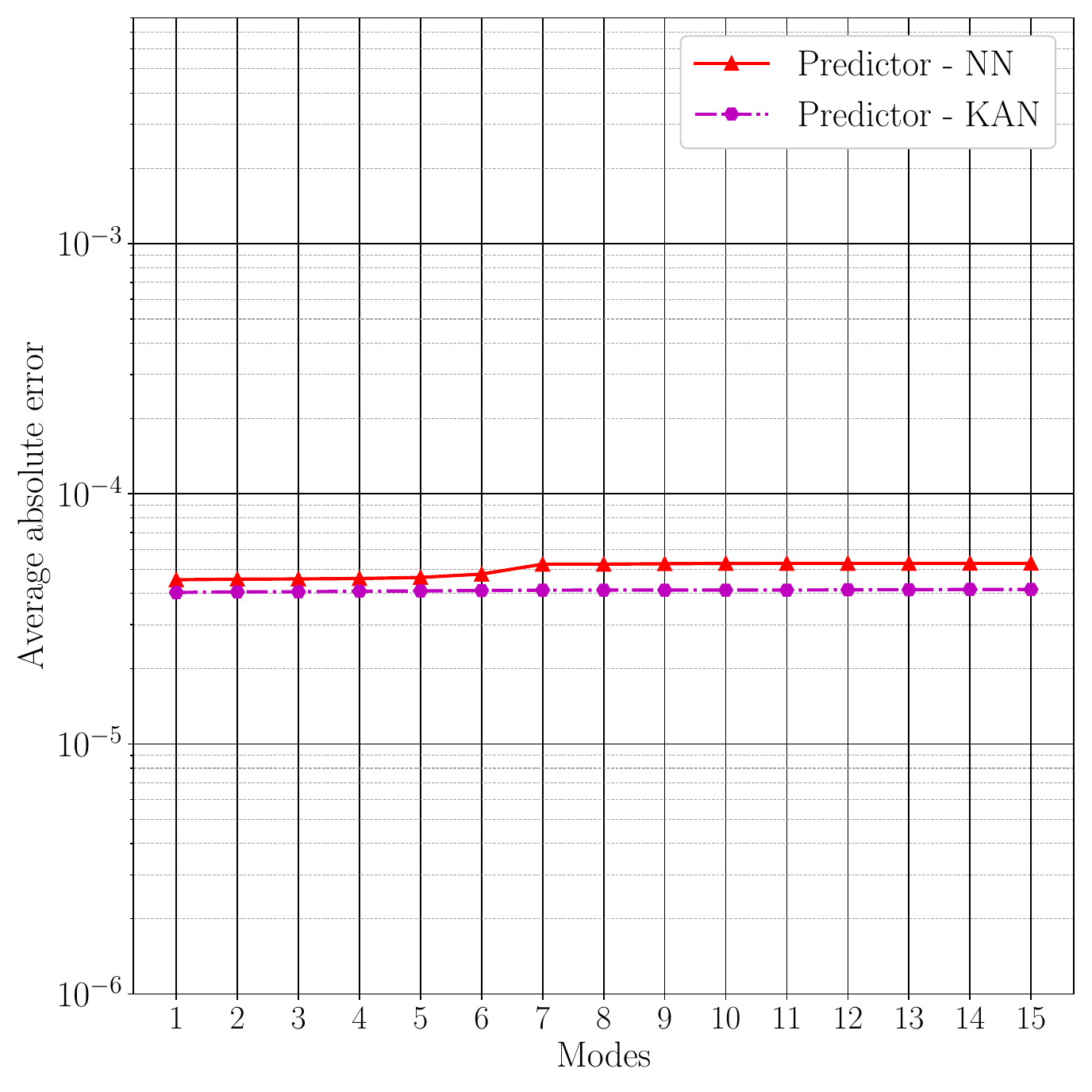}
		\caption{Parametric errors}
		\label{fig:edge_cracked_plate_3parameters_podml_interpolation_error_comparison}
	\end{subfigure}
	\caption{Example \ref{crackedplate3}: Total errors and parametric errors for POD-based ROMs.}
	\label{fig:edge_cracked_plate_3parameters_podml_error_comparison}
\end{figure}

Next, we perform the error analysis. Figure \ref{fig:edge_cracked_plate_3parameters_podml_total_error_comparison} shows the projection and total errors. The projection error reaches a value of $1.25\times10^{-6}$. We remark that the projection error is evaluated in a similar manner to the reconstruction error in Eq. \eqref{eq:proj_interp_error}. Both POD-KAN and POD-NN are able to regress the mapping between the two spaces resulting in a comparable order of magnitude. The KAN-based model is able to map the higher modes more accurately. Moreover, the parametric error of the predictor networks is shown in Figure. \ref{fig:edge_cracked_plate_3parameters_podml_interpolation_error_comparison}. It reaches a value of $4.15\times10^{-5}$, with KAN being slightly more accurate. The error in Figure \ref{fig:edge_cracked_plate_3parameters_podml_total_error_comparison} starts to stagnate earlier with NNs than with KAN. We remark that the training of the predictor networks is done without any explicit regularization term in the loss function. The inputs are normalized as in Eq. \eqref{eq:predictor_input_normalization}, while the output being here less sensitive to normalization is provided to the network without further processing. Both types of predictors are trained using the Levensberg-Marquardt (LM) algorithm \cite{LM} with the maximum damping parameter being $10^{20}$. Specific details about the network configuration of the two models and their CPU-times are summarized in Table \ref{tab:edge_cracked_plate_3parameters_pod_ml_architecture_&_cputimes}. For this particular example, the offline CPU-time for POD-KAN is lower than that for POD-NN, without compromising the accuracy. The online time for prediction of one FOM solution using 15 POD modes is $4.64 \times 10^{-4}$ s. It should be highlighted that POD-KAN achieves this accuracy with comparatively less trainable parameters as shown in Table \ref{tab:edge_cracked_plate_3parameters_pod_ml_architecture_&_cputimes}.

\begin{table}[h]
\caption{Example \ref{crackedplate3}: POD-based ROM architectures and CPU-times.}\label{tab:edge_cracked_plate_3parameters_pod_ml_architecture_&_cputimes}
\setlength{\tabcolsep}{2.5pt}
\begin{tabular*}{\textwidth}{@{\extracolsep\fill}lcccccc}
\toprule%
& \multicolumn{3}{@{}c@{}}{Configuration} & \multicolumn{2}{c}{CPU-times} \\\cmidrule{2-4}\cmidrule{5-6}%
Architecture & \shortstack{Layers\\\& Neurons/Nodes\footnotemark[1]\textsuperscript{,}\footnotemark[2]} & \shortstack{Activation\\function\footnotemark[3]} & Grid points & \shortstack{Offline\\per run} & \shortstack{Online\\per sample} \\
\midrule
NN   & $[3,15,15,15,15] - \mathbf{780}$ & Tanh             & -   & $\sim40$ s  & $5.37\times10^{-5}$ s\\
KAN  & $[3,5,15] - \mathbf{630}$  & cubic B-splines  & [3,3]  & $\sim25$ s & $3.37\times10^{-4}$ s\\
Re-projection  & -   & -   & -  & - & $1.19\times10^{-4}$ s\\
\botrule
\end{tabular*}
\footnotetext[1]{The first and last elements of $[\cdot]$ refer to the inputs and outputs, elements in the middle are the number of neurons in case of neural networks or number of nodes in case of KANs in the hidden layers.}
\footnotetext[2]{The number of trainable parameters is highlighted in bold.}
\footnotetext[3]{\emph{Activation function} is loosely used to describe the functions on the edges in KANs.}
\end{table}

\begin{figure}[h!]
	\begin{subfigure}[b]{0.49\textwidth}
		\centering
		\includegraphics[width=\textwidth]{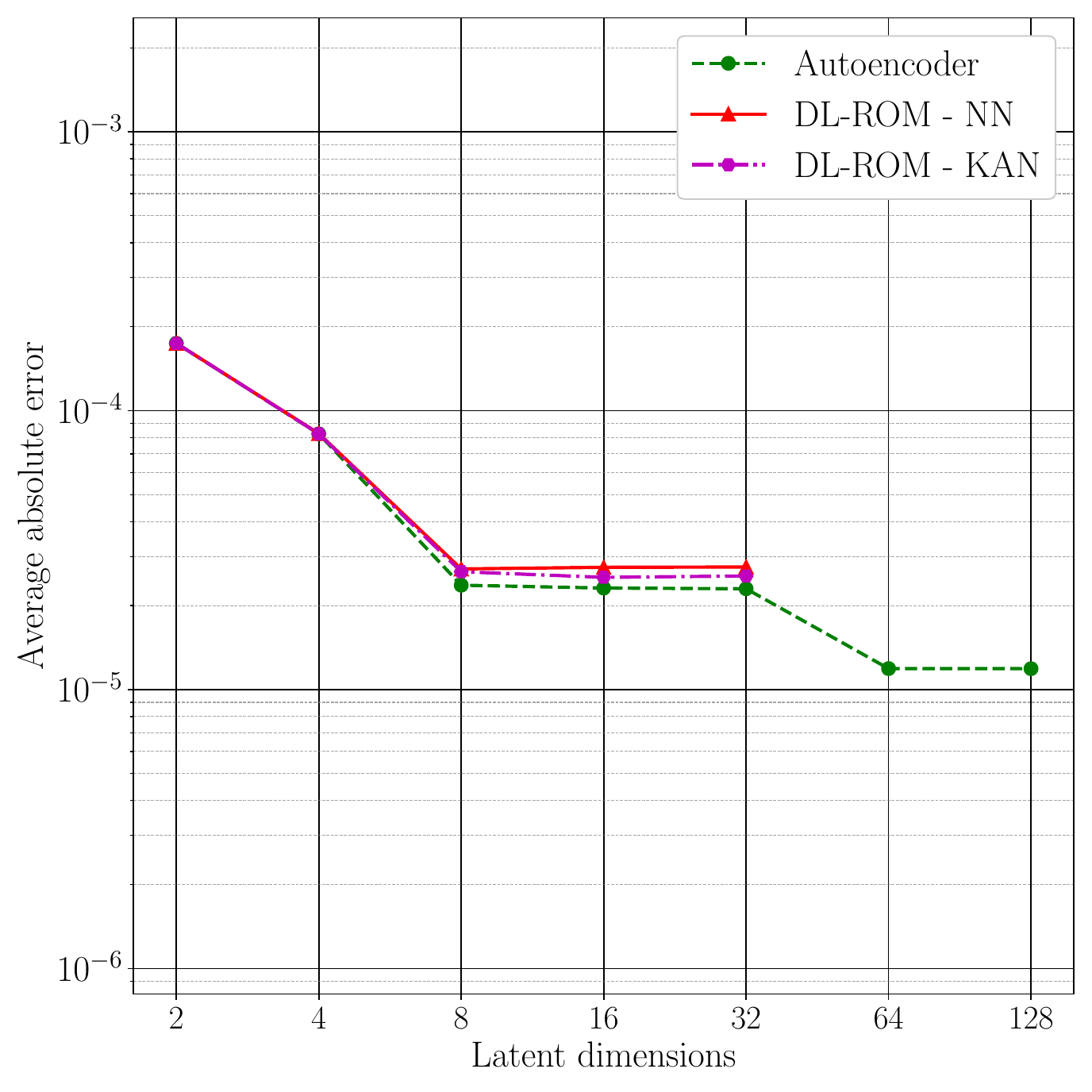}
		\caption{Total errors and reconstruction error}
		\label{fig:edge_cracked_plate_3parameters_dlrom_total_error_comparison}
	\end{subfigure}
	\begin{subfigure}[b]{0.49\textwidth}
		\centering
		\includegraphics[width=\textwidth]{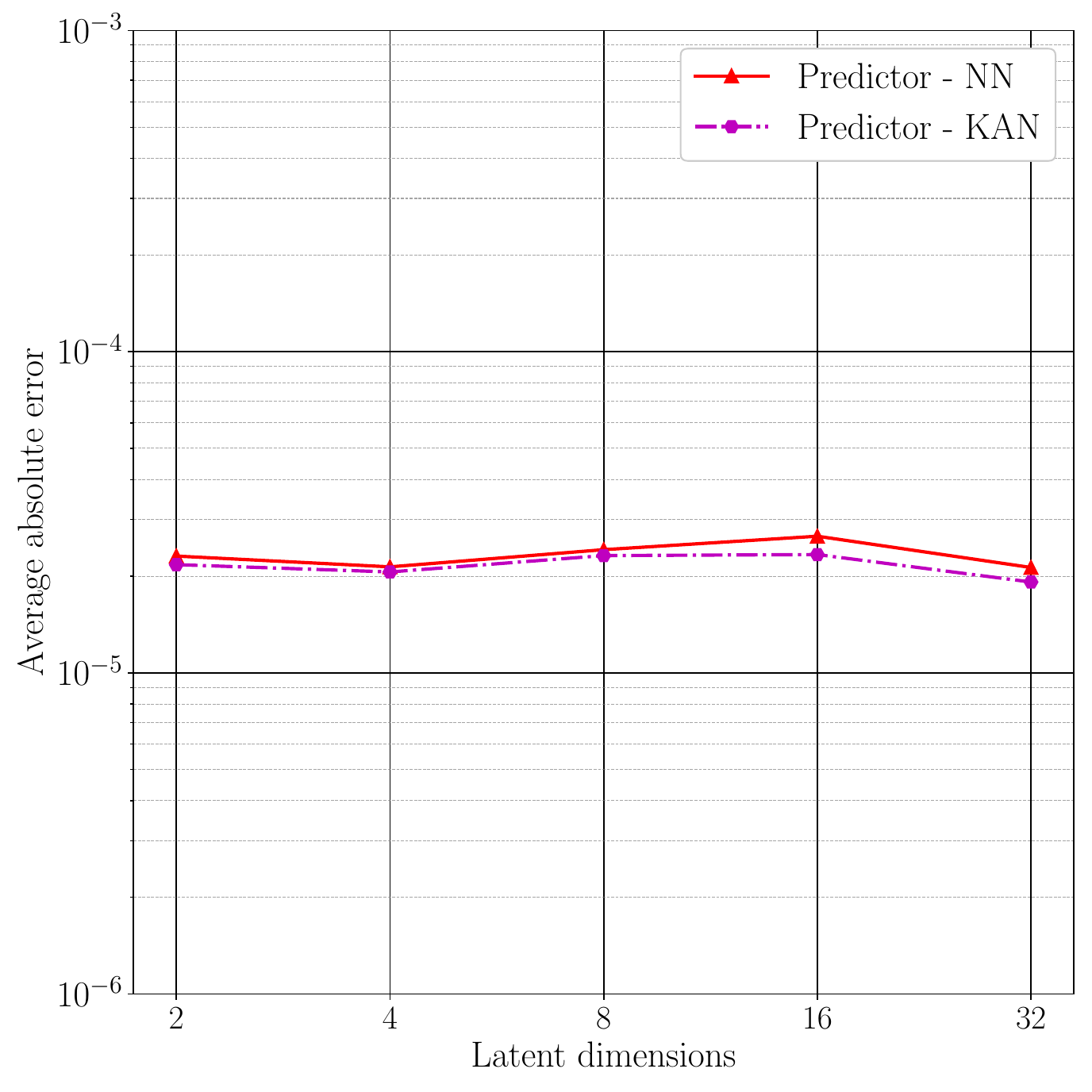}
		\caption{Parametric errors}
		\label{fig:edge_cracked_plate_3parameters_dlrom_interpolation_error_comparison}
	\end{subfigure}
	\caption{Example \ref{crackedplate3}: Total errors and parametric errors for different DL-based ROMs}
	\label{fig:edge_cracked_plate_3parameters_dlrom_error_comparison}
\end{figure}

\noindent Furthermore, we construct DL-based ROMs and perform the error analysis. We remark that although the solution manifold is linear, this example aims to validate the ROM framework for both POD- and DL-based ROMs. Figure \ref{fig:edge_cracked_plate_3parameters_dlrom_error_comparison} compares the accuracy for different architectures with increasing number of latent dimensions. 
The order of magnitude of the resulting errors is comparable to the POD-based ROMs. With increasing latent dimension, the error decreases slower in comparison to the POD-based approach. A more complex decoder architecture might mitigate this effect to some extent \cite{dlrom}. Moreover, it can be observed that the autoencoder reconstruction error dominates the total error for low dimensions of the latent space, such that the latter is almost identical for both cases. Note that further improvement of the reconstruction error is in principle possible, for example, by further adapting the autoencoder architecture and using ResNet \cite{resnet} type layers in the decoder, as already shown in \cite{Chheda2026}.
Another factor affecting the total error is the parametric error, i.e. the accuracy of the predictor network. Figure \ref{fig:edge_cracked_plate_3parameters_dlrom_interpolation_error_comparison} shows the comparison between NN and KAN. The errors do not change significantly with respect to latent dimensions, while the error with KAN is slightly lower for all latent dimensions. The lowest parametric error is observed for KAN at $N=32$ latent dimensions being $1.92 \times 10^{-5}$, while NN results in an error of $2.13\times10^{-5}$.
We remark that for all latent dimensions, the autoencoders are trained on non-normalized data, with AdamW \cite{adamw} for 9500 epochs. The weight-decay parameter is set to $10^{-4}$ and the initial learning rate is set to $10^{-2}$. The latter decays using the exponential learning rate scheduler with a multiplicative factor of $0.9997$. This is followed by LBFGS iterations for the next 500 epochs. 
Both NN- and KAN-based predictors were trained with identical setups as mentioned previously. 

\begin{figure}[H]
	\begin{subfigure}[b]{0.25\textwidth}
		\centering
		\includegraphics[width=\textwidth]{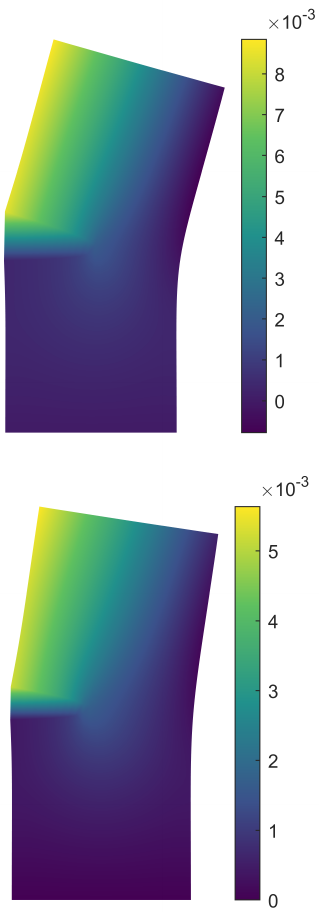}
		\caption{FOM}
		\label{fig:edge_cracked_plate_3parameters_dlrom_kan_fieldplot_fom}
	\end{subfigure}
	     \hfill
	\begin{subfigure}[b]{0.25\textwidth}
		\centering
		\includegraphics[width=\textwidth]{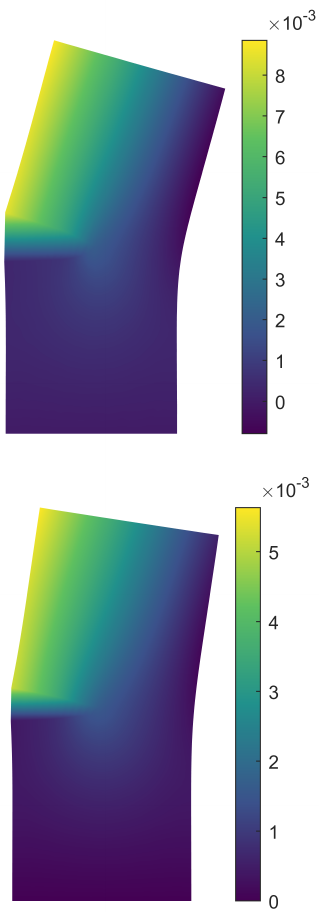}
		\caption{DL-ROM-KAN}
		\label{fig:edge_cracked_plate_3parameters_dlrom_kan_fieldplot_dlromkan}
	\end{subfigure}
    \hfill
    \begin{subfigure}[b]{0.24\textwidth}
		\centering
		\includegraphics[width=\textwidth]{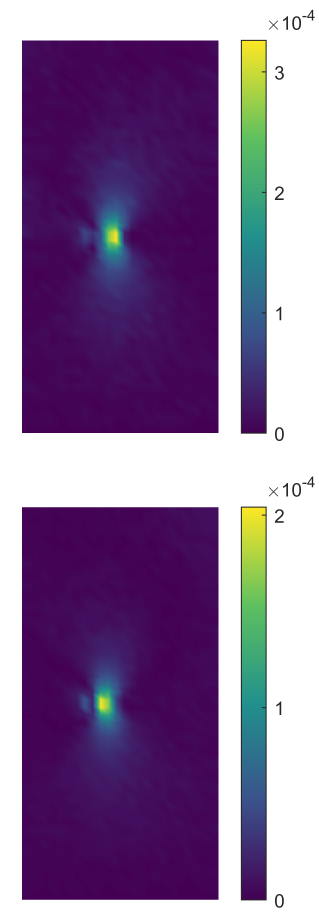}
		\caption{Absolute error}
		\label{fig:edge_cracked_plate_3parameters_dlrom_kan_fieldplot_abserror}
	\end{subfigure}
	\caption{Example \ref{crackedplate3}:  Comparison between FOM and DL-ROM-KAN solutions, along with absolute point-wise difference for vertical displacements and two different parameter samples $(l_{cr},E,\nu) = (0.499, 900.781, 0.316)$ (top), $(l_{cr},E,\nu) = (0.300, 1099.218, 0.288)$ (bottom). The color maps refer to the $y$-displacement. The deformation of the plate is the total deformation amplified with a factor of 30.}
	\label{fig:edge_cracked_plate_3parameters_dlrom_kan_fieldplot}
\end{figure}

The offline/online CPU-times and details on the individual architectures for the models with $N=2$ latent dimensions can be found in Table \ref{tab:edge_cracked_plate_3parameters_dlrom_architecture_&_cputimes}. It takes approximately $3.97 \times 10^{-4}$ s for prediction of one full solution using DL-ROM-KAN. Note that the offline training time is higher in case of KANs, but the number of required trainable parameters is lower than NNs. The latter are depicted in Table \ref{tab:edge_cracked_plate_3parameters_dlrom_network_parameters}. With the exception of the case with $N=16$ and $N=32$, KANs require no more than half the number of parameters to achieve comparable or higher accuracy. For high latent dimensions, the training time for the autoencoder increases. Moreover, the training time of NN and KAN for $N=32$ latent dimensions increases to approximately 160 seconds and 180 seconds, respectively. The inference times, however, remain similar with increasing latent dimension. Figure  \ref{fig:edge_cracked_plate_3parameters_dlrom_kan_fieldplot} shows the solution of the FOM and DL-based ROM with KAN using $N=2$ latent dimensions. The vertical displacement field is plotted on the deformed configuration. The point-wise absolute error between the two solutions is in the order of $10^{-4}$.

\begin{table}[h]
\caption{Example \ref{crackedplate3}: Number of network parameters}\label{tab:edge_cracked_plate_3parameters_dlrom_network_parameters}
\begin{tabular*}{\textwidth}{@{\extracolsep\fill}lcccccc}
\toprule%
& \multicolumn{5}{@{}@{}c@{}@{}}{Latent dimensions} \\\cmidrule{2-6}%
 & 2 & 4 & 8 & 16 & 32 \\
\midrule
NN              & 572  & 604   & 1088  & 1256  & 1592\\
KAN             & 225 & 315   & 495     & 1197  & 1575\\
\botrule
\end{tabular*}
\end{table}

\begin{table}[h!]
\caption{Example \ref{crackedplate3}:  DL-based models and CPU-times for $N=2$.}\label{tab:edge_cracked_plate_3parameters_dlrom_architecture_&_cputimes}
\setlength{\tabcolsep}{2.5pt}
\begin{tabular*}{\textwidth}{@{\extracolsep\fill}lcccccc}
\toprule%
& \multicolumn{3}{@{}c@{}}{Configuration} & \multicolumn{2}{c}{CPU-times} \\\cmidrule{2-4}\cmidrule{5-6}%
\shortstack{Architecture} & \shortstack{Layers\\\& Neurons\footnotemark[1]} & \shortstack{Activation\\function\footnotemark[2]} & Grid points & \shortstack{Offline\\(per run)} & \shortstack{Online\\(per sample)} \\
\midrule
Autoencoder       & $[2375,2,2375]$          & -     & $\sim80$ s & $7.496\times10^{-5}$ s\\
NN  & $[3,15,15,15,2]$   & Tanh              & -     & $\sim5$ s & $6.42\times10^{-5}$ s\\
KAN   & $[3,5,2]$      & cubic B-splines   & $[5,5]$   & $\sim10$ s & $7.56\times10^{-4}$ s\\
\botrule
\end{tabular*}
\footnotetext[1]{The first and last elements of $[\cdot]$ refer to the inputs and outputs, elements in the middle refer to number of neurons per hidden layer.}
\footnotetext[2]{\emph{Activation function} is loosely used to describe the functions on the edges in case of KANs.}
\end{table}

\subsubsection{Four-dimensional parametrization}\label{crackedplate4}
\begin{figure}[H]
	\begin{subfigure}[b]{0.49\textwidth}
		\centering
		\includegraphics[width=\textwidth]{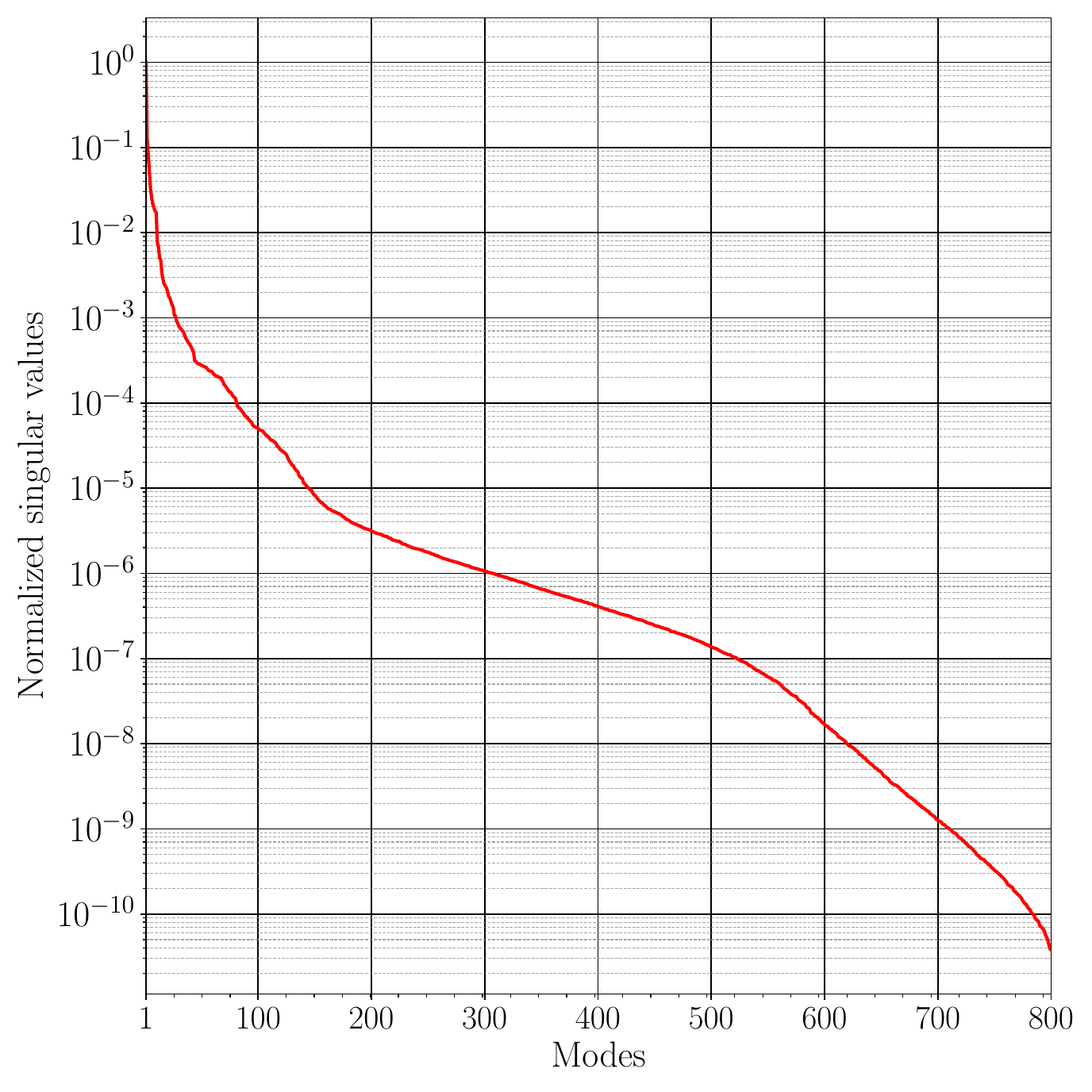}
		\caption{Singular values decay}
		\label{fig:edge_cracked_plate_4parameters_svd_decay}
	\end{subfigure}
	\begin{subfigure}[b]{0.49\textwidth}
		\centering
		\includegraphics[width=\textwidth]{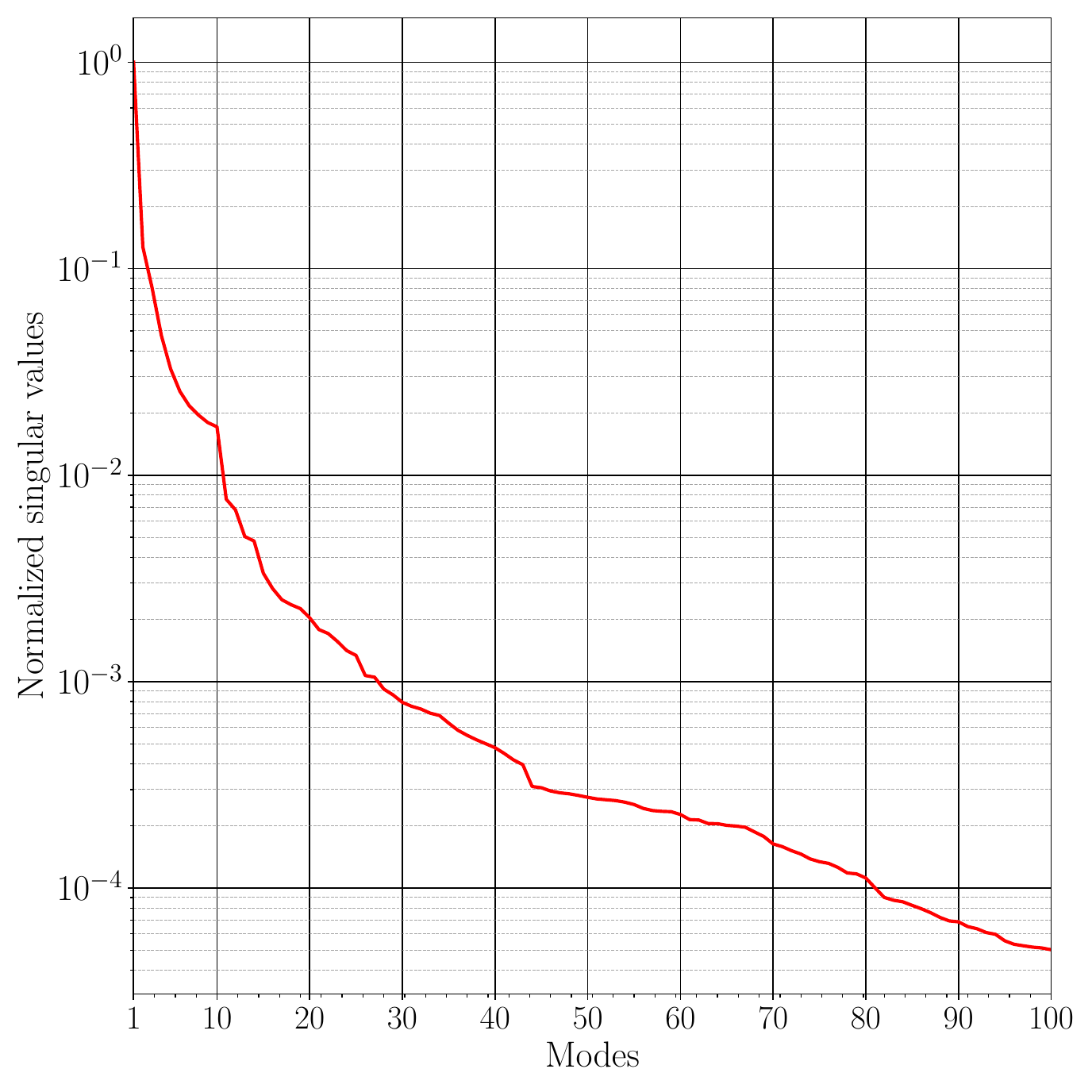}
		\caption{Singular values decay - close-up view}
		\label{fig:edge_cracked_plate_4parameters_svd_decay_zoomed_in}
	\end{subfigure}
	\caption{Example \ref{crackedplate4}: Singular values decay}
	\label{fig:edge_cracked_plate_4parameters_svd}
\end{figure}

In the following, we will consider a four-dimensional parameterization. The position of the crack is variable in this case, thus adding one more parameter to the parameter space, i.e., $\boldsymbol{\mu} = [\mu_{1},\mu_{2},\mu_{3},\mu_{4}]\equiv [y_{cr}, l_{cr},E,\nu]$ with $\mathcal{P} \in [0.85,1.15] \times [0.3, 0.5] \times [900, 1100] \times [0.27,0.33]$. Similar to Section \ref{crackedplate3}, we generate $900$ training samples using Halton sequencing, out of which the first $N_{tr}=800$ are used for training the networks and the next $100$ for validation. Again, $N_{te}=500$ samples are generated with Sobol sequencing for testing. First, we construct POD-based ROMs. Figure \ref{fig:edge_cracked_plate_4parameters_svd} shows that, the singular values decay is slower for this case than for Example \ref{crackedplate3}. The first $N=15$ modes cover $99.99492\%$ of the information content with $\varepsilon^{2}_{POD}=5.0\times10^{-5}$.

\begin{figure}[h]
	\begin{subfigure}[b]{0.49\textwidth}
		\centering
		\includegraphics[width=\textwidth]{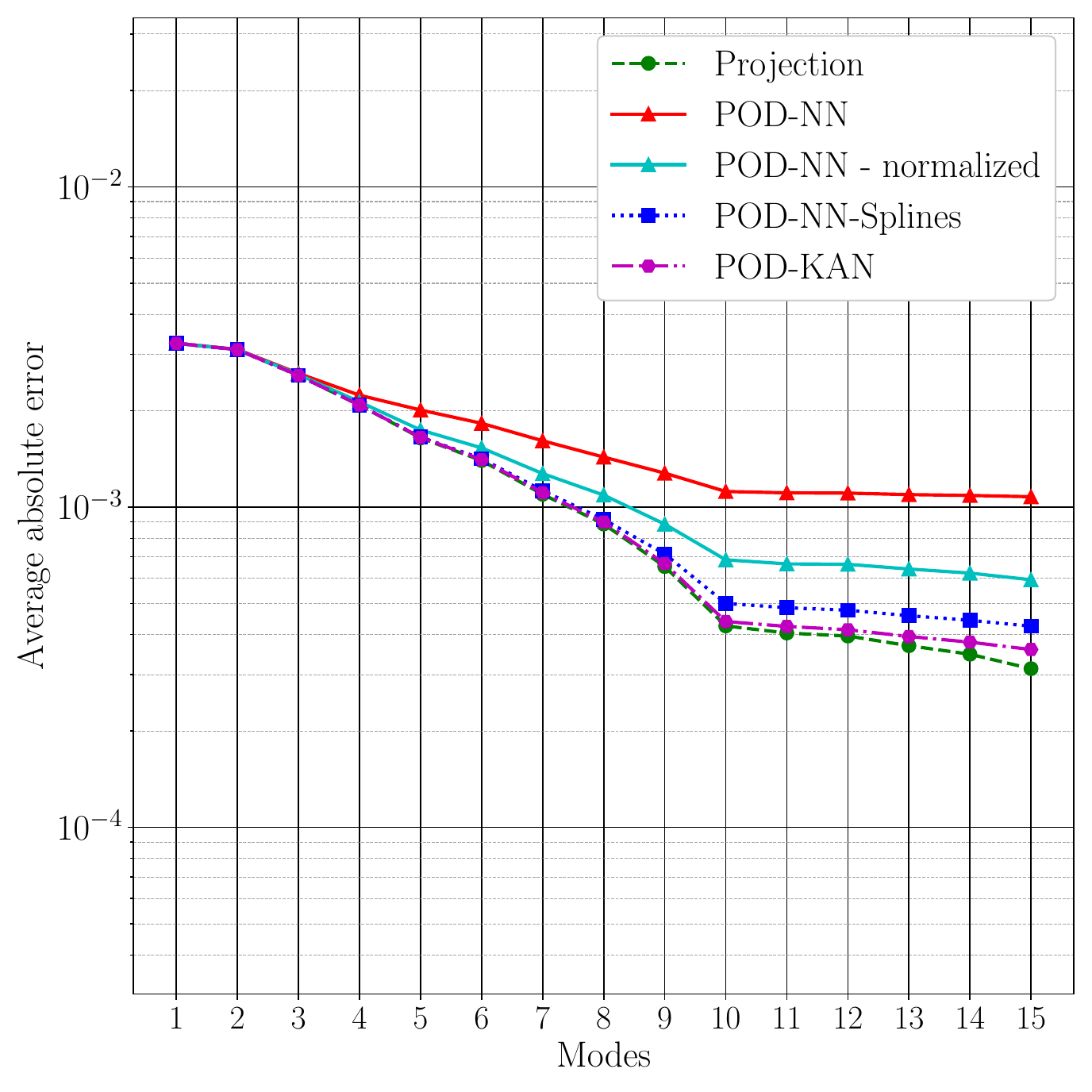}
		\caption{Total errors and projection error}
		\label{fig:edge_cracked_plate_4parameters_podml_total_error_comparison}
	\end{subfigure}
	\begin{subfigure}[b]{0.49\textwidth}
		\centering
		\includegraphics[width=\textwidth]{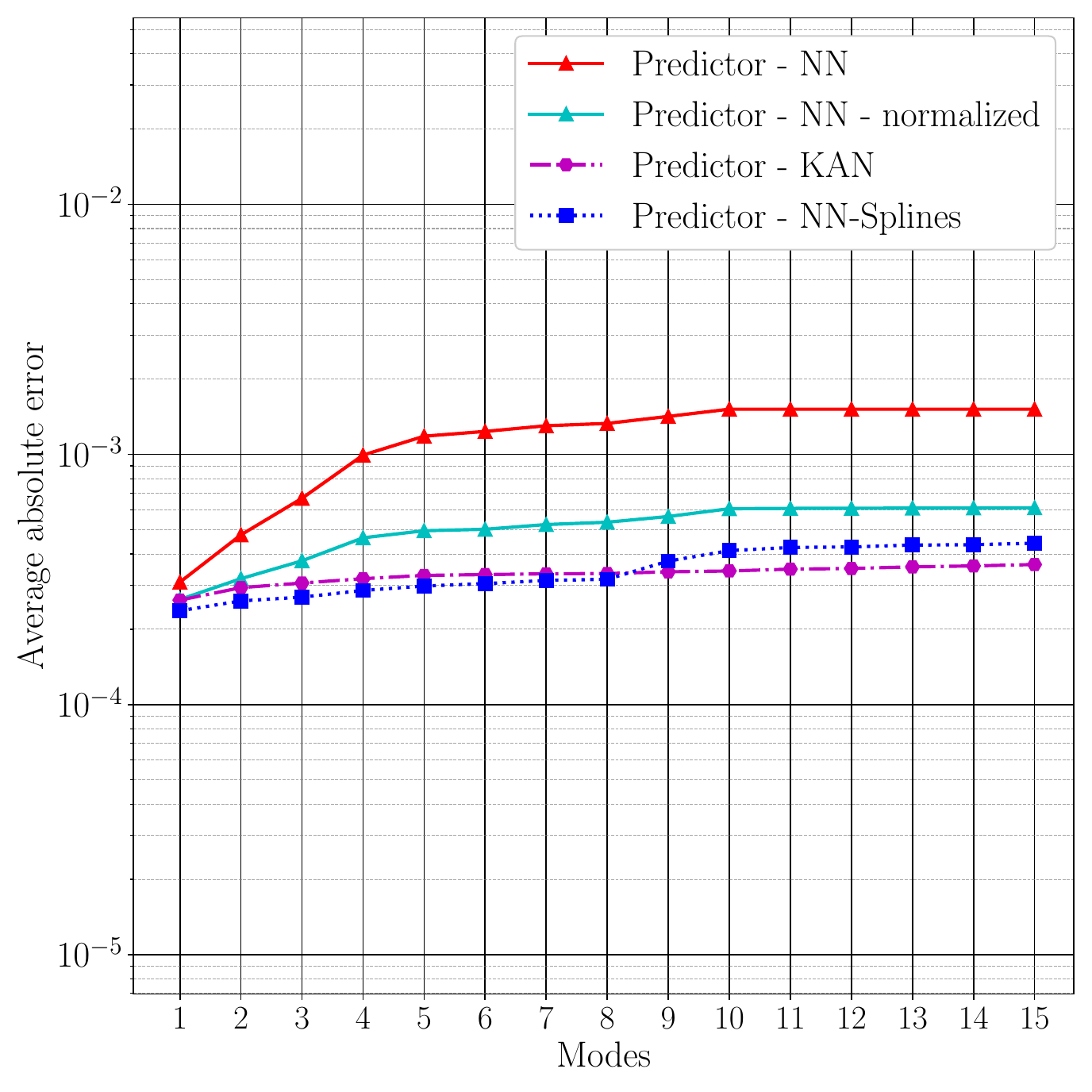}
		\caption{Parametric errors}
		\label{fig:edge_cracked_plate_4parameters_podml_interpolation_error_comparison}
	\end{subfigure}
	\caption{Example \ref{crackedplate4}: Total errors and parametric errors for different POD-based ROMs.}
	\label{fig:edge_cracked_plate_4parameters_podml_error_comparison}
\end{figure}

We will now consider both spline-activated NNs and KANs to construct the parametric ROMs. The error analysis shows that the projection error for $N=15$ modes reaches a value of $3.15\times10^{-4}$, which is almost two orders of magnitude higher than that for the previous case with 3D-parameterization. Thus, the lower bound of the total error for any POD-based ROM is expected to be comparatively higher for the same number of modes. Figure \ref{fig:edge_cracked_plate_4parameters_podml_total_error_comparison} shows that KAN-based ROMs and spline-activated NNs (NN-Splines) have higher accuracy than standard neural networks. The total errors of both spline-based ROMs are very similar with values of $3.59\times10^{-4}$ and $4.24\times10^{-4}$, respectively. These errors are very close to the projection error, while POD-NN reaches a total error of $1.078\times10^{-3}$. The error of standard NNs can be improved to some extent with data normalization (Eq.~\eqref{eq:global_normalization_podrom}) reaching a total error of $5.934\times10^{-4}$. It should be noted that our investigations have shown that normalizing the output data for training KANs and NN-Splines leads to lower accuracy if the grid ranges of the splines are not adjusted according to the span of the normalized data.

Table \ref{tab:edge_cracked_plate_4parameters_podml_architecture_&_cputimes} summarizes the computation times for training and inference of the ROMs. KAN-based models provide slightly higher accuracy than the spline-activated NNs at all modes, with negligible increase in training time. It takes on average $3.11 \times 10^{-4}$ s to predict one full solution with the KAN-based model. Note that all networks are trained for 5000 epochs in total. For the first 4000 epochs we use AdamW without any weight decay, initial learning rate $0.01$ along with exponential learning rate scheduler with a factor of $0.9993$. LBFGS is used for the remaining 1000 epochs. For KAN, the grid of each layer is updated every 2000 epochs according to the inputs to the corresponding layer.

\begin{table}[h!]
\caption{Example \ref{crackedplate4}: POD-based ROM architectures and CPU-times. }\label{tab:edge_cracked_plate_4parameters_podml_architecture_&_cputimes}
\setlength{\tabcolsep}{2.5pt}
\begin{tabular*}{\textwidth}{@{\extracolsep\fill}lcccccc}
\toprule%
& \multicolumn{3}{@{}c@{}}{Configuration} & \multicolumn{2}{c}{CPU-times} \\\cmidrule{2-4}\cmidrule{5-6}%
Architecture & \shortstack{Layers\\\& Neurons\footnotemark[1]\textsuperscript{,}\footnotemark[2]} & \shortstack{Activation\\function\footnotemark[3]} & \shortstack{Grid points/\\No. of basis\\functions}\footnotemark[4] & \shortstack{Offline\\(per run)} & \shortstack{Online\\(per sample)} \\
\midrule
NN   & $[4,28,28,28,15] - \mathbf{2199}$ & Tanh              & -   & $\sim60$ s  & $5.51\times10^{-5}$ s\\
NN-Splines   & $[4,20,20,20,15] - \mathbf{2155}$ & linear B-splines  & 15   & $\sim90$ s  & $3.19\times10^{-4}$ s\\
KAN  & $[4,12,15] - \mathbf{1824}$   & linear B-splines   & [5,5]  & $\sim105$ s & $3.11\times10^{-4}$ s\\
Re-projection  & -   & -   & -  & - & $1.51\times10^{-4}$ s\\
\botrule
\end{tabular*}
\footnotetext[1]{The first and last elements of $[\cdot]$ refer to the inputs and outputs, elements in the middle refer to number of neurons per hidden layer.}
\footnotetext[2]{The number of trainable parameters is highlighted in bold.}
\footnotetext[3]{'Activation function' is loosely used to describe the functions on the edges in KANs}
\footnotetext[4]{'Grid points' are used for KANs and 'No. of basis functions' for NN-Splines.}
\end{table}

\begin{figure}[h]
	\begin{subfigure}[b]{0.49\textwidth}
		\centering
		\includegraphics[width=\textwidth]{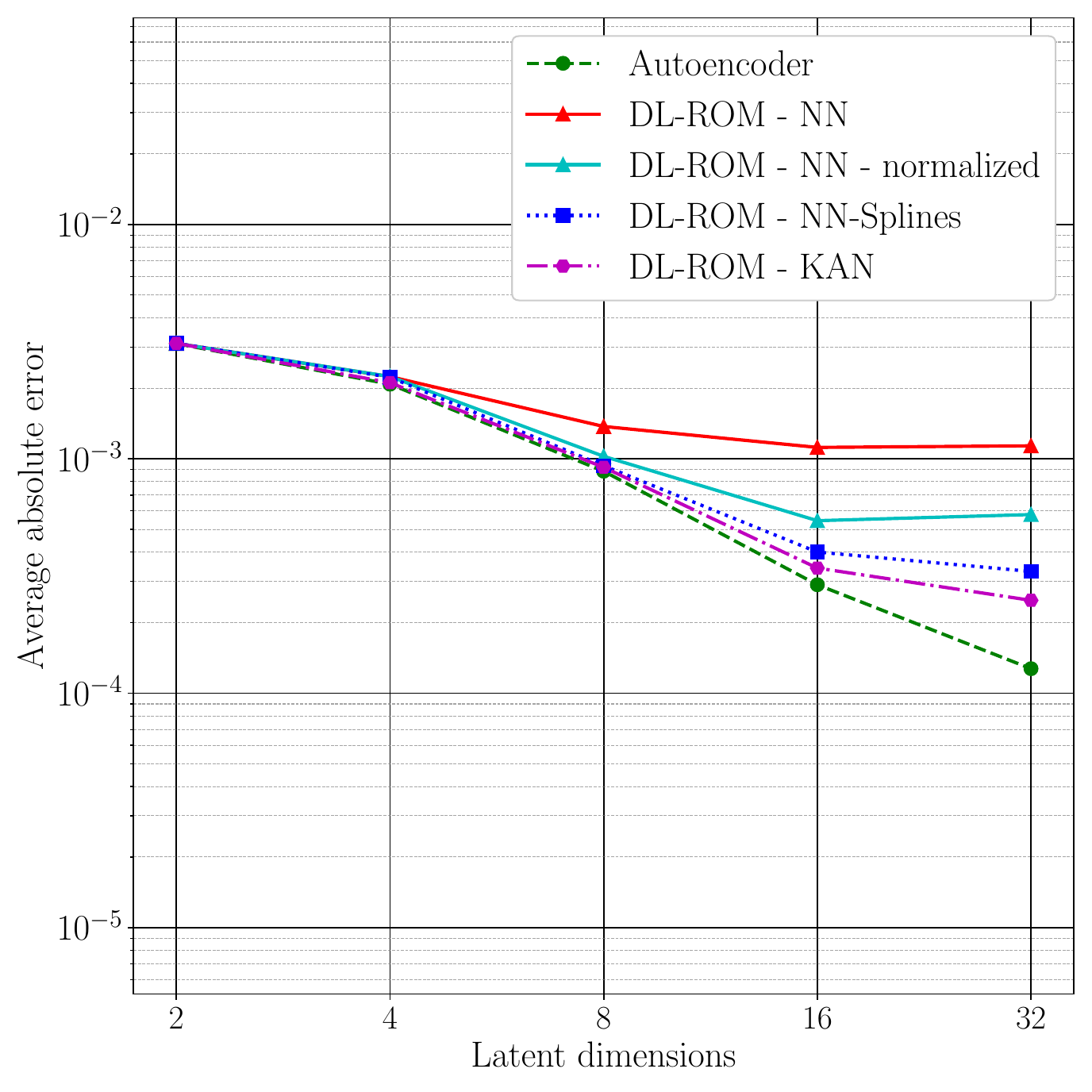}
		\caption{Total errors and reconstruction error}
		\label{fig:edge_cracked_plate_4parameters_dlrom_total_error_comparison}
	\end{subfigure}
	\begin{subfigure}[b]{0.49\textwidth}
		\centering
		\includegraphics[width=\textwidth]{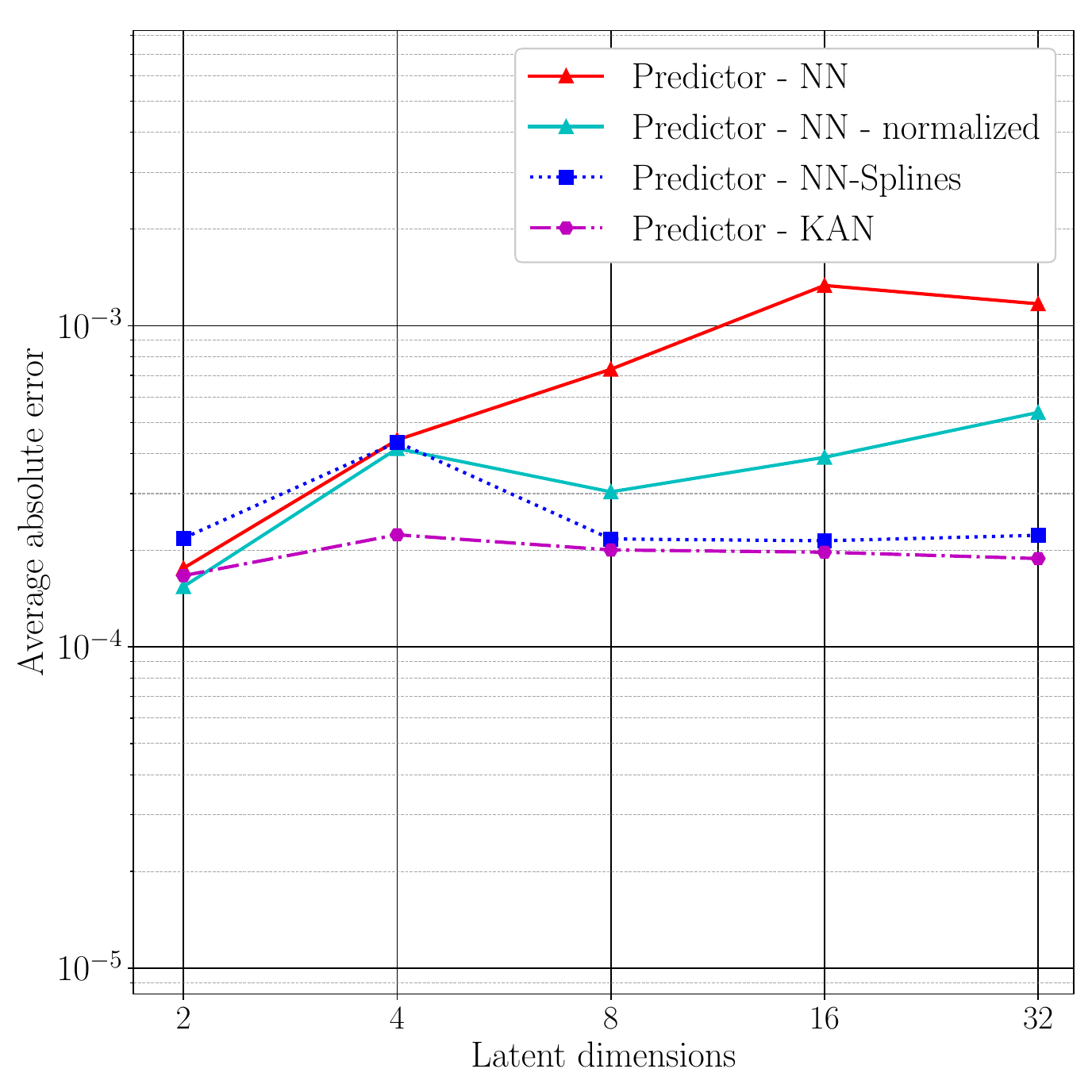}
		\caption{Parametric errors}
		\label{fig:edge_cracked_plate_4parameters_dlrom_interpolation_error_comparison}
	\end{subfigure}
	\caption{Example \ref{crackedplate4}: Total errors and parametric errors for different DL-based ROMs.}
	\label{fig:edge_cracked_plate_4parameters_dlrom_error_comparison}
\end{figure}

\begin{figure}[H]
	\begin{subfigure}[b]{0.25\textwidth}
		\centering
		\includegraphics[width=\textwidth]{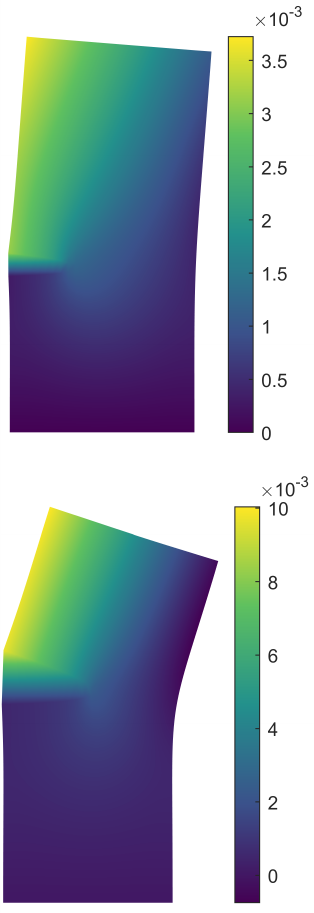}
		\caption{FOM}
		\label{fig:edge_cracked_plate_4parameters_dlrom_kan_fieldplot_fom}
	\end{subfigure}
	     \hfill
	\begin{subfigure}[b]{0.25\textwidth}
		\centering
		\includegraphics[width=\textwidth]{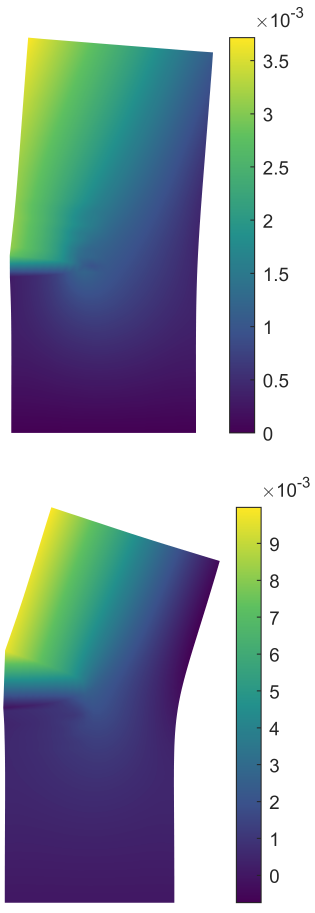}
		\caption{DL-ROM-KAN}
		\label{fig:edge_cracked_plate_4parameters_dlrom_kan_fieldplot_dlromkan}
	\end{subfigure}
    \hfill
    \begin{subfigure}[b]{0.24\textwidth}
		\centering
		\includegraphics[width=\textwidth]{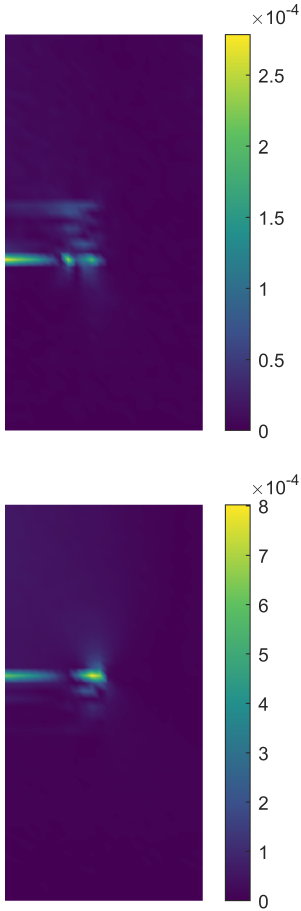}
		\caption{Absolute error}
		\label{fig:edge_cracked_plate_4parameters_dlrom_kan_fieldplot_abserror}
	\end{subfigure}
	\caption{Example \ref{crackedplate4}: Comparison between FOM and and DL-ROM -KAN solutions, along with absolute point-wise errors for vertical displacements and two different
parameter samples $(l_{cr},y_{cr},E,\nu) = (0.318, 0.857, 1021.621, 0.297)$ (top), and $(l_{cr},y_{cr},E,\nu) = (0.499, 1.145, 974.457, 0.317)$ (bottom). The
color maps refer to the $y$-displacement. The deformation of the plate is the total deformation amplified with a factor of 30.}
	\label{fig:edge_cracked_plate_4parameters_dlrom_kan_fieldplot}
\end{figure}

Next, we construct DL-based ROMs using again both KANs and NN-Splines. The results of the error analysis are depicted in Figure \ref{fig:edge_cracked_plate_4parameters_dlrom_error_comparison}. 
The reconstruction error of the autoencoder reaches a comparable accuracy for increasing latent dimensions compared to the projection error of the POD in Figure \ref{fig:edge_cracked_plate_4parameters_podml_total_error_comparison}. 
Note that the solution manifold obtained by the paramaterization at hand is slightly nonlinear enabling variation in the location of the crack in contrast to the 3D-parametrization. 
For all latent dimensions, KANs and spline-activated NNs provide higher accuracy than the standard networks. Similar to the POD-based ROMs, KAN yields a parametric error of $1.88\times10^{-4}$ while NN-Splines and NNs result in an error of $2.22\times10^{-4}$ and $1.17\times10^{-3}$, respectively. Normalization improves the accuracy of standard networks resulting in a parametric error of $5.36\times10^{-4}$. Our investigations show that, when KANs and NN-Splines are trained on normalized datasets, the grid-range of the spline functions needs to be set according to the span of the values in the datasets. If the span of the dataset is wide, then the grid-range of the spline functions also needs to be wide, which degrades the approximation capability if the network has low number of grid points. Note that the sparsity of the grid increases with the range of the grid. KANs have the possibility to update the grid-range on the go \cite{kan}, and we find this to be a useful and necessary step when raw outputs are used for training. Similar to the POD-based ROM, here as well we update the grids in each layer after every 2000 training iterations. With this, the KAN-based ROM reaches a total error that is very similar to the pure reconstruction error of the autoencoder. The NN-Splines results in a similar accuracy as well. It should be noted that, in this particular case, the NN-Splines results are obtained using the spline activation as formulated in Eq. \eqref{eq:relu_spline_activation} due to their higher accuracy compared to those obtained based on Eq. \eqref{eq:bspline_activation}.  
We remark that the autoencoders are trained for 4000 epochs with AdamW with initial learning rate and weight decay, both of $0.01$. An exponential learning rate scheduler with a factor of $0.9997$ is used to control the learning rate. This is followed by LBFGS for the next 1000 epochs. Similar optimization settings are used for the predictor networks as well. The difference lies only in the total number of epochs and the epochs after which LBFGS takes over. Also the exponential learning rate scheduler factor is set to $0.9993$ and no weight decay is used. Details on the individual architectures used for $N=32$ latent dimensions and their offline/online CPU-times can be found in Table \ref{tab:edge_cracked_plate_4parameters_dlrom_architecture_&_cputimes}. For the given architecture of DL-ROM-KAN, one full solution can be predicted within $1.95\times10^{-4}$ s. Note that is the time for evaluation of the predictor networks plus the decoder. Table \ref{tab:edge_cracked_plate_4parameters_dlrom_network_parameters} shows the number of trainable parameters for all predictor networks with increasing latent dimensions. Figure \ref{fig:edge_cracked_plate_4parameters_dlrom_kan_fieldplot} shows a comparison between FOM and KAN-based ROM solutions for different parameter values. The KAN-based ROM solution shows some artifacts/oscillations in the neighborhood of the crack for both parameter sets. Note that this is also observed for different architectures and predictor networks. In a POD-based setting, this can be mitigated to some extent by building local ROMs using clustering techniques as addressed in \cite{chasapi2026}. Another remedy here could be using a more complex decoder architecture with residual layers \cite{Chheda2026}.

\begin{table}[h]
\caption{Example \ref{crackedplate4}: Number of network parameters}\label{tab:edge_cracked_plate_4parameters_dlrom_network_parameters}
\begin{tabular*}{\textwidth}{@{\extracolsep\fill}lcccccc}
\toprule%
& \multicolumn{5}{@{}@{}c@{}@{}}{Latent dimensions} \\\cmidrule{2-6}%
 & 2 & 4 & 8 & 16 & 32 \\
\midrule
NN              & 292  & 619   & 1108  & 2506  & 4792\\
NN-Splines      & 262  & 584   & 1088  & 2176  & 4792\\
KAN             & 240 & 560   & 960     & 1920  & 4608\\
\botrule
\end{tabular*}
\end{table}

\begin{table}[h]
\caption{Example \ref{crackedplate4}: DL-based architectures and CPU-times.}\label{tab:edge_cracked_plate_4parameters_dlrom_architecture_&_cputimes}
\setlength{\tabcolsep}{2.5pt}
\begin{tabular*}{\textwidth}{@{\extracolsep\fill}lcccccc}
\toprule%
& \multicolumn{3}{@{}c@{}}{Configuration} & \multicolumn{2}{c}{CPU-times} \\\cmidrule{2-4}\cmidrule{5-6}%
Architecture & \shortstack{Layers\\\& Neurons\footnotemark[1]} & \shortstack{Activation\\function\footnotemark[2]} & \shortstack{Grid points/\\No. of basis\\functions}\footnotemark[3] & \shortstack{Offline\\(per run)} & \shortstack{Online\\(per sample)} \\
\midrule
Autoencoder                 & $[2375,32,2375]$ & Tanh              & -     & $\sim350$ s  & $1.77\times10^{-4}$ s\\
NN              & $[4,40,40,40,32]$            & Tanh              & -     & $\sim70$ s  & $5.76\times10^{-5}$ s\\
NN-Splines      & $[4,35,35,35,32]$         & linear B-splines  & 9    & $\sim250$ s & $1.28\times10^{-4}$ s\\
KAN             & $[4,16,32]$                     & linear B-splines   & [5,5]     & $\sim130$ s  & $1.95\times10^{-4}$ s\\
\botrule
\end{tabular*}
\footnotetext[1]{The first and last elements of $[\cdot]$ refer to the inputs and outputs, elements in the middle refer to number of neurons per hidden layer.}
\footnotetext[2]{'Activation function' is loosely used to describe the functions on the edges in case of KANs}
\footnotetext[3]{'Grid points' are used for KAN \& 'No. of basis functions' are for NN-Splines.}
\end{table}

\subsection{2D quarter annulus with inclusions}\label{annulus}
\begin{figure}[h]
\centering
\includegraphics[width=0.4\linewidth]{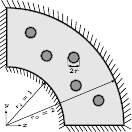}
\caption{Example \ref{annulus}: Geometry and setup \cite{Chheda2026}.}
\label{fig:quarter_annulus_geometry}
\end{figure}

This example deals with a domain that has inhomogeneous material behavior. The geometry and setup is illustrated in Figure \ref{fig:quarter_annulus_geometry} and is adopted from \cite{Chheda2026}. A quarter annulus domain is modeled along with five circular inclusions of the same radii at specific positions defined by their centers. The coordinates of the inclusions are given as $(c^{i}_{x},c^{i}_{y})$  for $i=1,\dots,5$ as depicted. All sides of the quarter annulus are clamped and the domain is subjected to a polynomial type body force: 
$$\boldsymbol{f}=\left[\begin{array}{l}10\cdot(15\cdot(x-1.5)^{5}\cdot(y-1.5)^{5}-(x-1.5)\cdot(y-1.5))\\\\10\cdot(15\cdot(x-1.5)^{5}\cdot(y-1.5)^{5}-(x-1.5)\cdot(y-1.5))\end{array}\right].$$
We consider the material properties varying within the inclusions to account for inhomogeneous behavior. The problem is parametrized using two variables, the Young's modulus inside the inclusions and the radii of the inclusions, i.e., $\boldsymbol{\mu} = [\mu_{1},\mu_{2}] = [E_{\text{incl}},r]$. This leads to Young's modulus varying spatially as:
$$E(x,y)  = \left\{
\begin{array}{ll}
1.0, & \text{if } (x-c^{i}_{x})^2+(y-c^{i}_{y})^2 > r^2, \\\\
E_{\text{incl}}, & \text{if } (x-c^{i}_{x})^2+(y-c^{i}_{y})^2 \leq r^2 .
\end{array}\right.$$
Here the Young's modulus $E_{\text{incl}}$ is allowed to vary in $[0.1, 0.3]$ and the radius of the inclusions $r$ in $[0.05, 0.1]$. Note that the Young's modulus is constant elsewhere. We use PyIGA to generate the FOM solutions. The domain is discretized using 34 quadratic B-Spline elements in each spatial direction resulting in $\bar{N}_h=2312$ degrees of freedom excluding the fixed ones at the Dirichlet boundaries. One FOM evaluation using the SuperLU solver \cite{li1999superlu} wrapper in SciPy takes $\sim0.02$ s. We remark that since solutions in the form of Eq. \eqref{eq:smoothsolution} are directly obtained by solving Eq. \eqref{eq:weak_form_linear_elasticity} at the control variables, no further pre-processing is needed prior to constructing an ROM. The training, validation and testings sets are generated according to the sampling procedure followed in the previous example.

\begin{figure}[h]
	\begin{subfigure}[b]{0.49\textwidth}
		\centering
		\includegraphics[width=\textwidth]{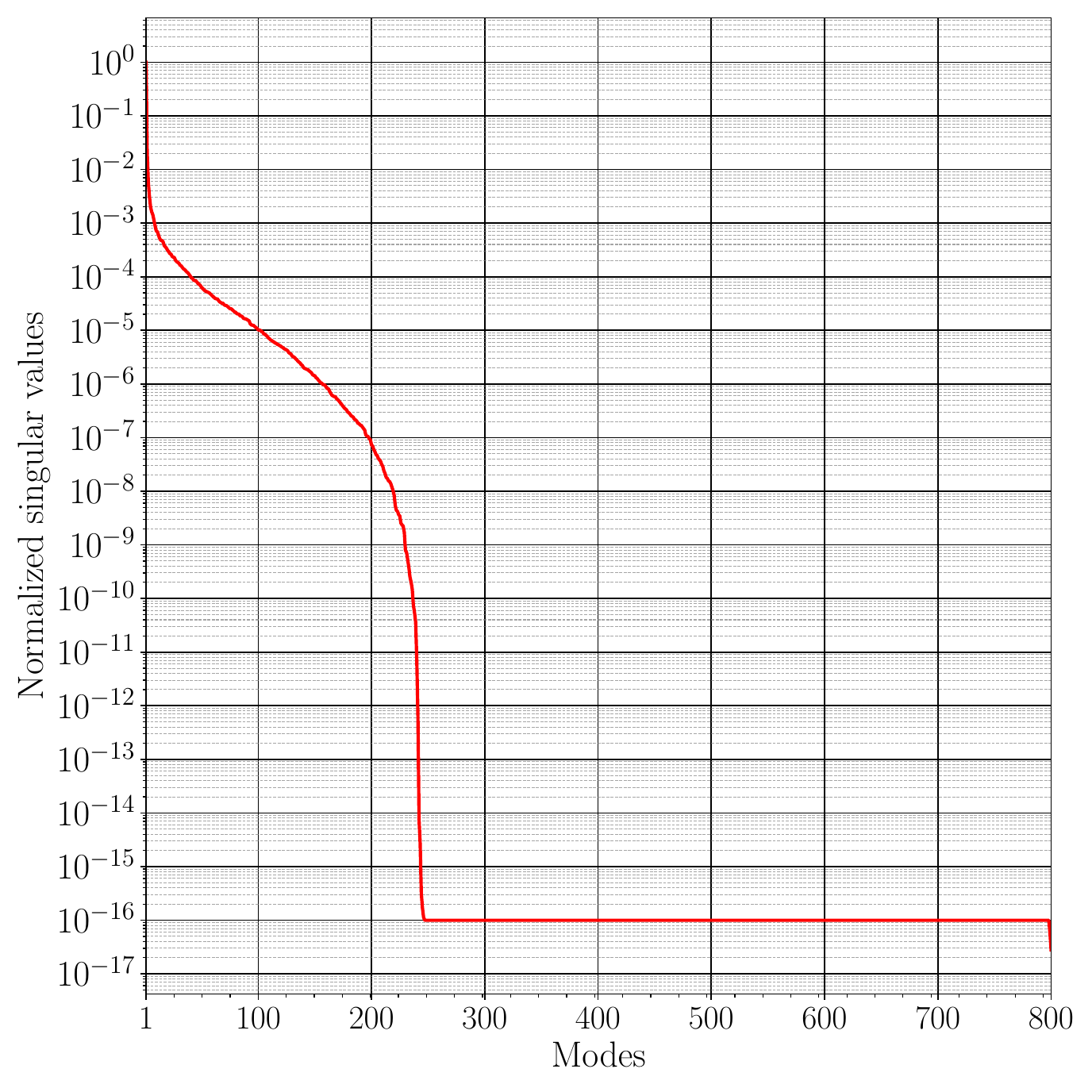}
		\caption{Singular values decay}
		\label{fig:quarter_annulus_2parameters_narrow_svd_decay}
	\end{subfigure}
	\begin{subfigure}[b]{0.49\textwidth}
		\centering
		\includegraphics[width=\textwidth]{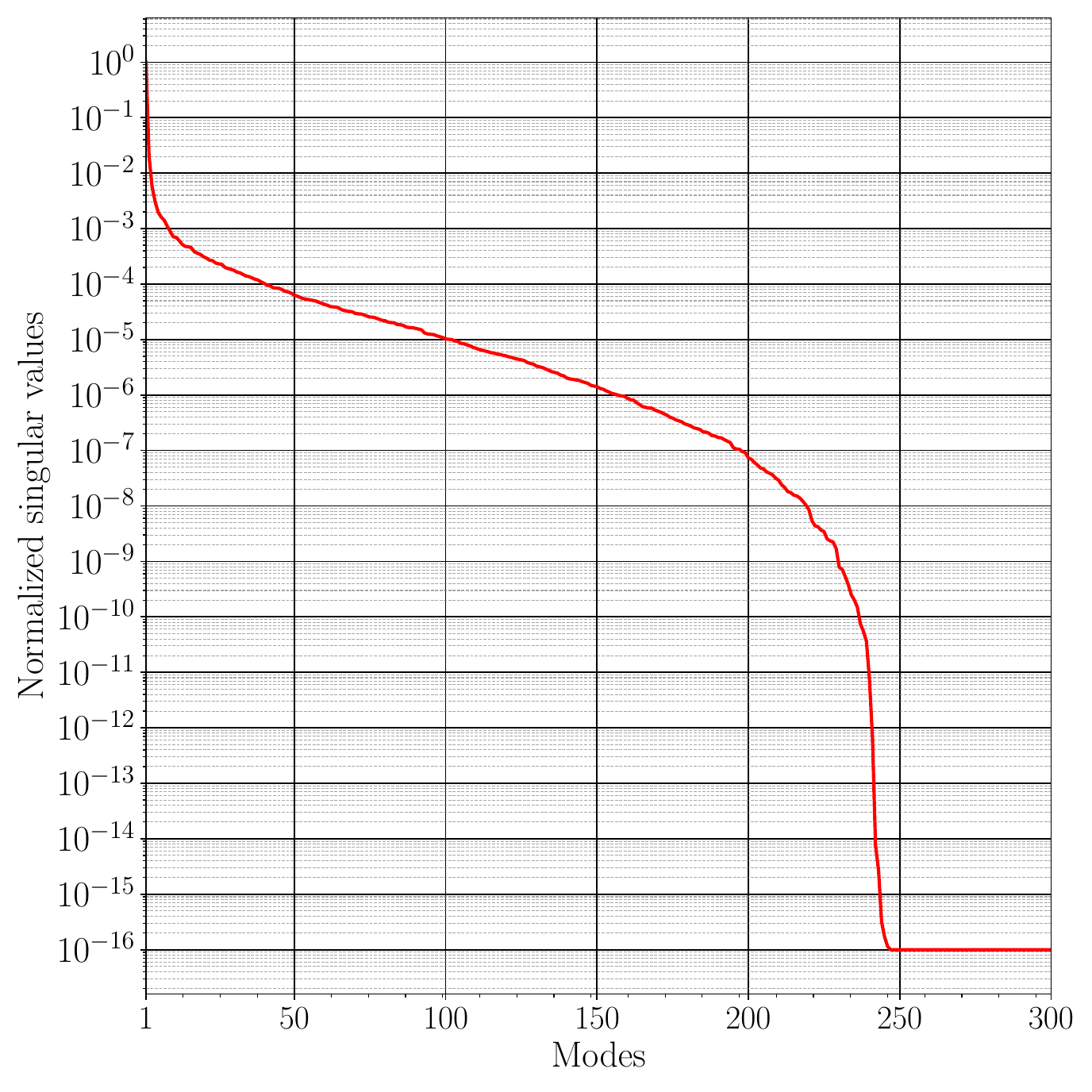}
		\caption{Singular values decay - close-up view}
		\label{fig:quarter_annulus_svd_decay_truncated_2parameters_narrow}
	\end{subfigure}
	\caption{Example \ref{annulus}: Singular values decay}
	\label{fig:quarter_annulus_2parameters_narrow_svd}
\end{figure}

\begin{figure}[h!]
	\begin{subfigure}[b]{0.49\textwidth}
		\centering
		\includegraphics[width=\textwidth]{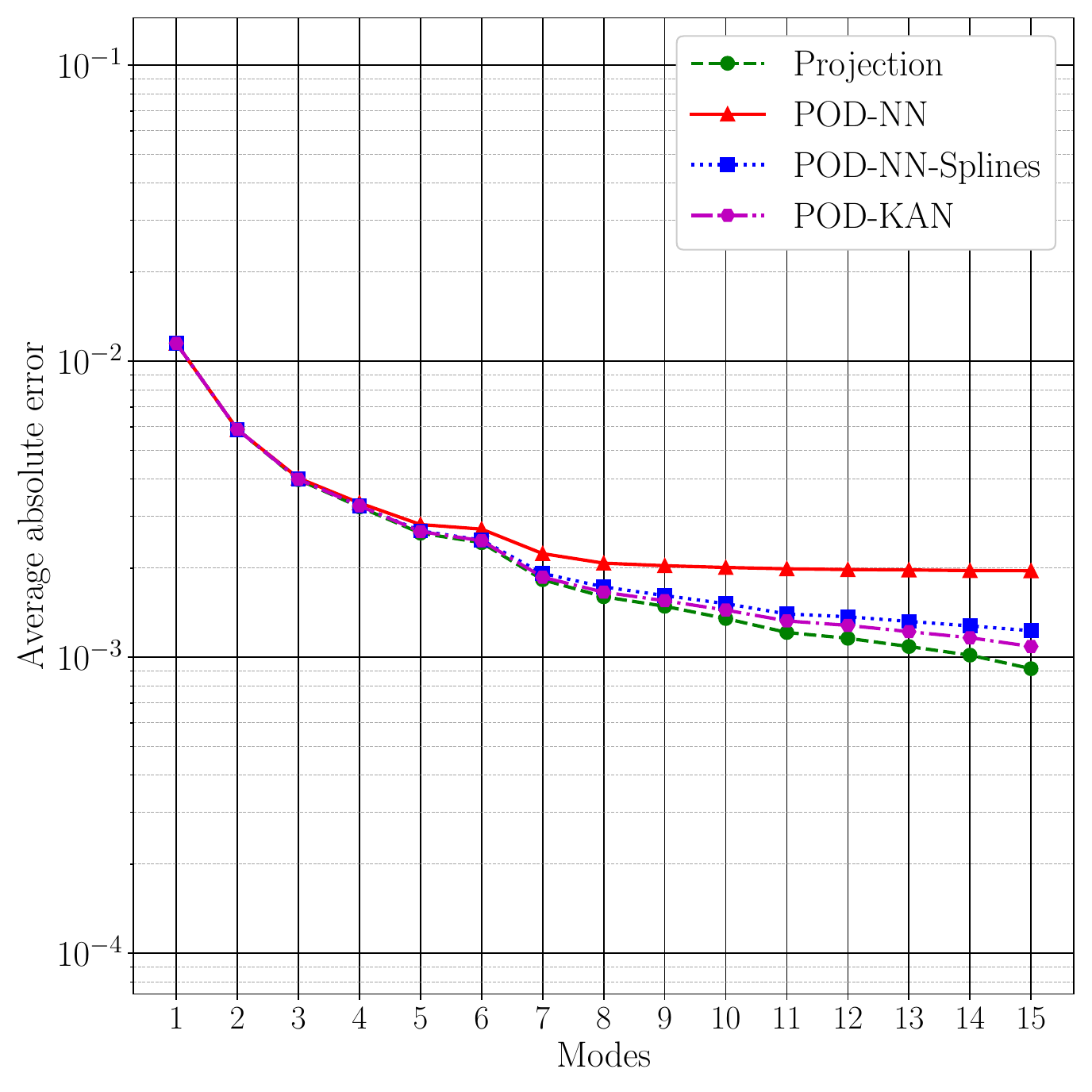}
		\caption{Total errors and projection error}
		\label{fig:quarter_annulus_2parameters_narrow_podml_total_error_comparison}
	\end{subfigure}
	\begin{subfigure}[b]{0.49\textwidth}
		\centering
		\includegraphics[width=\textwidth]{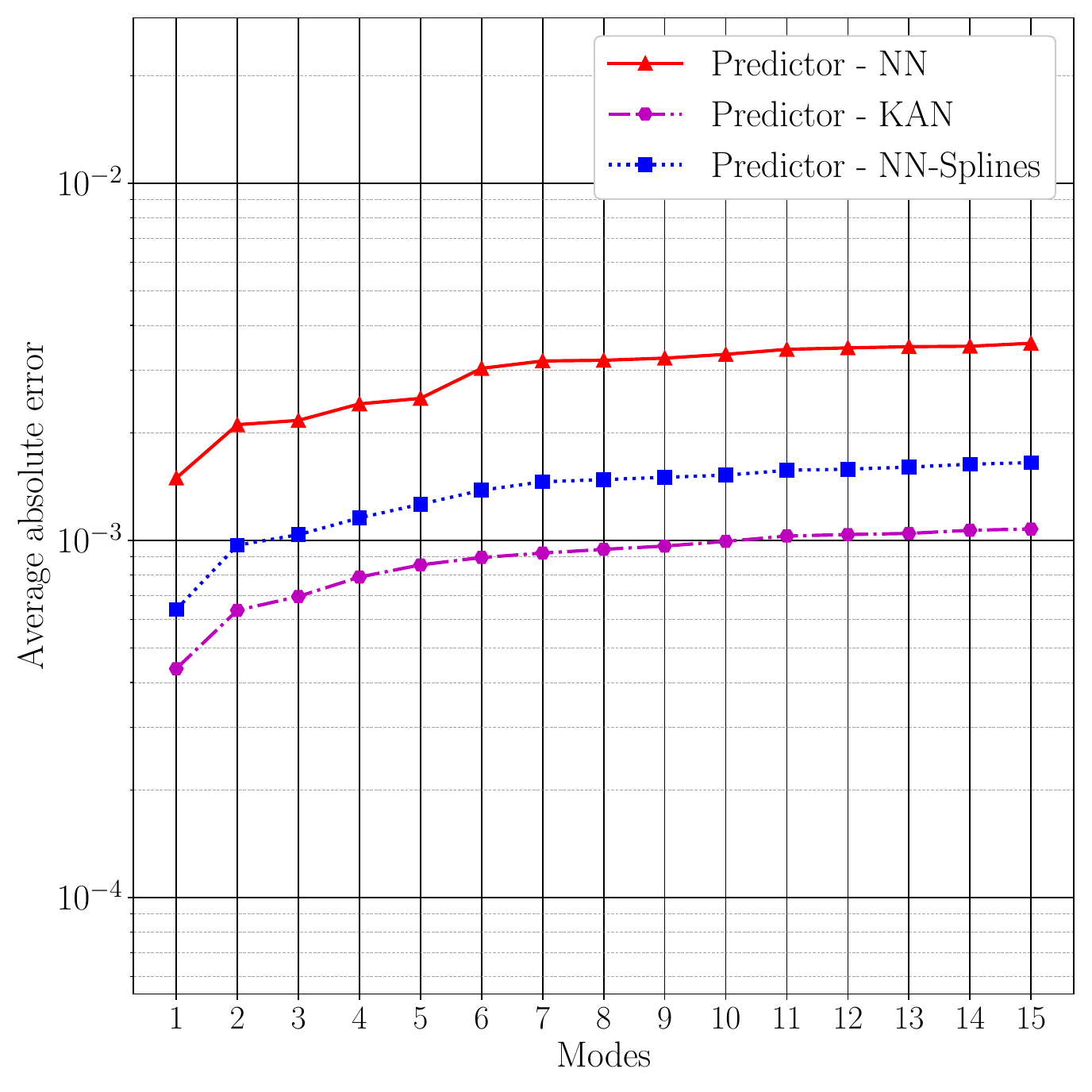}
		\caption{Parametric errors}
		\label{fig:quarter_annulus_2parameters_narrow_podml_interpolation_error_comparison}
	\end{subfigure}
	\caption{Example \ref{annulus}: Total errors and parametric errors for different POD-based ROMs.}
	\label{fig:quarter_annulus_podml_2parameters_narrow_error_comparison}
\end{figure}

\begin{figure}[h]
	\begin{subfigure}[b]{0.30\textwidth}
		\centering
		\includegraphics[width=\textwidth]{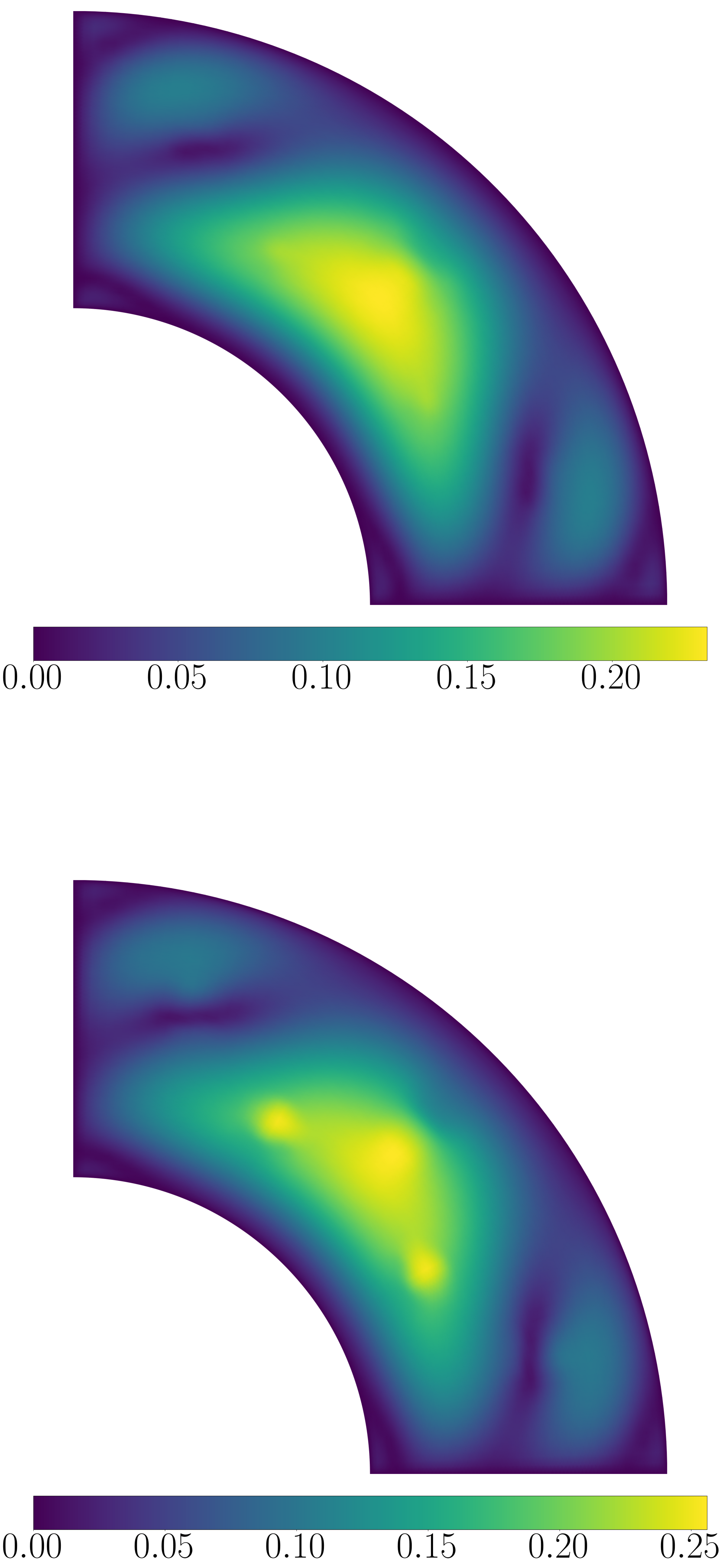}
		\caption{FOM}
		\label{fig:quarter_annulus_2parameters_narrow_dlrom_kan_fieldplot_fom}
	\end{subfigure}
	     \hfill
	\begin{subfigure}[b]{0.30\textwidth}
		\centering
		\includegraphics[width=\textwidth]{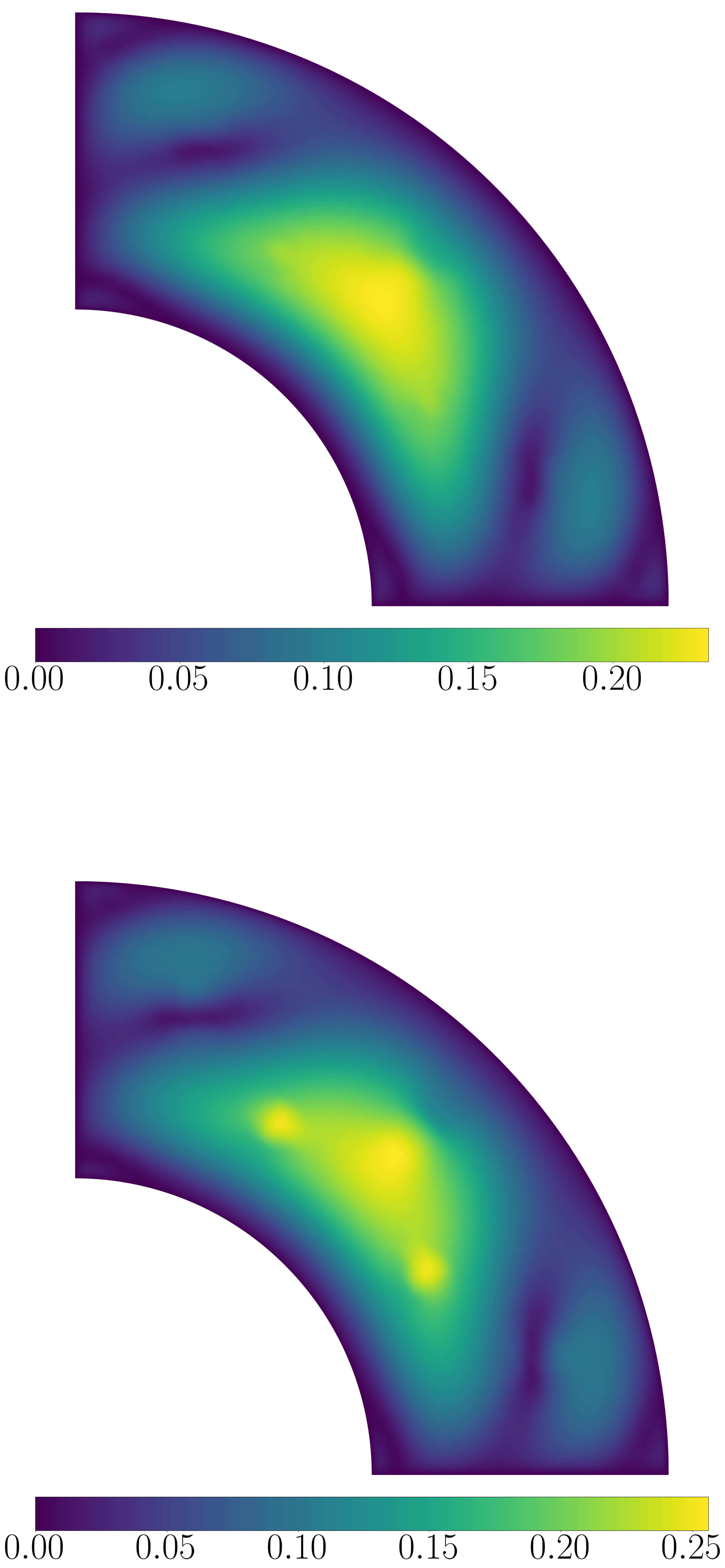}
		\caption{DL-ROM-KAN}
		\label{fig:quarter_annulus_2parameters_narrow_dlrom_kan_fieldplot_dlromkan}
	\end{subfigure}
    \hfill
    \begin{subfigure}[b]{0.30\textwidth}
		\centering
		\includegraphics[width=\textwidth]{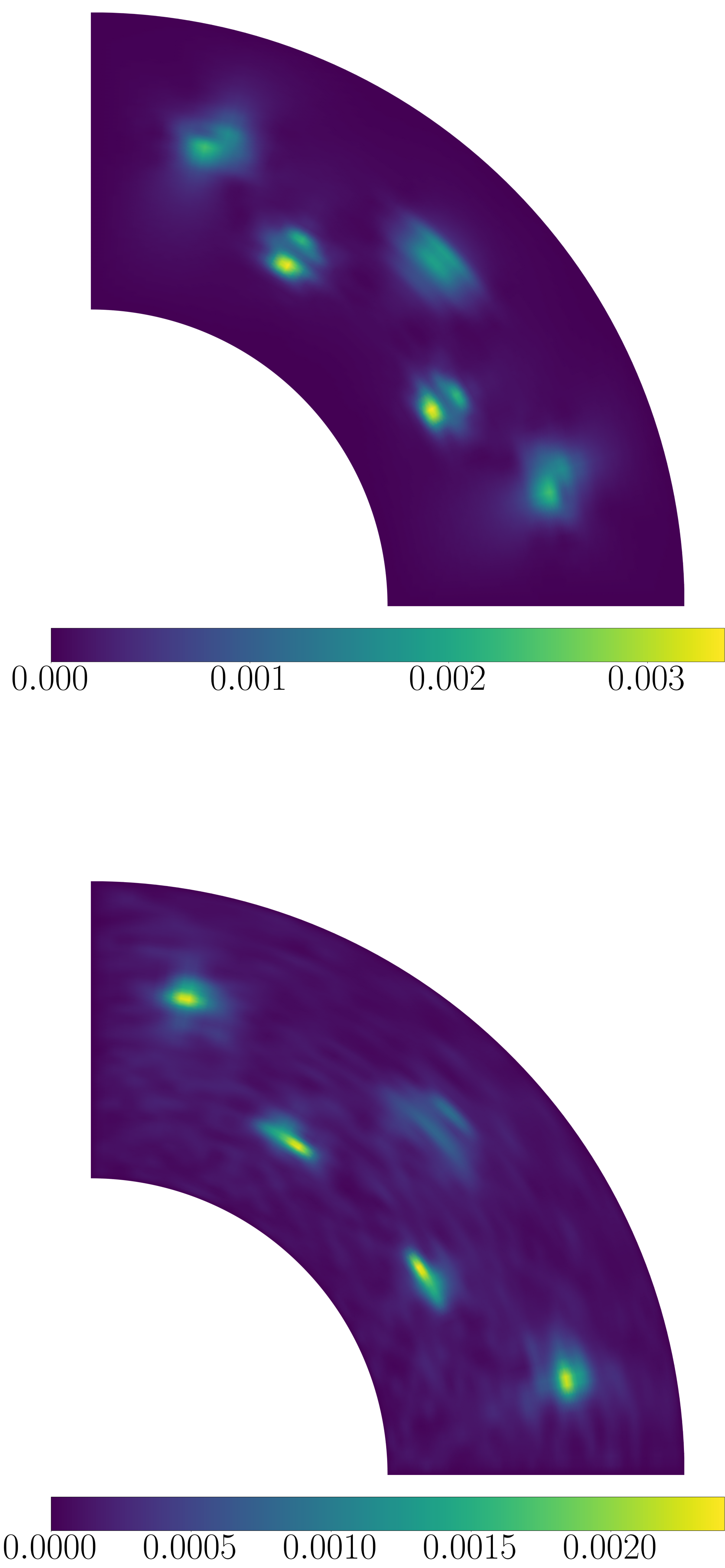}
		\caption{Absolute error}
		\label{fig:quarter_annulus_2parameters_narrow_dlrom_kan_fieldplot_abserror}
	\end{subfigure}
	\caption{Example \ref{annulus}: Comparison between FOM and and DL-ROM-KAN solutions, along with point-wise absolute difference for the total displacement magnitude and two different parameter samples $(E_{\text{incl}},r) = (0.293, 0.051)$ (top), $(E_{\text{incl}},r) = (0.107, 0.098)$ (bottom).}
	\label{fig:quarter_annulus_2parameters_narrow_dlrom_kan_fieldplot}
\end{figure}

First, we perform the POD on the training dataset to construct POD-based ROMs. Figure \ref{fig:quarter_annulus_2parameters_narrow_svd_decay} indicates comparatively slower decay of the singular values until the first 100 modes, where the first 15 modes capture $99.99981\%$ of the information content and after 100 modes, the decay quickly reaches machine precision. The results of the error analysis show that the projection error for $N=15$ modes itself is quite low (Figure \ref{fig:quarter_annulus_2parameters_narrow_podml_total_error_comparison}). The latter reaches a value of $9.1\times10^{-4}$, which is already quite low compared to the order of magnitude of the total displacements (Figure \ref{fig:quarter_annulus_2parameters_narrow_dlrom_kan_fieldplot}). This means that 15 modes are enough to get sufficiently accurate solutions. In Figure \ref{fig:quarter_annulus_2parameters_narrow_podml_interpolation_error_comparison}, KAN achieves the lowest parametric errors at all modes with less trainable parameters. Note that the total errors at $N=15$ modes for both KAN and NN-Splines are almost identical reaching values of $\sim1.08\times10^{-3}$ and $\sim1.23\times10^{-3}$, respectively, with the former being slightly more accurate. 

Moreover, Table \ref{tab:quarter_annulus_2parameters_narrow_podml_architecture_&_cputimes} shows that, similar to the previous example, KAN achieves this accuracy with the lowest number of trainable parameters compared to the other two networks and requires a total online time of $3.41\times10^{-4}$ s for the evaluation of one solution. For all architectures, the training is done on the CPU for 1000 epochs with AdamW and for the next 500 epochs with LBFGS. The initial learning rate in AdamW is kept as $0.01$ that decays exponentially with a factor of $0.9997$ using the exponential learning rate scheduler. The weight decay parameter is set to $0.01$. While training KANs, their grid is updated for every layer after every 500 epochs.

\begin{table}[h!]
\caption{Example \ref{annulus}: POD-based architectures and CPU-times.}\label{tab:quarter_annulus_2parameters_narrow_podml_architecture_&_cputimes}
\setlength{\tabcolsep}{2.5pt}
\begin{tabular*}{\textwidth}{@{\extracolsep\fill}lcccccc}
\toprule%
& \multicolumn{3}{@{}c@{}}{Configuration} & \multicolumn{2}{c}{CPU-times} \\\cmidrule{2-4}\cmidrule{5-6}%
Architecture & \shortstack{Layers\\\& Neurons\footnotemark[1]\textsuperscript{,}\footnotemark[2]} & \shortstack{Activation\\function\footnotemark[3]} & \shortstack{Grid points/\\No. of basis\\functions}\footnotemark[4] & \shortstack{Offline\\(per run)} & \shortstack{Online\\(per sample)} \\
\midrule
NN   & $[2,45,45,15] - \mathbf{2895}$& Tanh              & -   & $\sim30$ s  & $4.55\times10^{-5}$ s\\
NN-Splines   & $[2,35,35,15] - \mathbf{2815}$& linear B-splines  & 11   & $\sim50$ s & $2.89\times10^{-4}$ s\\
KAN  & $[2,12,15]  - \mathbf{2436}$\footnotemark[5] & cubic B-splines   &[30,5]  & $115$ s & $3.41\times10^{-4}$ s\\
Re-projection  & -   & -   & -  & - & $1.13\times10^{-4}$ s\\
\botrule
\end{tabular*}
\footnotetext[1]{The first and last elements of $[\cdot]$ refer to the inputs and outputs, elements in the middle refer to number of neurons per hidden layer.}
\footnotetext[2]{The number of trainable parameters is highlighted in bold.}
\footnotetext[3]{'Activation function' is loosely used to describe the functions on the edges in KANs.}
\footnotetext[4]{'Grid points' are for KAN and 'No. of basis functions' are for NN-Splines.}
\footnotetext[5]{Scaling parameters of the spline coefficients are set as non-trainable.}
\end{table}

\begin{figure}[h]
	\begin{subfigure}[b]{0.49\textwidth}
		\centering
		\includegraphics[width=\textwidth]{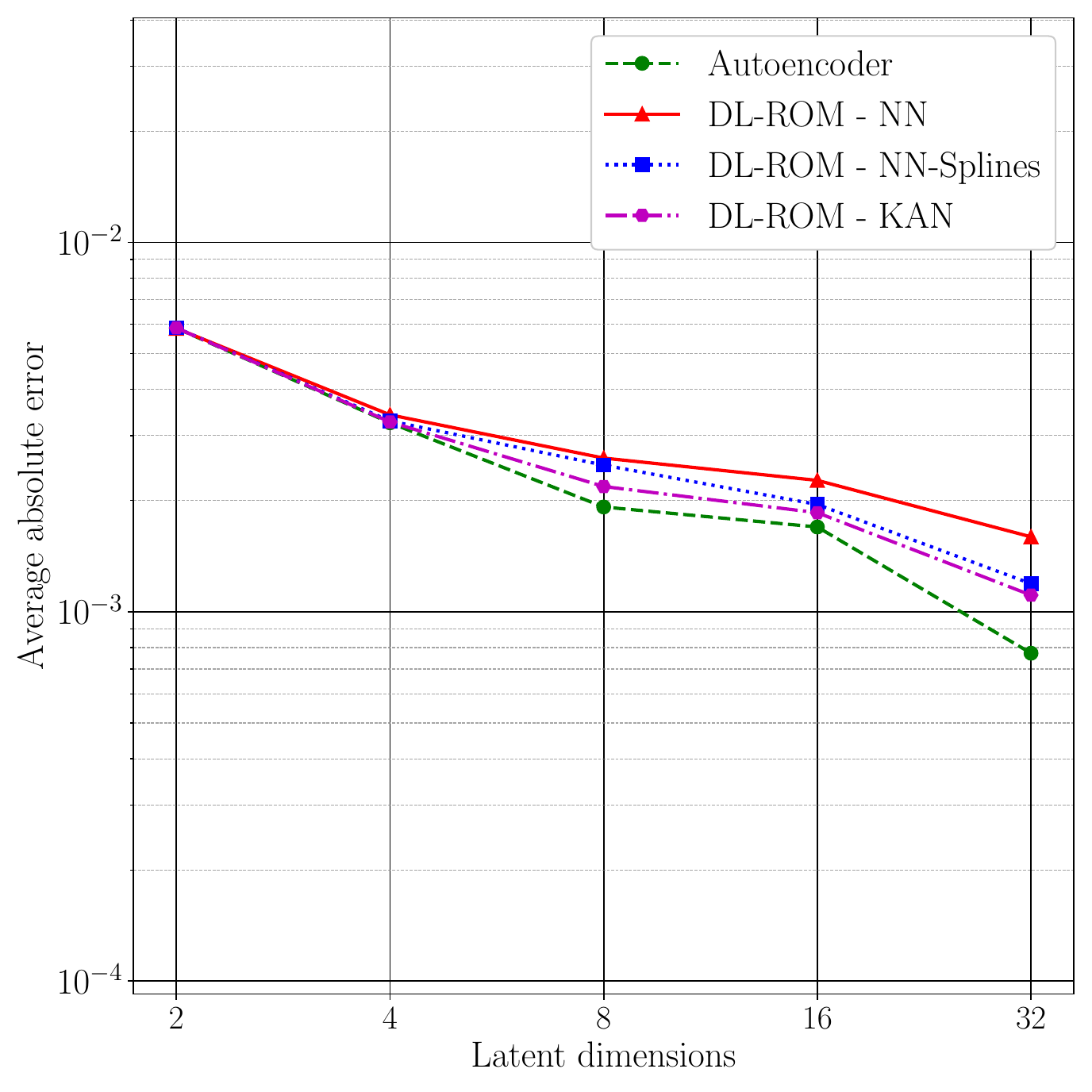}
		\caption{Total errors and reconstruction error}
		\label{fig:quarter_annulus_2parameters_narrow_dlrom_total_error_comparison}
	\end{subfigure}
	\begin{subfigure}[b]{0.49\textwidth}
		\centering
		\includegraphics[width=\textwidth]{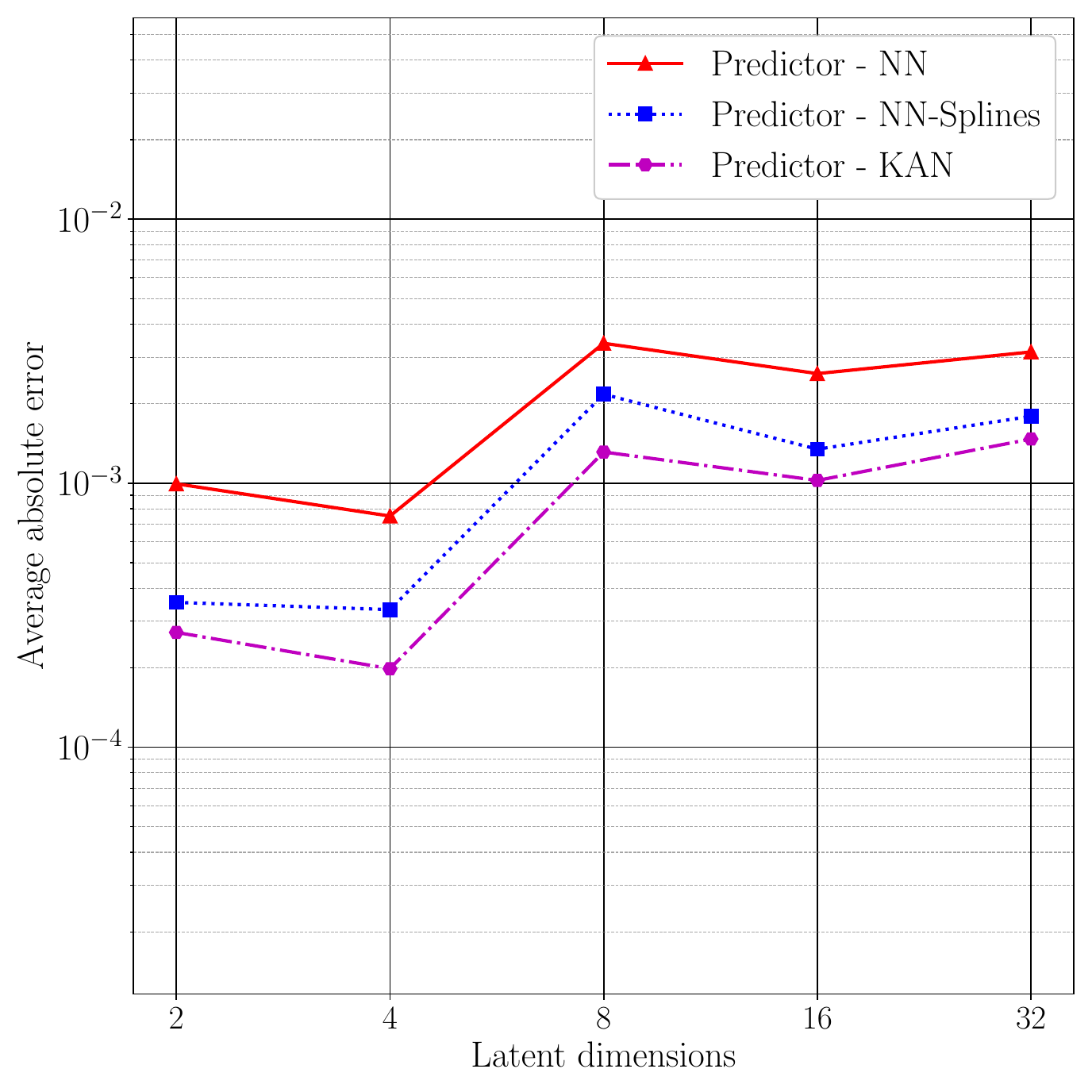}
		\caption{Parametric errors}
		\label{fig:quarter_annulus_dlrom_2parameters_narrow_interpolation_error_comparison}
	\end{subfigure}
	\caption{Example \ref{annulus}: Total errors and parametric errors for different DL-based ROMs}
	\label{fig:quarter_annulus_dlrom_2parameters_narrow_error_comparison}
\end{figure}

Further, we construct DL-based ROMs and perform the error analysis. With their inherent non-linearity, they allow the total error to decrease to $5.87\times 10^{-3}$ at the highest latent dimensions as seen in Figure. \ref{fig:quarter_annulus_2parameters_narrow_dlrom_total_error_comparison}. We note that the error decreases further as the latent dimensions increase, although the error decay rate is slower compared to POD-based ROMs. Here as well, KAN performs better at all latent dimensions, with NN-Splines providing comparable accuracy at higher latent dimensions. This is reflected in the total errors as well. The parametric error shows an increasing trend for all networks with increasing latent dimensions as the map becomes more difficult to approximate. As evident in Figure. \ref{fig:quarter_annulus_2parameters_narrow_dlrom_total_error_comparison}, the parametric error for KAN increases from $1.98\times 10^{-4}$ at $N=4$ latent dimensions to $1.31\times 10^{-3}$ at $N=8$. In any case, the total error decreases with increasing latent dimension. We refer the reader also to \cite{Chheda2026} for a comparison between POD and autoencoders using standard NNs for this benchmark.

Figure \ref{fig:quarter_annulus_2parameters_narrow_dlrom_kan_fieldplot} depict field plots of the total displacement magnitude. This includes a comparison between the FOM and KAN-based ROM solution with $N=2$ latent dimension as well as the point-wise absolute difference between the two solutions for two different parameter sets. The highest point-wise absolute error is an order of magnitude lower relative to the actual highest displacement and occurs at the nodes inside the inclusions as expected. 
Table \ref{tab:quarter_annulus_2parameters_narrow_dlrom_architecture_&_cputimes} summarizes the details of the architectures and CPU-times related to the ROM with $N=2$ latent dimensions. The decoder and KAN architectures mentioned in Table \ref{tab:quarter_annulus_2parameters_narrow_dlrom_architecture_&_cputimes}, require about $4.07\times10^{-4}$ s to predict one full solution in total. At higher latent dimensions the inference times for all models remain approximately the same. However, the training time of autoencoder increases to around $340$ s while that for the predictor networks rises by three to five times the values reported here. Table \ref{tab:quarter_annulus_network_parameters} shows the number of network parameters for the predictor networks. All the autoencoders are first trained with AdamW optimizer for $9500$ epochs, followed by LBFGS optimizer for the remaining epochs until the early stopping criteria is met. The maximum number of epochs is set to be $10000$. For AdamW optimizer, weight decay is set to $0.01$, while the initial learning rate is set to $0.01$ that is controlled by the exponential learning rate scheduler to decrease exponentially with a multiplicative factor of $0.9997$. For all the predictor networks as well, similar settings apply. The difference is the maximum number of epochs and the number of epochs after which the optimizer is switched to LBFGS and the multiplicative factor for learning rate reduction being $0.9995$. No weight decay is used while training the NNs and KANs, while for NN-Splines it is set to $0.1$.

\begin{table}[h]
\caption{Example \ref{annulus}: Number of network parameters.}\label{tab:quarter_annulus_network_parameters}
\begin{tabular*}{\textwidth}{@{\extracolsep\fill}lcccccc}
\toprule%
& \multicolumn{5}{@{}@{}c@{}@{}}{Latent dimensions} \\\cmidrule{2-6}%
 & 2 & 4 & 8 & 16 & 32 \\
\midrule
NN              & 942  & 984   & 1068  & 1791  & 2942\\
NN-Splines      & 782  & 804  & 848  & 1546 & 2592\\
KAN             & 480 & 570   & 750     & 1160  & 2492\\
\botrule
\end{tabular*}
\end{table}

\begin{table}[h]
\caption{Example \ref{annulus}: DL-based architectures and CPU-times for 
$N=2$.}\label{tab:quarter_annulus_2parameters_narrow_dlrom_architecture_&_cputimes}
\setlength{\tabcolsep}{2.5pt}
\begin{tabular*}{\textwidth}{@{\extracolsep\fill}lcccccc}
\toprule%
& \multicolumn{3}{@{}c@{}}{Configuration} & \multicolumn{2}{c}{CPU-times} \\\cmidrule{2-4}\cmidrule{5-6}%
\shortstack{Architecture} & \shortstack{Layers\\\& Neurons\footnotemark[1]} & \shortstack{Activation\\function\footnotemark[2]} & \shortstack{Grid points/\\No. of basis\\functions}\footnotemark[3] & \shortstack{Offline\\(per run)} & \shortstack{Online\\(per sample)} \\
\midrule
Autoencoder                 & $[2312,2,2312]$ & Tanh              & -     & $\sim70$ s  & $1.1\times10^{-4}$ s\\
NN              & $[2,20,20,2]$                   & Tanh              & -     & $\sim8$ s  & $5.5\times10^{-5}$ s\\
NN-Splines      & $[2,10,10,2]$                  & linear B-splines  & 15    & $\sim40$ s & $2.77\times10^{-4}$ s\\
KAN             & $[2,5,2]$\footnotemark[4]                      & cubic B-splines\footnotemark[5] & [35,5]     & $\sim80$ s  & $3.33\times10^{-4}$ s\\
\botrule
\end{tabular*}
\footnotetext[1]{The first and last elements of $[\cdot]$ refer to the inputs and outputs, elements in the middle refer to number of neurons per hidden layer.}
\footnotetext[2]{'Activation function' is loosely used to describe the functions on the edges in case of KANs.}
\footnotetext[3]{'Grid points' are for KAN and 'No. of basis functions' are for NN-Splines.}
\footnotetext[4]{Scaling parameters of the spline coefficients are set as non-trainable}
\footnotetext[5]{Tanh is used for base activation.}
\end{table}

\subsection{Cube with inclusion}\label{cube}
\begin{figure}[H]
\centering
\includegraphics[width=0.6\linewidth]{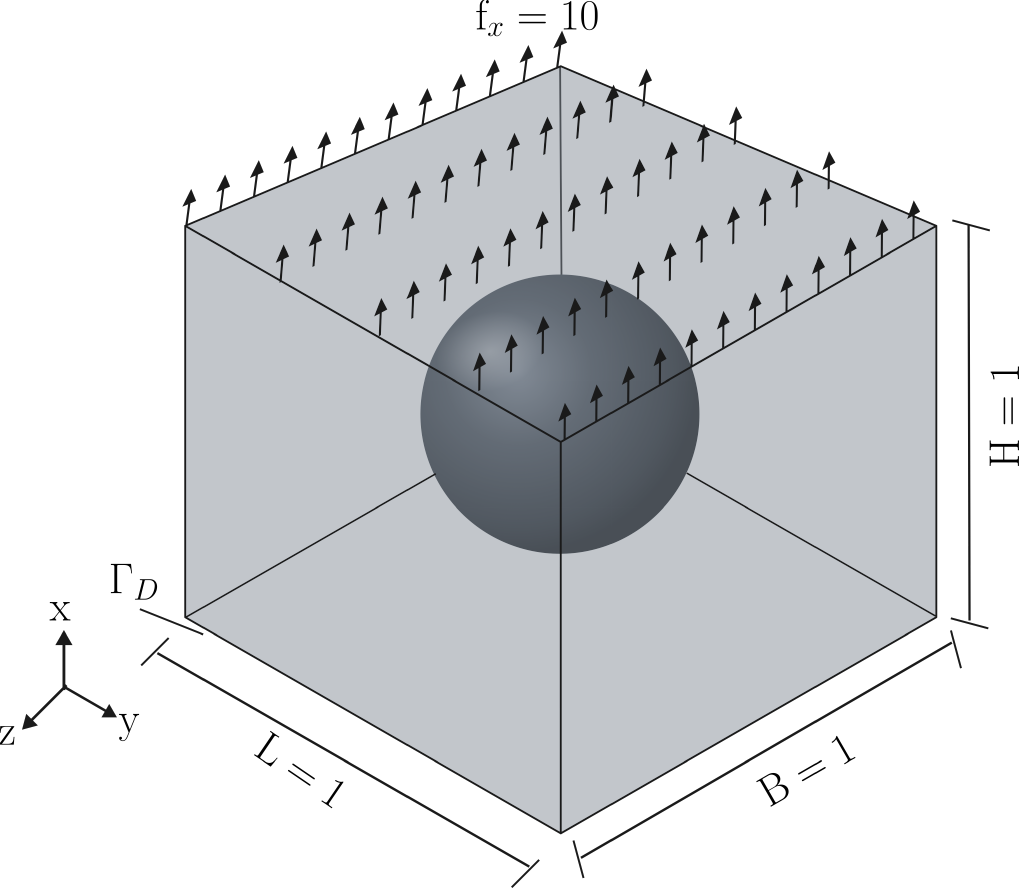}
\caption{Example \ref{cube}: Geometry and setup.}
\label{fig:cube_with_inclusion_geometry}
\end{figure}

This example deals with a three-dimensional problem with inhomogeneous material behavior. Due to the increase in the size of the linear system to solve, such problems benefit in general from ROM techniques.
 The problem setup in Figure \ref{fig:cube_with_inclusion_geometry} shows a unit cube with a spherical inclusion of fixed radius $r=0.2$ at the center of the cube. The cube is clamped at the bottom face, i.e. the $y$-$z$ plane, while a surface distributed load of $\text{f}_{x}=10$ in the positive $x$-direction is applied on the top face of the cube. The Poisson's ratio is $\nu=0.3$, while the Young's modulus inside the inclusion is parameterized and is constant elsewhere, i.e. $\mu=E_{incl}$ varies in the domain $\mathcal{P} \in [1.0,9.0]$ such that: 
 $$E(x,y,z)  = \left\{
\begin{array}{ll}
1.0, & \text{if } (x-0.5)^2+(y-0.5)^2+(z-0.5)^2 > r^2, \\\\
1.0+E_{\text{incl}}, & \text{if } (x-0.5)^2+(y-0.5)^2+(z-0.5)^2 \leq r^2
\end{array}\right.$$

Here, in contrary to the Example \ref{annulus}, the inclusion is modeled to be stiffer than the remaining domain.  PyIGA \cite{pyiga} is used for generating the FOMs. The domain is discretized with 20 elements per spatial direction with linear B-Spline basis functions. This results into a total $\bar{N}_h=26460$ after removing the fixed degrees of freedom constrained by the Dirichlet boundary condition. To generate one FOM with Configuration 2, it takes $\sim11$ s with Intel's PARDISO \cite{intelmkl} linear systems solver. Similar to the previous examples, $900$ samples are generated with Halton sequencing, out of which the first $N_{tr}=800$ are used for training and the last $100$ for validation. Another $N_{te}=500$ samples are generated for testing by using the Sobol sequencing.     

\begin{figure}[h]
	\begin{subfigure}[b]{0.49\textwidth}
		\centering
		\includegraphics[width=\textwidth]{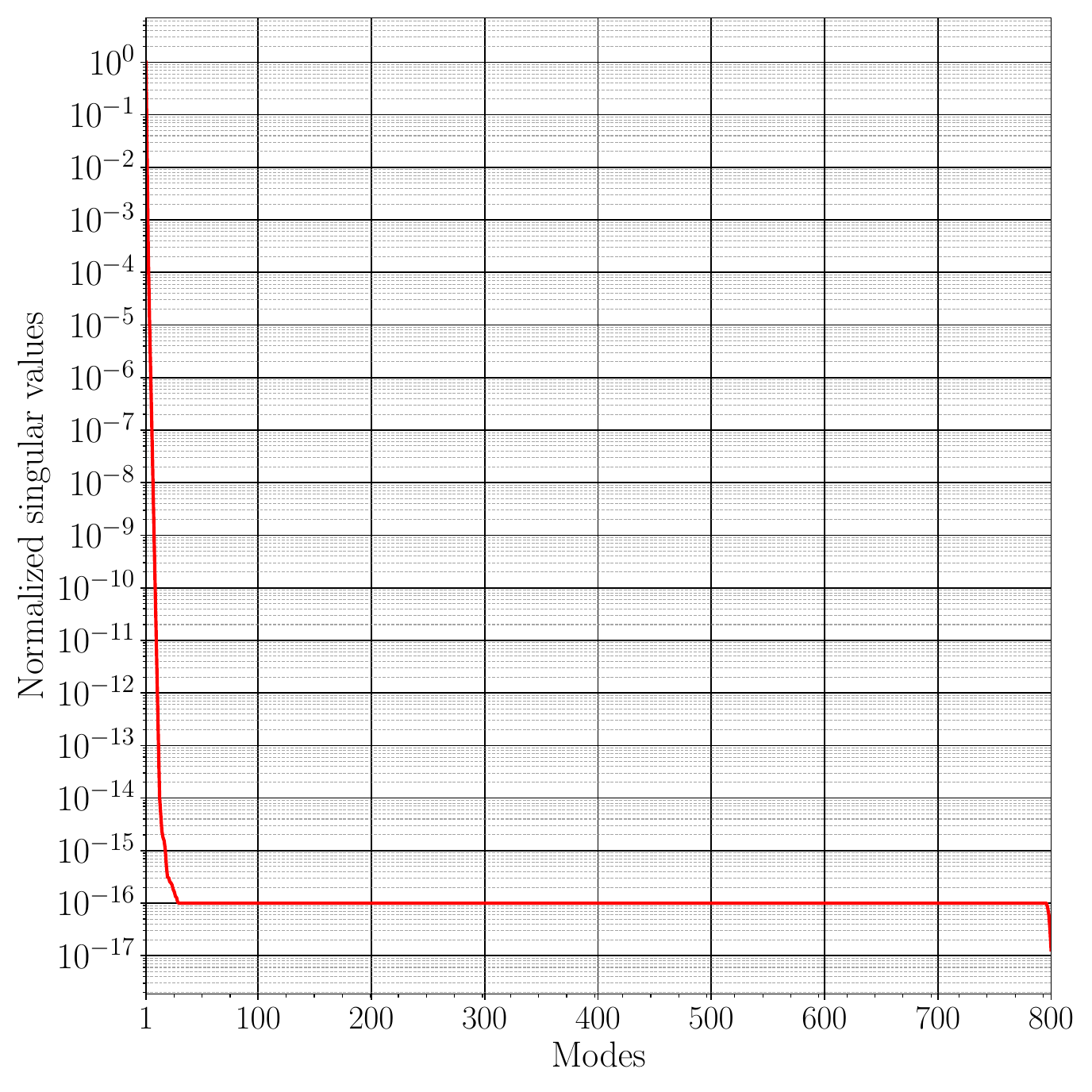}
		\caption{Singular values decay}
		\label{fig:cube_with_inclusion_1parameter_svd_decay}
	\end{subfigure}
	\begin{subfigure}[b]{0.49\textwidth}
		\centering
		\includegraphics[width=\textwidth]{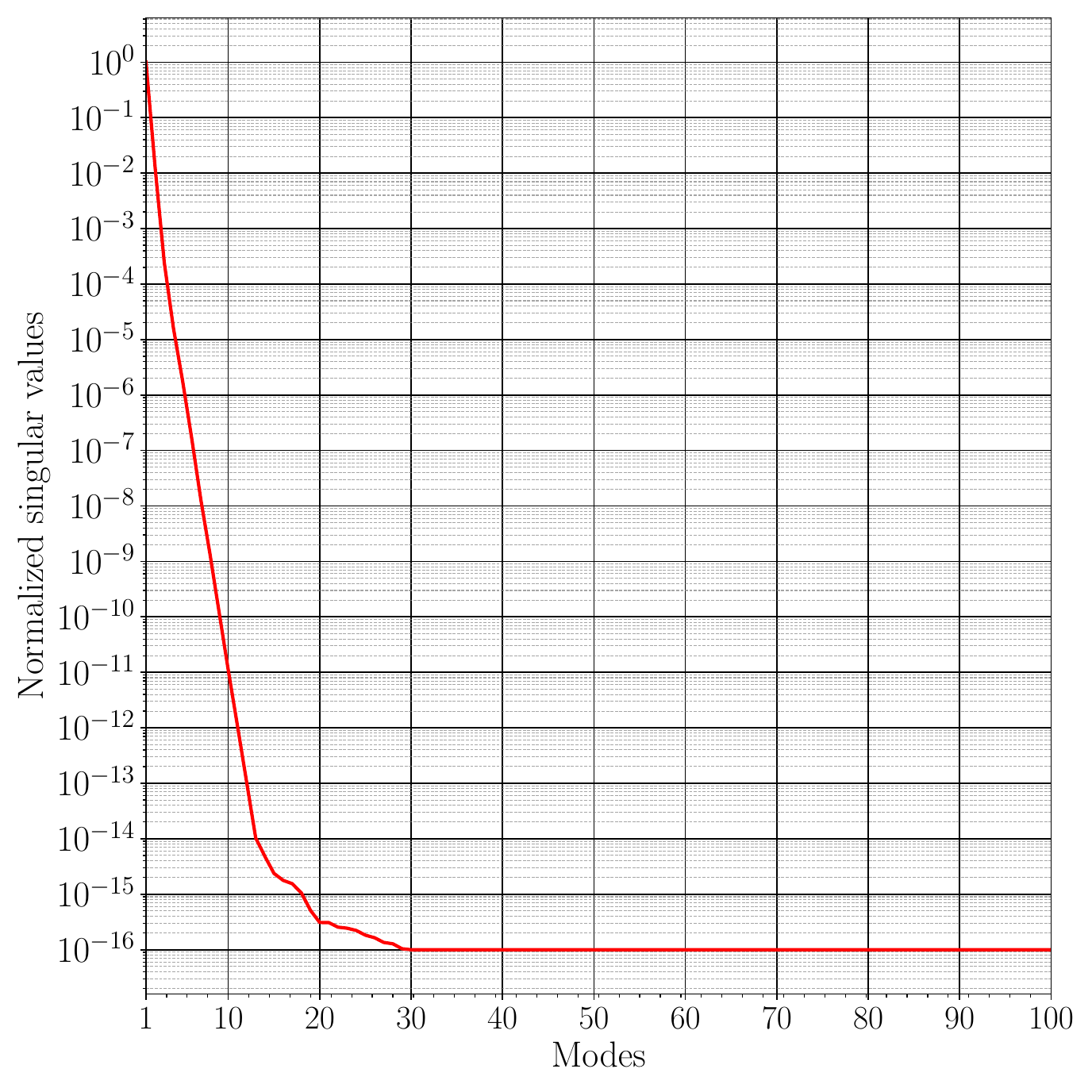}
		\caption{Singular values decay - close-up view}
		\label{fig:cube_with_inclusion_1parameter_svd_decay_truncated}
	\end{subfigure}
	\caption{Example \ref{cube}: Singular values decay.}
	\label{fig:cube_with_inclusion_1parameter_svd}
\end{figure}

\begin{figure}[h]
	\begin{subfigure}[b]{0.49\textwidth}
		\centering
		\includegraphics[width=\textwidth]{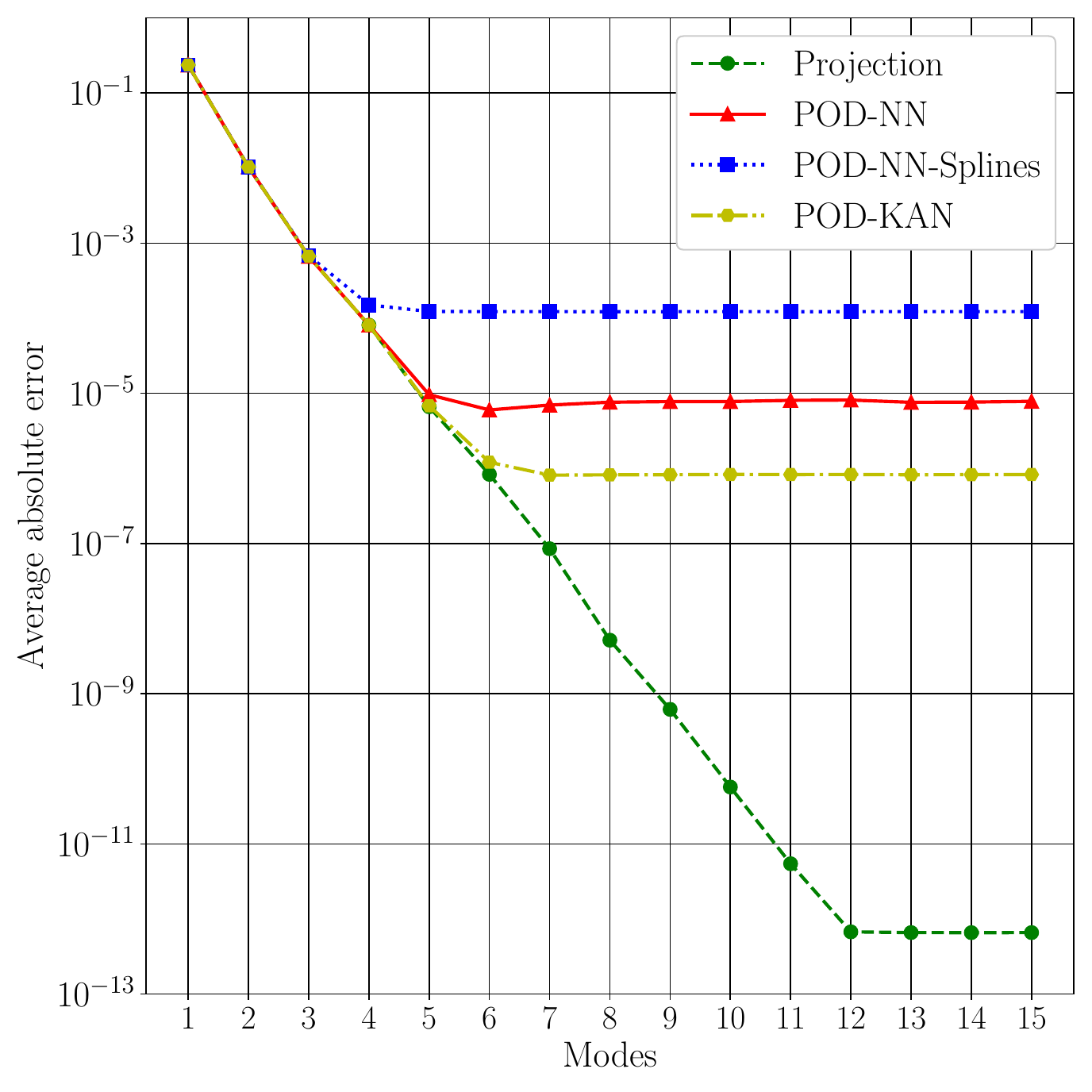}
		\caption{Total errors and projection error}
		\label{fig:cube_with_inclusion_1parameter_podml_total_error_comparison}
	\end{subfigure}
	\begin{subfigure}[b]{0.49\textwidth}
		\centering
		\includegraphics[width=\textwidth]{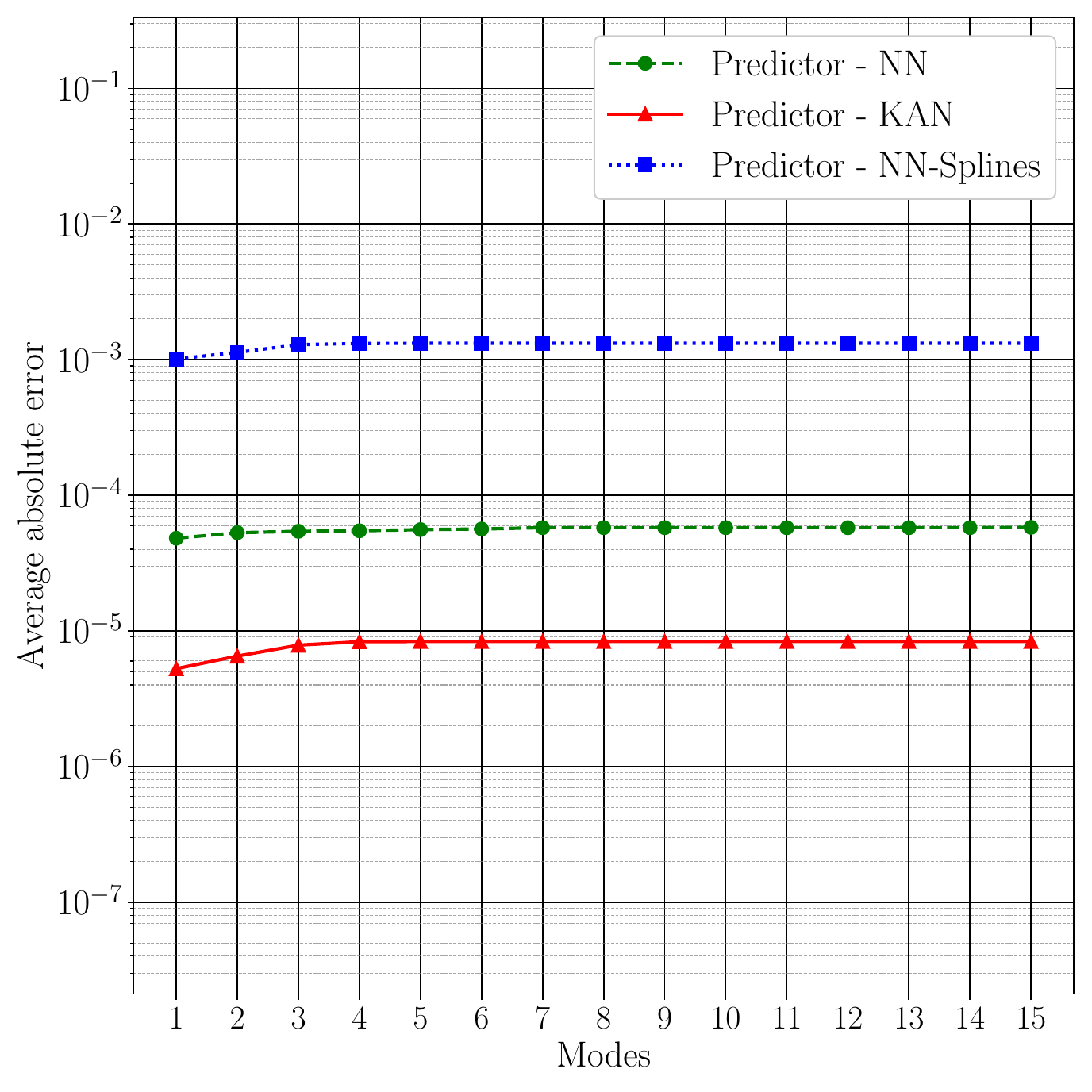}
		\caption{Parametric errors}
		\label{fig:cube_with_inclusion_1parameter_podml_interpolation_error_comparison}
	\end{subfigure}
	\caption{Example \ref{cube}: Total errors and parametric errors for different POD-based ROMs.}
	\label{fig:cube_with_inclusion_1parameter_podml_error_comparison}
\end{figure}

\begin{figure}[H]
	\begin{subfigure}[b]{0.30\textwidth}
		\centering
		\includegraphics[width=\textwidth]{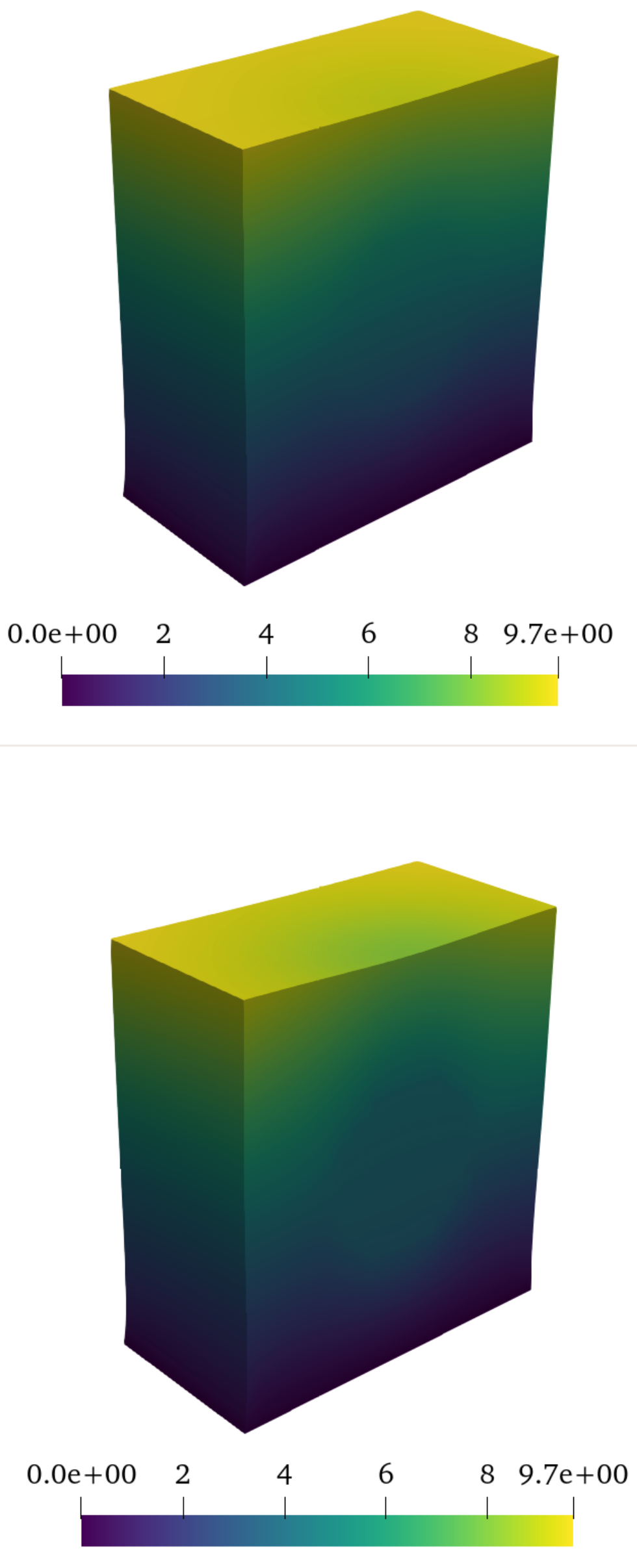}
		\caption{FOM}
		\label{fig:cube_with_inclusion_1parameter_kan_fieldplot_fom}
	\end{subfigure}
	     \hfill
	\begin{subfigure}[b]{0.30\textwidth}
		\centering
		\includegraphics[width=\textwidth]{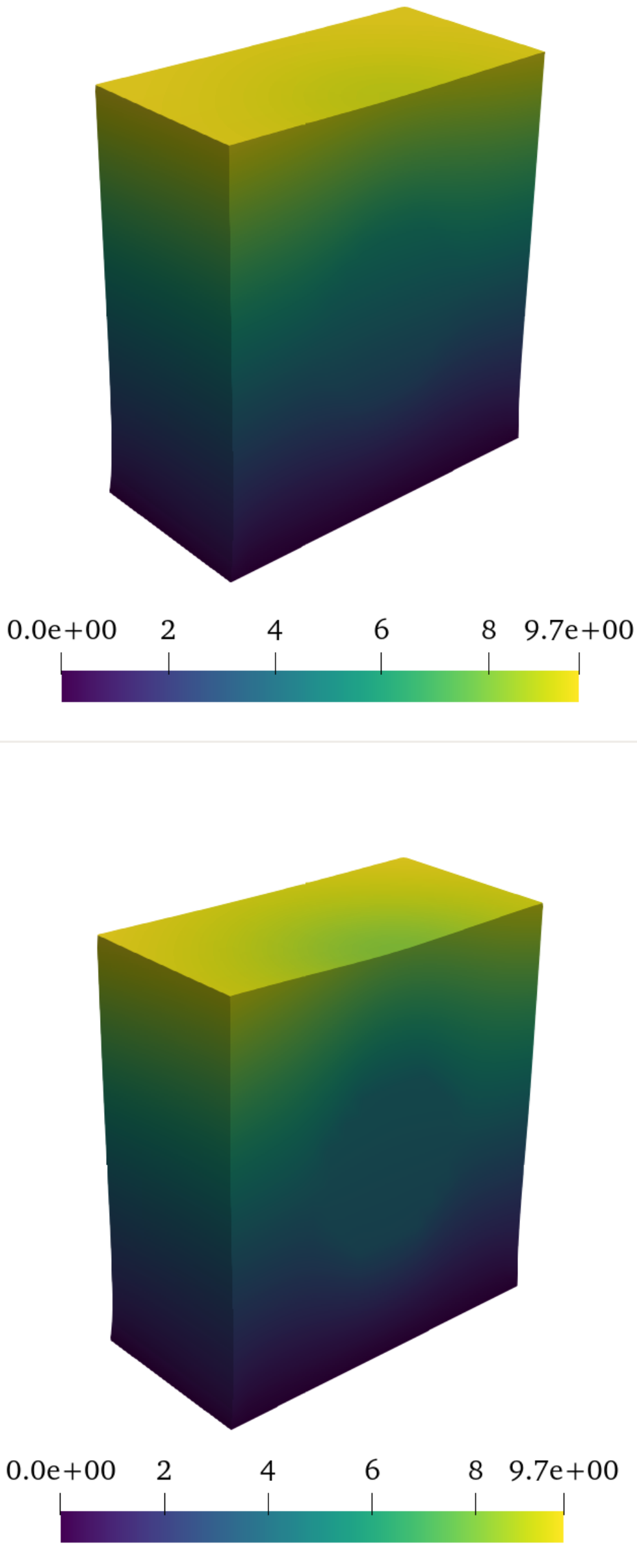}
		\caption{POD-KAN}
		\label{fig:cube_with_inclusion_1parameter_kan_fieldplot_dlromkan}
	\end{subfigure}
    \hfill
    \begin{subfigure}[b]{0.32\textwidth}
		\centering
		\includegraphics[width=\textwidth]{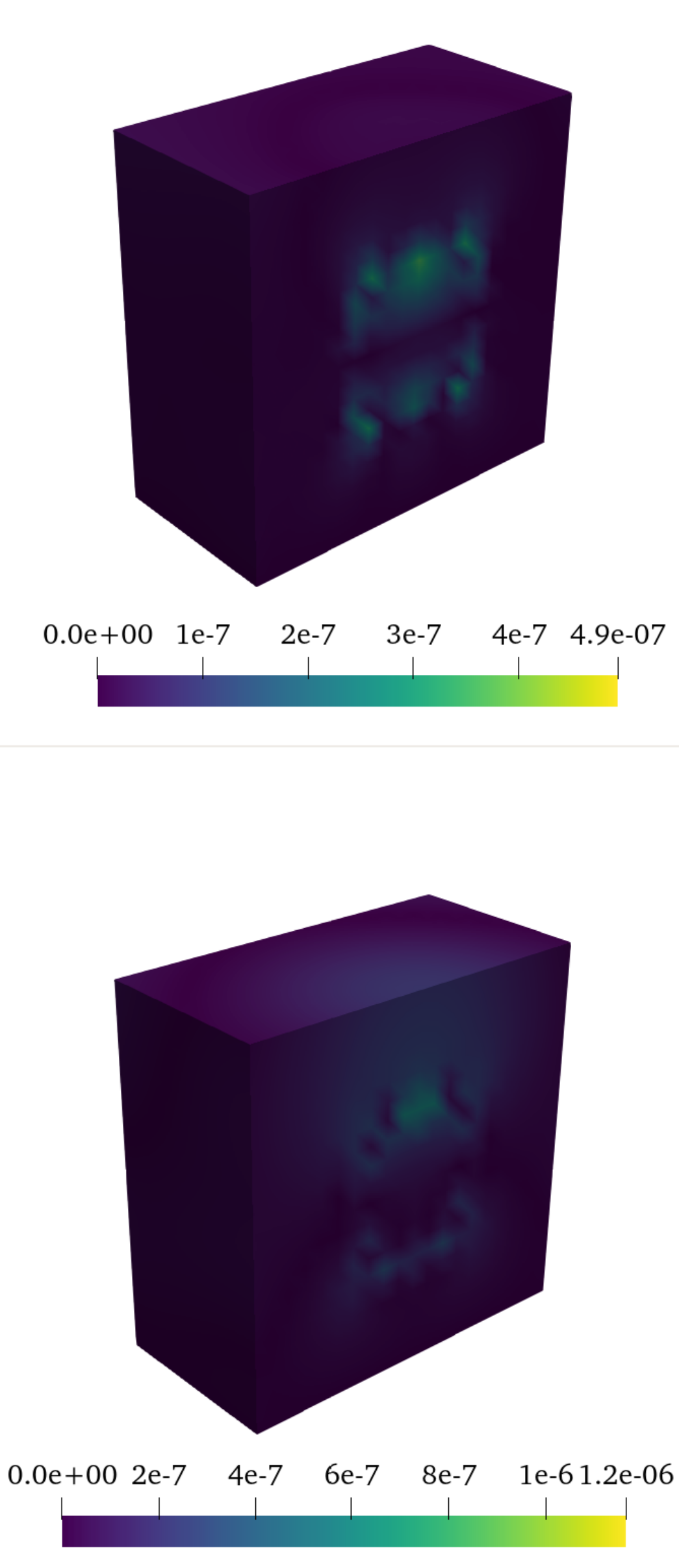}
		\caption{Absolute error}
		\label{fig:cube_with_inclusion_1parameter_kan_fieldplot_abserror}
	\end{subfigure}
	\caption{Example \ref{cube}: Comparison between the FOM and KAN-based ROM solutions on the deformed configuration, along with  absolute point-wise difference for $x$-displacement and two different parameter values $E_{\text{incl}} = 1.024$ (top) and $E_{\text{incl}} = 8.992$ (bottom). The color maps correspond to the $x$-displacement only.}
	\label{fig:cube_with_inclusion_1parameter_kan_fieldplot}
\end{figure}

Next, we construct a POD-based ROM. Figure \ref{fig:cube_with_inclusion_1parameter_svd} shows the decay of the singular values. Being a 3D problem, the dimensionality of the solution space to be reduced is naturally higher than the previous cases. However, the parameterization is one-dimensional and thus simpler than the previous cases. Hence, we observe a fast decay of the singular values rendering the problem reducible with linear projection. The decay reaches machine precision after $N=30$ modes. This suggests that the solution manifold is linear, and non-linear dimension reduction is not necessary. Thus, only POD-based ROMs are investigated for this case in the following. Figure \ref{fig:cube_with_inclusion_1parameter_podml_total_error_comparison} shows the total and projection errors. The projection error for $N=12$ modes reaches machine precision and remains constant thereafter. Figure \ref{fig:cube_with_inclusion_1parameter_podml_interpolation_error_comparison} shows the comparison of parametric errors of different predictor networks. The latter range from the order of magnitude of $10^{-6}$ to $10^{-3}$. NN-Splines is less accurate than standard NNs here, while KAN shows the highest accuracy among the three, with the total error for $N=15$ modes being $8.29\times10^{-7}$. After $N=7$ modes, the total error stagnates. A comparison of FOM and POD-KAN predicted solutions for two different parameter values is shown in Figure \ref{fig:cube_with_inclusion_1parameter_kan_fieldplot}. POD-KAN solutions are generated using $N=15$ modes. For this test case, the offline training time for KAN is slightly lower than NNs, while it takes $6.9\times10^{-4}$ s to generate one full solution using KAN (Table \ref{tab:cube_with_inclusion_1parameter_podml_architecture_&_cputimes}). 
For training the different networks, the input is normalized in the same way as for the previous examples, while outputs are z-score normalized according to Eq.~\eqref{eq:global_normalization_podrom}. NN and KAN predictors are trained using LM without any regularization with maximum number of epochs set to 1000. For NN-Splines, our investigations show better results using AdamW with an initial learning rate of $10^{-1}$ and an exponential decay factor of 0.9994 used for 19500 epochs, and followed by LBFGS updates for the next 500 epochs. Here, no weight decay or external regularization is applied.

\begin{table}[h]
\caption{Example \ref{cube}: POD-based architectures and CPU-times.}\label{tab:cube_with_inclusion_1parameter_podml_architecture_&_cputimes}
\setlength{\tabcolsep}{2.5pt}
\begin{tabular*}{\textwidth}{@{\extracolsep\fill}lcccccc}
\toprule%
& \multicolumn{3}{@{}c@{}}{Configuration} & \multicolumn{2}{c}{CPU-times} \\\cmidrule{2-4}\cmidrule{5-6}%
Architecture & \shortstack{Layers\\\& Neurons\footnotemark[1]\textsuperscript{,}\footnotemark[2]} & \shortstack{Activation\\function\footnotemark[3]} & \shortstack{Grid points/\\No. of basis\\functions}\footnotemark[4] & \shortstack{Offline\\(per run)} & \shortstack{Online\\(per sample)} \\
\midrule
NN   & $[1,15,15,15,15] - \mathbf{750}$ & Tanh              & -   & $\sim53$ s  & $1.4\times10^{-4}$ s\\
NN-Splines   & $[1,10,15] - \mathbf{835}$ & linear B-splines  & 25   & $\sim140$ s & $4.58\times10^{-4}$ s\\
KAN  & $[1,2,15] - \mathbf{448}$   & cubic B-splines   & [10,10]\footnotemark[5]  & $\sim41$ s & $4.58\times10^{-4}$ s\\
Re-projection  & -   & -   & -  & - & $2.41\times10^{-4}$ s\\
\botrule
\end{tabular*}
\footnotetext[1]{The first and last elements of $[\cdot]$ refer to the inputs and outputs, elements in the middle refer to number of neurons per hidden layer.}
\footnotetext[2]{The number of trainable parameters is highlighted in bold.}
\footnotetext[3]{'Activation function' is loosely used to describe the functions on the edges in KANs.}
\footnotetext[4]{'Grid points' are used for KAN \& 'No. of basis functions' are for NN-Splines.}
\footnotemark[5]{Grid range of $[-4,4]$ is used.}
\end{table}

\section{Conclusions}\label{sec:conclusions}
This work focuses on non-intrusive techniques to construct parametric ROMs for problems with discontinuities. For this purpose, we make use of the POD and dimension reduction with deep learning to construct a reduced space. The new aspect of our work is the introduction of spline-based learning techniques to construct the parameter-to-reduced space map. Due to their high accuracy and compact representation in terms of trainable parameters, they provide a promising alternative compared to standard MLPs. The proposed techniques are flexible and can be used for both POD- and autoencoder-based ROMs.

We test the ROM framework on different test cases with varying complexity involving both physical and geometric parameters. The focus is on problems in structural mechanics that involve discontinuities, in particular fracture and inhomogeneous elasticity. KANs provide comparable or higher accuracy with fewer parameters, while spline-activated networks perform better than MLPs, with negligible increase in training time and online cost. When dealing with problems involving discontinuities, the benefits of higher accuracy can generally outweigh the increase in offline training time. An interesting direction of future work is to further explore KAN architectures based on different basis functions \cite{Howard2026} that may accelerate the training.

\section{Acknowledgements}
The financial support of the Federal Ministry of Education and Research (BMBF) and the Ministry of Culture and Science of the German State of North Rhine-Westphalia (MKW) under the Excellence Strategy of the Federal Government and the Länder is gratefully acknowledged.

\bibliography{bibliography}
\end{document}